\providecommand{\RSAnonymous}{0}
\providecommand{\RSFull}{1}
\providecommand{\RSAppendices}{1}
\providecommand{\RSDraft}{0}

\ifdefined\fullversion
\else
\def\fullversion{\RSFull}    % 0 = conference version; 1 = full version
\fi

\ifdefined\cameraversion
\else
\def\cameraversion{0}    % 0 = long version; 1 = proceedings version
\fi

\documentclass[envcountsame,runningheads,notitlepage]{llncs}
\ifnum\fullversion=1
\usepackage[a4paper, margin=1.1in]{geometry}
\fi

\PassOptionsToPackage{hypertexnames=false}{hyperref}
\usepackage[utf8]{inputenc}
\usepackage[T1]{fontenc}
\usepackage{hyperref}
\usepackage{verbatim}
\usepackage{tikz}
\usetikzlibrary{positioning,calc}
\usepackage{xspace}
\usepackage{amsmath} %\usepackage{amsthm}
\usepackage{amssymb}
\usepackage{mathtools}
\usepackage{pifont}
\usepackage{etoolbox}
\usepackage[normalem]{ulem}
\usepackage{booktabs}
\usepackage{array}
\usepackage[capitalise,noabbrev]{cleveref}
\usepackage{cite}
\usepackage{multibib}
\usepackage{url}
\usepackage{algorithm}
\usepackage{algpseudocode}
\usepackage{paralist}
\usepackage{mathrsfs}
\usepackage{relsize}
\usepackage{stmaryrd}
\usepackage[textsize=small]{todonotes}
\usepackage{multirow}
\usepackage[lambda,n,operators]{cryptocode}

\newtoggle{notes}
\toggletrue{notes} % set to false to remove colored notes from the paper

\newcommand{\getsr}{\leftarrow_{r}}

\makeatletter
\DeclareFontFamily{OMX}{MnSymbolE}{}
\DeclareSymbolFont{MnLargeSymbols}{OMX}{MnSymbolE}{m}{n}
\SetSymbolFont{MnLargeSymbols}{bold}{OMX}{MnSymbolE}{b}{n}
\DeclareFontShape{OMX}{MnSymbolE}{m}{n}{
    <-6>  MnSymbolE5
   <6-7>  MnSymbolE6
   <7-8>  MnSymbolE7
   <8-9>  MnSymbolE8
   <9-10> MnSymbolE9
  <10-12> MnSymbolE10
  <12->   MnSymbolE12
}{}
\DeclareFontShape{OMX}{MnSymbolE}{b}{n}{
    <-6>  MnSymbolE-Bold5
   <6-7>  MnSymbolE-Bold6
   <7-8>  MnSymbolE-Bold7
   <8-9>  MnSymbolE-Bold8
   <9-10> MnSymbolE-Bold9
  <10-12> MnSymbolE-Bold10
  <12->   MnSymbolE-Bold12
}{}

\let\llangle\@undefined
\let\rrangle\@undefined
\DeclareMathDelimiter{\llangle}{\mathopen}%
                     {MnLargeSymbols}{'164}{MnLargeSymbols}{'164}
\DeclareMathDelimiter{\rrangle}{\mathclose}%
                     {MnLargeSymbols}{'171}{MnLargeSymbols}{'171}
\makeatother

\newcommand{\RSKeyGen}{\mathsf{KeyGen}}
\newcommand{\RSSign}{\mathsf{Sign}}
\newcommand{\RSVerify}{\mathsf{Verify}}

\newcommand{\RSframe}{\mathsf{frame}}
\newcommand{\RSAdv}{\mathsf{Adv}}
\newcommand{\RSring}{\mathcal R}
\newcommand{\RSringq}{\mathcal R_q}
\newcommand{\RSgaussmass}{\varphi_{\boldsymbol\sigma}}
\newcommand{\RSgaussdist}{D_{\boldsymbol\sigma}}
\newcommand{\RSaccept}{\mathsf{Acc}}

\newcommand{\RSplaceholder}[1]{\ifnum\RSDraft=1\par\noindent\textit{#1}\par\fi}

\spnewtheorem{RSassumption}{Assumption}{\bfseries}{\itshape}

\newenvironment{namedparagraph}[1]{%
  \par\addvspace{.6\baselineskip}%
  \emergencystretch=1em\relax
  \noindent{\normalfont\bfseries #1.}\hspace{.5em}\ignorespaces
}{\par\ignorespacesafterend}

\newcommand{\QTRSignOverhead}{7.8}
\newcommand{\QTRVerifyOverhead}{3.9}

\newcommand{\QTRTimingRows}{%
Independent-C & 25.5 & 26.5 & 2.60 & 3.097 & 0.324 \\
Partial-MR-C & 25.6 & 25.8 & 2.66 & 3.168 & 0.380 \\
QTR-C & 23.9 & 24.6 & 0.77 & 2.971 & 0.166 \\
\addlinespace[2pt]
Independent-E & 26.4 & 27.0 & 2.97 & 3.096 & 0.312 \\
Partial-MR-E & 25.7 & 28.2 & 2.90 & 3.151 & 0.384 \\
QTR-E & 24.4 & 25.0 & 0.82 & 2.984 & 0.166 \\
\midrule
Falcon (compressed) & 22.6 & 23.6 & 0.24 & 2.871 & 0.053 \\
Falcon (padded) & 22.4 & 23.1 & 0.24 & 2.868 & 0.051 \\%
}

\newcommand{\QTRTailRows}{%
Independent-C & 31.64 & 33.14 & 0 & 5.91 \\
Partial-MR-C & 32.59 & 32.66 & 0 & 5.59 \\
QTR-C & 30.10 & 33.07 & 0 & 5.47 \\
Independent-E & 34.52 & 45.97 & 0 & 5.59 \\
Partial-MR-E & 49.76 & 55.32 & 0 & 8.22 \\
QTR-E & 31.49 & 45.81 & 0 & 6.28 \\
Falcon (compressed) & 30.46 & 31.67 & 0 & -- \\
Falcon (padded) & 28.40 & 29.01 & 0 & -- \\%
}

\newcommand{\QTRPairedRows}{%
Independent-E & Signing & 0.945 & $[0.802,1.019]$ \\
Independent-E & Lattice verify & 0.540 & $[0.507,0.558]$ \\
Independent-E & Full verify & 0.952 & $[0.941,1.009]$ \\
Partial-MR-E & Signing & 0.935 & $[0.783,1.005]$ \\
Partial-MR-E & Lattice verify & 0.436 & $[0.424,0.459]$ \\
Partial-MR-E & Full verify & 0.936 & $[0.929,0.966]$ \\
Falcon compressed & Signing & 1.057 & $[0.981,1.097]$ \\
Falcon compressed & Full verify & 1.026 & $[1.000,1.062]$ \\
Predecessor & Signing & 0.945 & $[0.937,1.013]$ \\
Predecessor & Lattice verify & 0.673 & $[0.657,0.772]$ \\
Predecessor & Full verify & 0.988 & $[0.976,1.003]$ \\%
}

\usepackage{float}
\usepackage{needspace}
\hypersetup{hidelinks,bookmarks=true,bookmarksnumbered=true,bookmarksdepth=2,bookmarksopen=false}
\title{Compact Assumption-Robust Post-Quantum Signatures}
\titlerunning{Compact Assumption-Robust Signatures}
\ifnum\RSAnonymous=1
  \author{Anonymous submission}
  \authorrunning{Anonymous}
  \institute{}
  \hypersetup{pdfauthor={Anonymous}}
\else
\author{Anis Bkakria}
\authorrunning{A. Bkakria}
\institute{IRT SystemX, France}
\hypersetup{pdfauthor={Anis Bkakria}}

\fi
\hypersetup{pdftitle={Compact Assumption-Robust Post-Quantum Signatures}}
\begin{document}
\maketitle
\begin{abstract}
Independent composition of signatures based on different hardness assumptions can preserve unforgeability if one assumption fails, but adds their signature lengths. We propose quantized-target recovery (QTR), a modification of lattice hash-and-sign that embeds part or all of a separately generated auxiliary signature in the signing target. Separated target symbols let the verifier recover the encoded data and the omitted lattice polynomial from a signature containing only one response polynomial. For a recovery capacity of $P$ bytes and a fixed encoded auxiliary length $L_A$, QTR saves exactly $\min(P,L_A)$ bytes over independent composition with the same response encoding, header and equally long salt and tag.

To simulate signing under both decoding and encoding constraints, we develop a Gaussian preimage sampler with a common public normalization. Under the stated parameter and realization conditions, our reductions establish existential unforgeability under chosen-message attacks in the classical and quantum random oracle models if either the qualified ring inhomogeneous short integer solution problem is hard or the auxiliary scheme is unforgeable in the respective model. For a fixed protected component, the corresponding reduction permits disclosure of the other secret key.

Two profiles recover up to 200 auxiliary bytes and require 535 and 557 bytes when recovery is complete. In our SQIsign evaluation with 200-byte auxiliary signatures, the extended profile is 26.4\% shorter than the independent control and 20.9\% shorter than the partial-message-recovery control.

\end{abstract}
\section{Introduction}\label{sec:introduction}
The hardness assumptions underlying post-quantum signatures may come into question long before the schemes themselves are replaced. One way to hedge against such developments is to require a signature to verify under two schemes based on different assumptions. The diversity sought in NIST's additional signature call~\cite{NIST:AdditionalSig} makes such combinations of particular interest.

The simplest realization is to sign appropriately bound messages under both schemes and concatenate the two signatures~\cite{EPRINT:BinHal23,PQC:BHMS17}. With dedicated keys and suitable binding, the combination can remain unforgeable even if one of the schemes is broken and its secret key is disclosed. The drawback is that the signature lengths add up, even when the verifier already knows both public keys. We ask whether we can reduce this cost without tying the construction to a particular choice of the second signature scheme.

Signatures with message recovery provide a natural way to reduce this cost~\cite{EC:BellareR96,SCN:DelPinoLP16,EPRINT:GunLyuSch26,PKC:CheHanLiu26}. In lattice hash-and-sign schemes such as Falcon, however, there is an important difference between the usual detached signature and its message-recovery variant. The former transmits only one of the two short polynomials computed during signing, since the verifier can compute the signing target. In the specified Falcon message-recovery mode, both polynomials are transmitted to reconstruct the target. Can we recover data while transmitting just one polynomial?

We show that this is possible by spacing the target symbols to tolerate the error caused by the omitted polynomial. Our construction, \emph{quantized-target recovery} (QTR), changes the lattice signing and verification algorithms but uses the auxiliary scheme through its ordinary signing and verification interface and a fixed-length encoding.

\subsection{Our Contributions}\label{subsec:contributions}

\paragraph{Recovery from one lattice polynomial.}
A single construction handles complete and partial recovery. For a $P$-byte recovery field and a fixed auxiliary length of $L_A$ bytes, only a suffix of $\max(0,L_A-P)$ bytes is sent separately. Proposition~\ref{prop:communication} gives an exact saving of $\min(P,L_A)$ bytes over the matched independent format (equal-length salt and tag, common response encoding and header). Both public keys remain necessary.

\paragraph{Sampling and security.}
To simulate lattice signing without the trapdoor, we need to account for failures as well as successful signatures. We develop an asymmetric Gaussian preimage sampler based on rejection correction~\cite{STOC:BLPRS13}. Using a common public normalization to qualify trapdoors, we obtain an ideal signing experiment in which the acceptance probability is independent of the trapdoor and the embedded data.

We give separate reductions to ring inhomogeneous short integer solution (RISIS) for qualified lattice keys and to auxiliary-signature unforgeability. Theorem~\ref{thm:robustness} establishes existential unforgeability under chosen-message attacks (EUF-CMA) in the random oracle model (ROM) and the quantum random oracle model (QROM) if either hypothesis holds in the corresponding model, under the stated parameter and realization conditions. Each reduction protects its component when the other secret key is disclosed. Corollary~\ref{cor:adaptive-exposure} also allows an adaptive choice of the single exposed key under both hypotheses. In the QROM lattice reduction we measure and reprogram only the first-oracle input, paying a quadratic extraction factor and accounting separately for the second-oracle disturbance.

\paragraph{Parameters and experiments.}
Our two lattice profiles, QTR-512-C and QTR-512-E, have a 200-byte recovery field and require 535 and 557 bytes, respectively, for complete recovery. We illustrate alternative auxiliary choices in Section~\ref{sec:instantiations}. To compare the recovery architectures, we fix SQIsign v3 as the auxiliary scheme in Section~\ref{sec:evaluation}. The extended profile saves 200 bytes over the independent control and 147 bytes over the partial-message-recovery control. In the prepared-key timing experiment (32 signing calls per profile), the observed median lattice signing times are below one millisecond.

Against independent composition using compressed Falcon-512 and SQIsign, the extended profile is 34.9\% shorter than the measured median, with median end-to-end signing and verification overheads of 7.8\% and 3.9\%, respectively. We also compare size with newer compact lattice schemes at their own parameters and account for public-key transmission. The SQIsign measurements illustrate the construction; their security interpretation depends on the auxiliary hypothesis in the matching model (Section~\ref{subsec:isogeny}).

\subsection{Related Work}\label{subsec:related}

\paragraph{Signature combiners.}
Bindel et al.~\cite{PQC:BHMS17} study hybrid signatures in post-quantum public-key infrastructures. Bindel and Hale~\cite{EPRINT:BinHal23} also give tailored combinations of Falcon with RSA or DSA. More recently, Bird of Prey~\cite{EC:Janneck26} combines certain classes of conventional signatures with a black-box post-quantum signature, with lengths at most the sum of the component lengths while preserving strong unforgeability. Silithium~\cite{PQC:DevGueRom26} combines identification schemes to achieve hybrid-specific security properties. Our objective is different: we seek short signatures with fresh-message unforgeability under either of two security hypotheses, allowing the other component's signing key to be disclosed.

\paragraph{Signatures with message recovery.}
Bellare and Rogaway~\cite{EC:BellareR96} introduce PSS-R, a hash-and-sign construction with message recovery. Del Pino, Lyubashevsky and Pointcheval~\cite{SCN:DelPinoLP16} use lattice message recovery in authenticated key exchange; G\"unther, Lyubashevsky and Schmidt~\cite{EPRINT:GunLyuSch26} give a specification for Falcon. One could already combine signatures by using a message-recovery signature to carry the output of another signing algorithm. The distinction in our work is that the recovery mechanism requires only one transmitted lattice polynomial, as in the usual detached representation.

\paragraph{Message recovery in the QROM.}
Chen, Han and Liu~\cite{PKC:CheHanLiu26} give a generalized PSS-R construction from preimage-sampleable functions, with a proof in the QROM. Their proof extends reprogramming techniques to handle two random oracles with dependent addresses. In QTR, one extracted first-oracle input and an independent tag suffice to determine the second address. We can therefore use a single-input extraction without a second query-selection factor, accounting separately for the second-oracle disturbance. This is a distinction between the extraction steps, not a comparison of the overall security losses.

\paragraph{Compact lattice signatures.}
Since the introduction of Gaussian preimage sampling~\cite{STOC:GPV08}, several approaches have been developed to shorten hash-and-sign signatures. These include ellipsoidal Gaussian sampling~\cite{C:ETWY22}, weaker smoothness conditions~\cite{EPRINT:ZJRYYW25}, and, more recently, the analysis of accepted preimage distributions in Falcon++~\cite{EPRINT:YanZha26}. These techniques shorten the lattice signature itself; QTR instead reduces the cost of carrying a second signature. Section~\ref{subsec:evaluation-method} uses both controlled and external comparisons to distinguish these effects.

\section{Technical Overview}\label{sec:overview}
\subsection{Recovery from a Single Response}\label{subsec:recover}

In a lattice hash-and-sign scheme such as Falcon, the signer computes two short polynomials $s_1,s_2$ satisfying
\[
  s_1+hs_2=c\pmod q,
\]
where $h$ is the public ring key and $c$ is the signing target. The usual verifier can compute $c$ from the message and the transmitted salt. It therefore suffices to send $s_2$, since $s_1$ can be recovered from $c-hs_2$~\cite{SPEC:Falcon20,C:ETWY22}. In Falcon's message-recovery mode, the verifier does not know $c$ in advance. Instead, it receives both polynomials, computes $c$ and decodes the data encoded in the target~\cite{EPRINT:GunLyuSch26}.

The key observation is that we need not know $c$ exactly to recover data from it. Since $hs_2=c-s_1$ modulo $q$, the coefficients of $hs_2$ approximate those of $c$ in cyclic distance whenever the coefficients of $s_1$ are small. By encoding digits as sufficiently separated values modulo $q$, we can recover the digits by rounding even in the presence of these errors. The recovered data then determine the exact target, from which we obtain $s_1$.

\subsection{Quantized-Target Recovery}\label{subsec:qtr}

Let $L_A$ be the fixed encoded length of the auxiliary signature and $P$ the capacity of the recovery field, both in bytes. We generate the two dedicated component keys independently, with public keys $pk_L,pk_A$. Given a message $m$, the signer first computes an auxiliary signature $\sigma_A$ on
\[
  M=\RSframe(\mathsf{sid},pk_L,pk_A,m),
\]
where $\mathsf{sid}$ identifies the suite. If this call fails or returns a signature of the wrong length, the combined signer aborts. Otherwise, let $k=\min(P,L_A)$. We place the first $k$ bytes of $\sigma_A$ in a $P$-byte field $u$, padding with zeros when needed, and denote the remaining bytes by $v$. We transmit $v$ and recover $u$. The lattice context is $X=\RSframe(M,v)$; it is formed after auxiliary signing, so there is no circular dependency.

We prepend an $\ell_s$-bit salt $\rho$ to $u$ and write the resulting integer in base $b$, using $n$ digits. The encoding $E(\rho,u)$ represents each digit $j$ by the coefficient $e_j=\lfloor jq/b\rfloor$. To fit the data and tolerate coefficient errors of magnitude at most $r$, we require
\[
  2^{\ell_s+8P}\le b^n,
  \qquad 2r<\lfloor q/b\rfloor.
\]
The second inequality ensures separation also across the wraparound modulo $q$. A larger radix allows us to embed more bytes at the cost of a smaller admissible error radius.

To randomize the target, we add a mask that the verifier can obtain before decoding $\rho$ and $u$. We use two independent random oracles:
\[
  t=H_1(X,\rho,u),\qquad
  a=\mathsf{Mask}(H_2(X,t)),\qquad
  c=a+E(\rho,u).
\]
We transmit the tag $t$, but not the salt $\rho$. The function $\mathsf{Mask}$ decodes a raw oracle word into a ring element, or rejects; for a fresh uniform word the resulting mask is uniform conditional on successful decoding. In each trial we choose a salt and reject invalid mask words; otherwise we make one corrected preimage-sampling attempt and apply the public response checks. On rejection we restart with a fresh salt, aborting if the trial cap is exhausted.

From $X$ and the transmitted tag, the verifier obtains $a$ and computes
\[
  hs_2-a=E(\rho,u)-s_1\pmod q.
\]
If $\|s_1\|_\infty\le r$, the verifier can decode $(\rho,u)$ uniquely by rounding in cyclic distance (Figure~\ref{fig:overview-recovery}). It then recovers the first polynomial as
\[
  s_1=\mathsf{Center}(a+E(\rho,u)-hs_2).
\]
The verifier rejects invalid or noncanonical encodings, checks the tag against the decoded salt and field, and checks the public constraints on the two polynomials. Finally, it reconstructs the original auxiliary signature from $u,v$, checks any padding, and verifies that signature on $M$. Both the auxiliary signature and salt are public.
\begin{figure}[tbp]
\centering
\begin{tikzpicture}[x=0.32cm,y=0.66cm,font=\small]
  \colorlet{RegionFill}{black!10}
  \colorlet{RegionDraw}{black!50}
  \colorlet{ObsCol}{blue!65!black}
  % Integer example: q=30, b=5, r=2; e_j=6j; y_i=13, s_{1,i}=-1.
  \foreach \lo/\hi in {0/2,4/8,10/14,16/20,22/26,28/30}{
    \filldraw[fill=RegionFill,draw=RegionDraw] (\lo,-0.42) rectangle (\hi,0.42);
  }
  \filldraw[fill=ObsCol!12,draw=ObsCol!65] (10,-0.42) rectangle (14,0.42);
  \draw[->,semithick] (-0.55,0)--(30.65,0) node[right] {$\bmod q$};
  % Row 1: symbols, all at the same height.
  \foreach \xx/\jj in {0/0,6/1,12/2,18/3,24/4,30/0}{
    \draw (\xx,-0.10)--(\xx,0.10);
    \fill (\xx,0) circle[radius=1.5pt];
    \node at (\xx,0.82) {$e_{\jj}$};
  }
  % Row 2: decoding-region labels; independent of all arrows.
  \foreach \xx/\jj in {0.7/0,6/1,12/2,18/3,24/4,29.3/0}{
    \node at (\xx,-0.86) {$\mathcal E_{\jj}$};
  }
  % Radius on a different region, below the label row.
  \draw[<->] (4,-1.35)--(6,-1.35);
  \node at (5,-1.78) {$r$};
  % Displacement inside E_2, projected just below the coefficient axis.
  \draw[ObsCol,semithick,->] (12,-0.22)--(13,-0.22);
  % Orthogonal leader: down, across above the region label, then down.
  \draw[ObsCol,thin] (12.5,-0.22)--(12.5,-0.52)--(14.8,-0.52)--(14.8,-1.63);
  \node[ObsCol,anchor=north,inner sep=2pt] at (14.8,-1.63) {$-s_{1,i}$};
  % Observed coefficient: angled leader goes between the symbol labels.
  \fill[ObsCol] (13,0) circle[radius=2.2pt];
  \draw[ObsCol,semithick] (13,0.14)--(14.5,1.50)--(15.7,1.50);
  \node[ObsCol,anchor=west,inner sep=2pt] at (15.7,1.50) {$y_i=(hs_2-a)_i$};
  % Boundary values use the same bottom row as the arrow labels.
  \node at (0,-1.78) {$0$};
  \node at (30,-1.78) {$q\equiv0$};
\end{tikzpicture}
\caption{Recovery of one coefficient, illustrated with modulus $q=30$, five symbols ($b=5$), and error radius $r=2$. The symbols $e_j=\lfloor jq/b\rfloor$ ($0\le j<b$) have disjoint decoding regions $\mathcal E_j$ of cyclic radius $r$; the two parts of the first region meet across the modular boundary. At coefficient index $i$, the observed value $y_i=(hs_2-a)_i$ (blue) differs from its original symbol $e_2$ by the omitted response coefficient with opposite sign, $-s_{1,i}$. Both values lie in the same region, so the verifier recovers the symbol and then the omitted coefficient.}
\label{fig:overview-recovery}
\end{figure}

The signature consists of a header, the tag, the encoding of $s_2$ and $v$. Since the first three fields have fixed length, only the suffix contributes bytes beyond the lattice envelope; it is empty for complete recovery. Proposition~\ref{prop:communication} formalizes this accounting for the matched independent format.

\subsection{Public-Normalized Preimage Sampling}\label{subsec:sampling}

The coefficients of $s_1$ must be small enough for decoding, whereas $s_2$ must fit in the prescribed encoding. We therefore use a product Gaussian $D$ with different widths for the two polynomials~\cite{C:ETWY22}, chosen so that trapdoor sampling is efficient and both constraints are met with adequate probability.

To see the difficulty in simulating signing, consider sampling a uniform target and returning a sample from $D$ conditioned on having that target. The fibres of the map $(s_1,s_2)\mapsto s_1+hs_2$ need not carry equal mass under $D$. Sampling the targets uniformly thus overrepresents low-mass fibres. We correct this bias by rejecting a suitable fraction of the proposals and refreshing the target in the ideal experiment; resampling at a fixed target would leave the relative fibre probabilities unchanged.

We implement the correction using the scalar normalizers in recursive Gaussian sampling~\cite[Sec.~5.2]{STOC:BLPRS13}. The remaining normalization depends on the trapdoor. By qualifying keys against a common public bound $C_0$, we can remove that dependence using a second retention factor. Let $\mathcal S_{\mathrm{acc}}$ be the set of publicly admissible responses and let $\gamma$ be the probability that a fresh raw oracle word gives a valid mask. In the ideal refreshed-target experiment, we obtain the following probability of accepting a response $z$:
\[
  \Pr[\mathsf{Acc},Z=z]=
  \frac{\gamma}{C_0}D(z)\,\mathbf1_{\{z\in\mathcal S_{\mathrm{acc}}\}},
\]
where $Z=(s_1,s_2)$. A successful trial thus returns a sample from $D$ conditioned on $\mathcal S_{\mathrm{acc}}$, with success probability $\gamma D(\mathcal S_{\mathrm{acc}})/C_0$. Neither quantity depends on the qualified key or on $u$.

In the ideal refreshed-target experiment we can therefore simulate acceptance and sample a successful response using only public parameters. On success, the simulator chooses the salt and tag and works backwards to determine the mask:
$a=s_1+hs_2-E(\rho,u)$ modulo $q$. It samples uniformly among the valid raw words representing this mask and programs the two corresponding oracle values. This reproduces the law of returned signatures and their associated oracle assignments in the ideal accepted-only experiment, including the probability that all trials fail. The simulator relies on oracle programming, not on public inversion of the lattice map. In real signing, the random oracles are shared with the adversary: new salts alone do not ensure independent targets. Section~\ref{subsec:simulation} and the ROM and QROM reductions justify the change of experiments, accounting for earlier queries, collisions and discarded trials.

\subsection{Two Independent Security Reductions}\label{subsec:branches}

A QTR forgery on a fresh message gives a valid auxiliary signature and a short lattice preimage. For the auxiliary reduction, we generate the lattice key ourselves and wrap the auxiliary signing oracle's replies, respecting failures. Injective framing ensures that a fresh-message QTR forgery yields a fresh auxiliary forgery, irrespective of lattice hardness. The reduction knows the lattice secret key and can disclose it.

For the lattice reduction we instead know the auxiliary secret key, and use the simulator described above for the lattice part of signing. The RISIS challenge is to find a short preimage of an independent uniform target $c^\star$ under a public key drawn from the qualified generator. Given the first-oracle input $(X,\rho,u)$, we can arrange for the target of the forgery to be $c^\star$ by choosing a second-oracle word representing
\[
  a=c^\star-E(\rho,u)\pmod q.
\]
For fixed $\rho,u$, this is a uniform mask when $c^\star$ is uniform. The reduction preserves the raw-word distribution as well, including the probability of invalid words and the equal multiplicities of valid mask representations. Because the external forgery message is fresh, simulated signing cannot overwrite the oracle cells for its context. A successful forgery consistent with the programmed cells therefore supplies the desired preimage. The auxiliary secret key can be disclosed without affecting this argument.

In the ROM, the reduction associates challenges with eligible first-oracle queries. In the QROM, the second-oracle address depends on the output of the first. We apply single-input measure-and-reprogram~\cite{C:DonFehMaj20} to obtain a first-oracle input and an independent tag. Together these determine the second address $(X,t)$. We refresh that cell before reconstructing the final forgery, bounding the disturbance separately rather than measuring a second oracle query. The terminal-output case is bounded by tag guessing; the proof also checks that the reconstructed input agrees with the extracted one. Sections~\ref{subsec:rom} and~\ref{subsec:qrom} give the respective reductions.

Each reduction protects its own component under its security hypothesis, even if the other key is disclosed. Their common-model consequence and the adaptive single-key exposure case are formalized in Section~\ref{subsec:robustness}. Signing and exposure queries remain classical in the quantum oracle model. The lattice argument uses the auxiliary scheme through the dedicated-key, encoding, efficiency and oracle interface, without assuming special algebraic properties or a particular distribution of auxiliary signatures.

\section{Preliminaries}\label{sec:preliminaries}
\subsection{Notation and Mathematical Background}\label{subsec:notation}
Let $\lambda$ be the security parameter and $[k]=\{1,\ldots,k\}$. Write $x\gets D$ for sampling from a distribution and $x\getsr S$ for uniform sampling from a finite set. For discrete laws statistical distance is $\Delta(P_1,P_2)=\tfrac12\sum_x|P_1(x)-P_2(x)|$; for quantum states trace distance is $\tfrac12\|\omega_1-\omega_2\|_1$, with $\|\cdot\|_1$ the trace norm. Logarithms are base two unless specified otherwise. For bit strings, $x\Vert y$ denotes concatenation, $\varepsilon$ the empty string, and $|x|$ the bit length. Let $\bot$ denote failure and $\RSframe(\cdot)$ an injective, length-delimited encoding of typed tuples.

\begin{namedparagraph}{Rings and norms}
Let $n$ be a power of two, $q\ge2$ an integer and $Y$ an indeterminate. Set
\[
 \RSring=\mathbb Z[Y]/(Y^n+1),\qquad
 \RSringq=\RSring/q\RSring,\qquad
 \mathbb Z_q=\mathbb Z/q\mathbb Z.
\]
We identify polynomials of degree less than $n$ with their coefficient vectors. We write $\|\cdot\|$ and $\langle\cdot,\cdot\rangle$ for the Euclidean norm and inner product on coefficient vectors (including concatenated vectors), and $\|\cdot\|_\infty$ for the largest absolute coefficient. Centered representatives modulo $q$ lie in $[-q/2,q/2)$.
\end{namedparagraph}

\begin{namedparagraph}{Random oracles}
Let $\ell_s,\ell_t,\ell_2$ denote the salt, tag and raw-word bit lengths. The lattice component uses independent random functions
\[
 H_1:\mathcal D_1\to\{0,1\}^{\ell_t},\qquad
 H_2:\mathcal D_2\to\{0,1\}^{\ell_2}.
\]
Their inputs encode $(X,\rho,u)$ and $(X,t)$, with context $X$, salt $\rho$, recovery field $u$ and tag $t$ (Section~\ref{sec:construction}). An $H_2$ output represents an unsigned big-endian integer in exactly $\ell_2$ bits, including leading zeros. For each resource bound we use finite, injectively padded domains of polynomial input length, with oracle values defined also on malformed inputs.

Let $H_A$ denote the auxiliary scheme's oracles (if any), independent of $H_1,H_2$, and write $\mathcal H=(H_1,H_2,H_A)$. Each function is shared by all parties. Oracle access is classical in the random oracle model (ROM); in the quantum random oracle model (QROM)~\cite{AC:BDFFLSZ11}, the adversary accesses $H$ via the unitary $|x,y\rangle\mapsto|x,y\oplus H(x)\rangle$. Signing and exposure queries and replies, and the final forgery, are classical in both models. Signing is atomic, with no access to intermediate states or timing information.
\end{namedparagraph}

\subsection{Signature Schemes and Assumption Robustness}\label{subsec:games}
A signature scheme $\Sigma=(\RSKeyGen,\RSSign,\RSVerify)$ generates $(pk,sk)$ on input $1^\lambda$, signs $m$ using $sk$, and verifies $(pk,m,\sigma)$ deterministically for fixed oracles. Key generation and signing may return $\bot$; verification rejects $\bot$. Correctness requires an accepted signature on a fixed admissible message with overwhelming probability over honest key generation and signing, including failures (Section~\ref{subsec:correctness} specifies the QTR experiment). Security, by contrast, is defined conditional on successful key generation.

\begin{namedparagraph}{Successful initialization}
Let $\mathcal K^{\mathrm{succ}}_\Sigma$ be the joint law of $(\mathcal H,pk,sk)$ after sampling the scheme's oracles and running key generation, conditioned on success. In particular, we retain the oracles of the successful invocation, rather than sampling new ones. For key-generation success probability $p_\Sigma>0$, the advantage in a game that returns zero on initialization failure is exactly $p_\Sigma$ times the conditioned advantage.

QTR generates dedicated component keys independently, writing $pk=(pk_L,pk_A)$ and $sk=(pk,sk_L,sk_A)$. Lattice key generation is oracle-independent and the auxiliary algorithms access only $H_A$. Successful initialization therefore factors into three independent distributions: the qualified lattice key law (Section~\ref{subsec:lattice}), the uniform lattice functions $(H_1,H_2)$, and the joint success-conditioned auxiliary key and oracle law.
\end{namedparagraph}

\begin{namedparagraph}{Auxiliary interface}
The public suite fixes component algorithms, parameters, identities and encodings independently of the received signature. The auxiliary scheme $\Sigma_A$ has fixed encoded signature length $L_A$ bytes and admits the framed messages of~\eqref{eq:contexts}. We use its unforgeability bound in the matching access model and successful initialization law; a failure-aware bound is divided by the auxiliary key-generation success probability $p_A$ (Section~\ref{subsec:aux}).
\end{namedparagraph}

Figure~\ref{fig:euf-game} defines the ordinary EUF-CMA game when $i=0$. For QTR, one may also fix a public protected index $i\in\{L,A\}$ and let the adversary obtain the other component's secret key $sk_{\bar i}$ at any time. Only the combined signing oracle is available; its log $\mathcal L$ includes failed requests.

\begin{figure}[tb]
\centering
\fbox{\begin{tabular}{@{}c@{\hspace{1em}}c@{}}
\pseudocode{%
 \textbf{Experiment }\mathsf{Game}_{\Sigma,i}^{\mathcal A}(1^\lambda)\\
 (\mathcal H,pk,sk)\gets\mathcal K^{\mathrm{succ}}_\Sigma\\
 \mathcal L\gets\varnothing\\
 (m^*,\sigma^*)\gets\mathcal A^{\mathsf{Sgn},\mathsf{Expose},\mathcal H}(pk)\\
 \pcreturn (m^*\notin\mathcal L)\ \land\\
 \quad \RSVerify^{\mathcal H}(pk,m^*,\sigma^*)=1
} &
\pseudocode{%
 \textbf{Oracle }\mathsf{Sgn}(m)\\
 \mathcal L\gets\mathcal L\cup\{m\}\\
 \pcreturn\RSSign^{\mathcal H}(sk,m)\\[0.4em]
 \textbf{Oracle }\mathsf{Expose}()\\
 \pcif i=0\ \pcreturn\bot\\
 \pcreturn sk_{\bar i}
}
\end{tabular}}
\caption{EUF-CMA ($i=0$) and fixed-component exposure ($i\in\{L,A\}$). Initialization uses the joint key/oracle distribution conditioned on successful generation.}\label{fig:euf-game}
\end{figure}

\begin{definition}[Existential unforgeability]\label{def:euf}
The EUF-CMA advantage of $\mathcal A$ against $\Sigma$ is
\[
 \RSAdv_{\Sigma}^{\mathrm{euf}}(\mathcal A)=\Pr[\mathsf{Game}_{\Sigma,0}^{\mathcal A}(1^\lambda)=1].
\]
The scheme is EUF-CMA secure in a specified model if this advantage is negligible for every probabilistic polynomial-time adversary in the ROM, or every quantum polynomial-time adversary in the QROM, respectively.
\end{definition}

\begin{definition}[Component-exposure security]\label{def:exposure}
For a fixed protected component $i\in\{L,A\}$, let
\[
 \RSAdv_{\Sigma,i}^{\mathrm{exp}}(\mathcal A)=\Pr[\mathsf{Game}_{\Sigma,i}^{\mathcal A}(1^\lambda)=1].
\]
The scheme is secure for protected component $i$ if this advantage is negligible for every efficient adversary in the specified model.
\end{definition}

\begin{definition}[Assumption robustness]\label{def:robustness}
Let $\mathsf{Hyp}_L$ and $\mathsf{Hyp}_A$ be hardness hypotheses in the same adversarial model. A signature scheme is assumption-robust with respect to $(\mathsf{Hyp}_L,\mathsf{Hyp}_A)$ if either hypothesis alone implies EUF-CMA security.
\end{definition}

Assumption robustness concerns ordinary EUF-CMA. Theorem~\ref{thm:robustness} also gives fixed-exposure security under the protected component's hypothesis. For adaptive single-key exposure, Corollary~\ref{cor:adaptive-exposure} shows security under both hypotheses; if only one holds, the probability of a successful forgery \emph{and} non-disclosure of that component's secret key is negligible. All guarantees concern fresh messages, not strong unforgeability.

\subsection{NTRU Lattices and Gaussian Sampling}\label{subsec:lattice}
For $h\in\RSringq$, define the public map and its kernel
\[
 F_h:\RSring^2\longrightarrow\RSringq,\quad
 F_h(s_1,s_2)=s_1+hs_2\bmod q,\qquad
 \Lambda_h=\ker F_h.
\]
The map is surjective, since $F_h(s_1,0)=s_1\bmod q$. Hence $\Lambda_h$ is a full-rank lattice in $\mathbb Z^{2n}$ of index (and determinant) $q^n$, and each fibre $F_h^{-1}(c)$ is a coset of $\Lambda_h$.

\begin{namedparagraph}{Trapdoor basis}
Let $f,g,F,G\in\RSring$ satisfy $fG-gF=q$ with $f$ invertible in $\RSringq$, and set $h=g/f\bmod q$. The columns of the ring matrix
\[
 \begin{pmatrix}g&G\\-f&-F\end{pmatrix}
\]
have image zero under $F_h$. The ring determinant is $q$, so the induced integral coefficient matrix has absolute determinant $q^n$. Its image is contained in $\Lambda_h$ and has the same index, hence the matrix gives a basis $B_{\mathrm{td}}$ of $\Lambda_h$. We order the first polynomial block before the second, with coefficients in recursive bit-reversal order within each block.
\end{namedparagraph}

\begin{namedparagraph}{Discrete Gaussians}
For $s>0$ and $\mu\in\mathbb R$, let
\[
 Z_s(\mu)=\sum_{k\in\mathbb Z} e^{-(k-\mu)^2/(2s^2)},\qquad
 D_{\mathbb Z,s,\mu}(k)=\frac{e^{-(k-\mu)^2/(2s^2)}}{Z_s(\mu)}.
\]
Write $D_{\mathbb Z^d,s}=D_{\mathbb Z,s,0}^{\otimes d}$. For two polynomial blocks $z=(s_1,s_2)\in\mathbb Z^{2n}$, we use widths $\boldsymbol\sigma=(\sigma_1,\sigma_2)$ with $\sigma_1,\sigma_2>0$ and weight
\[\RSgaussmass(z)=e^{-\|s_1\|^2/(2\sigma_1^2)-\|s_2\|^2/(2\sigma_2^2)}.\]
On a nonempty set $C\subseteq\mathbb Z^{2n}$ define
\[
 Z_{\boldsymbol\sigma}(C)=\sum_{z\in C}\RSgaussmass(z),\quad
 D_{\boldsymbol\sigma,C}(z)=\frac{\RSgaussmass(z)}{Z_{\boldsymbol\sigma}(C)}\quad(z\in C),
\]
with zero mass outside $C$. For $C=\mathbb Z^{2n}$ abbreviate the normalizer to $Z_{\boldsymbol\sigma}$ and the distribution to $D=\RSgaussdist$. Write $D(C)=\sum_{z\in C}D(z)$ for the probability of a set. In particular, $D_{\boldsymbol\sigma,F_h^{-1}(c)}$ is the law of $z\gets D$ conditioned on $F_h(z)=c$.
\end{namedparagraph}

\begin{namedparagraph}{Qualified key distribution}
Key generation enforces a suite-dependent trapdoor predicate for the normalization of Section~\ref{subsec:normalization} (concrete conditions in Section~\ref{subsec:params}). Let $\mathcal K_{\mathrm{qual}}$ be the joint law of $(h,sk_L)$ on successful qualified key generation and $\mathcal K_{\mathrm{qual}}^{\mathrm{pk}}$ its public marginal. For rejection sampling from independent base candidates, the accepted law is the candidate law conditioned on successful generation and qualification. Any further screening or selection is part of the specified generator. Qualification is a key-generation condition, not a public-key syntax test. The hardness challenge uses its public marginal; local simulations use the joint law (Appendix~\ifnum\RSAppendices=1\ref{app:key-law}\else C\fi{} gives the concrete generator).
\end{namedparagraph}

\subsection{Computational Hardness Assumptions}\label{subsec:assumptions}
Our lattice assumption is a short-preimage problem for a uniform target under a public key drawn from the qualified generator. Inhomogeneous SIS problems with NTRU-distributed keys also arise in the analysis of Falcon~\cite{EC:FGGJK26}. Here the target is uniform in $\RSringq$; the key distribution is part of the assumption and need not be uniform.

\begin{definition}[Qualified RISIS]\label{def:risis}
Let $\beta>0$ be a norm bound and $\tau\ge1$ an integer. The $\tau$-target qualified ring inhomogeneous short integer solution (RISIS) experiment is defined in Figure~\ref{fig:risis-game}. Its advantage $\epsilon_{\tau\text{-}\mathrm{RISIS},\mathrm{qual}}(\mathcal B;\beta)$ is the probability that solver $\mathcal B$ wins the experiment. For $\tau=1$ we write $\epsilon_{\mathrm{RISIS},\mathrm{qual}}$.
\end{definition}

\begin{figure}[tb]
\centering
\fbox{\pseudocode{%
 \textbf{Experiment }\mathsf{RISIS}_{\mathrm{qual},\tau}^{\mathcal B}(1^\lambda)\\
 h\gets\mathcal K_{\mathrm{qual}}^{\mathrm{pk}}\\
 \pcfor j\in[\tau]\ \pcdo\ c_j\getsr\RSringq\\
 (j,z)\gets\mathcal B(h,c_1,\ldots,c_\tau)\\
 \pcif j\notin[\tau]\ \lor\ z\notin\RSring^2\ \pcreturn 0\\
 \pcreturn F_h(z)=c_j\ \land\ \|z\|\le\beta
}}
\caption{Qualified short-preimage experiment. The solver receives no trapdoor and returns a classical index and response. For one target the index is implicit.}\label{fig:risis-game}
\end{figure}

\begin{RSassumption}[Qualified RISIS hardness]\label{ass:risis}
For the specified parameter family, qualified key law and norm bound $\beta$, the single-target qualified RISIS advantage is negligible for every efficient solver in the indicated classical or quantum model.
\end{RSassumption}

\begin{namedparagraph}{Multiple targets}
Given a $\tau$-target solver $\mathcal B$, a single-target solver $\mathcal B'$ inserts its challenge at an independent uniform index in $[\tau]$, samples the other $\tau-1$ targets independently and uniformly in $\RSringq$, and runs $\mathcal B$. The targets are independent and uniform, independent of the key and solver's initial state. The insertion index is independent of the list and the solver's output. Returning a valid response only when its index matches the inserted challenge gives
\[
 \epsilon_{\mathrm{RISIS},\mathrm{qual}}(\mathcal B';\beta)
 =\frac{\epsilon_{\tau\text{-}\mathrm{RISIS},\mathrm{qual}}(\mathcal B;\beta)}{\tau}.
\]
For bounded uniform draws with retry cap $J$, multiply the right-hand side by the probability $\alpha_{\mathrm{list}}\ge1-\tau2^{-J}$ of successful list generation (\ifnum\RSAppendices=1 Lemma~\ref{lem:bounded-target-list}\else Appendix~B.3\fi{}). Polynomial-size explicit target lists therefore require no additional asymptotic hardness assumption (with a polynomial cap ensuring negligible sampling failure). We retain the multi-target advantage in the concrete ROM bound; the QROM reduction uses one target.
\end{namedparagraph}

The RISIS experiment supplies no external random oracle. All functions used by a solver must be realized within its resource bound; for bounded quantum queries on finite bit-string domains one can use sufficiently high-wise independent functions~\cite{FOCS:Zhandry12}. The reductions in Section~\ref{sec:security} account for these calls and for errors of bounded initialization.

The homogeneous variant, qualified ring-SIS (RSIS), uses the same public key distribution but asks for a nonzero $z\in\Lambda_h$ with $\|z\|\le B_{\mathrm{SIS}}$. Write $\epsilon_{\mathrm{RSIS},\mathrm{qual}}(\mathcal B;B_{\mathrm{SIS}})$ for the success probability. Unlike RSIS, RISIS does not exclude the zero vector when the target is zero. Our concrete RISIS-to-RSIS reduction changes the norm bound\ifnum\RSAppendices=1{} (Appendix~\ref{app:hardness})\fi.

\begin{namedparagraph}{Parameter families}
Asymptotically we use polynomial representation lengths and target budgets, efficient component algorithms and inverse-polynomial success probabilities for key laws realized by conditional sampling. Sections~\ref{sec:construction} and~\ref{sec:security} state the acceptance, entropy and error conditions; Section~\ref{sec:instantiations} treats fixed suites. To conclude unforgeability, the auxiliary branch assumes compatible auxiliary EUF-CMA security, and the lattice branch assumes qualified RISIS hardness; neither needs the other hardness hypothesis.
\end{namedparagraph}

\section{Compact Assumption-Robust Signatures}\label{sec:construction}
% M06: construction and reviewer-oriented exposition.
We formalize the quantized encoding from Section~\ref{subsec:qtr}, then establish the public-normalized sampling law needed for the simulator. The signing and verification algorithms use these ingredients together.

\subsection{Quantized-Target Encoding}\label{subsec:encode}
\begin{namedparagraph}{Encoding}
Let $\rho\in\{0,1\}^{\ell_s}$ be the salt and $u\in\{0,1\}^{8P}$ the $P$-byte recovery field. We use a radix $2\le b\le q$, with $b$ an integer, and require
\begin{equation}\label{eq:qtr-capacity}
  2^{\ell_s+8P}\le b^n
\end{equation}
so that every bit string $\rho\Vert u$, interpreted as an unsigned big-endian integer $J$, has a base-$b$ expansion $J=\sum_{i=0}^{n-1}d_i b^i$ with $0\le d_i<b$. We place the $b$ possible digit values at evenly spaced residues up to integer rounding: digit $j$ is represented by $e_j=\lfloor jq/b\rfloor$ for $0\le j<b$. The encoding is
\begin{equation}\label{eq:qtr-encoding}
  E(\rho,u)=\sum_{i=0}^{n-1}e_{d_i}Y^i\in\RSringq.
\end{equation}
To make the decoding intervals disjoint, we choose an integer radius $r\ge0$ satisfying
\begin{equation}\label{eq:qtr-separation}
  2r<\lfloor q/b\rfloor.
\end{equation}
\end{namedparagraph}

\begin{namedparagraph}{Decoding}
For $x,y\in\mathbb Z_q$, write $d_q(x,y)=\min_{k\in\mathbb Z}|x-y+kq|$ for cyclic distance, using any integer representatives. Given $y=\sum_{i=0}^{n-1}y_iY^i\in\RSringq$, decode each coefficient to the unique $e_{d_i}$ at distance at most $r$, if such a symbol exists; otherwise return $\bot$. Recover $J=\sum_i d_ib^i$ and reject unused encodings, namely $J\ge 2^{\ell_s+8P}$. The decoder $\mathsf{Decode}(y)$ returns $(\rho,u)$ from the $(\ell_s+8P)$-bit representation of $J$, retaining leading zeros.
\end{namedparagraph}

Decoding does not require searching the alphabet. For a representative $0\le x<q$, put $j=\lfloor bx/q\rfloor$. Since $e_j\le x\le e_{j+1}$ (with $e_b=q$), it suffices to test $e_j$ and $e_{(j+1)\bmod b}$. The decoder uses $O(n)$ symbol comparisons and polynomial-bit integer arithmetic.

Let $\mathsf{Center}$ denote the coefficientwise centered lift of Section~\ref{subsec:notation}.
\Needspace{5\baselineskip}
\begin{lemma}[Unique recovery]\label{lem:qtr-recovery}
Under~\eqref{eq:qtr-capacity} and~\eqref{eq:qtr-separation}, for every payload $(\rho,u)$ and $y\in\RSringq$,
\[
  \mathsf{Decode}(y)=(\rho,u)
  \quad\Longleftrightarrow\quad
  \|\mathsf{Center}(E(\rho,u)-y)\|_\infty\le r.
\]
In particular, $\mathsf{Decode}(E(\rho,u)-s_1)=(\rho,u)$ for every $s_1\in\RSring$ with $\|s_1\|_\infty\le r$, with subtraction in $\RSringq$.
\end{lemma}
\begin{proof}
Put $e_b=q$. All gaps $e_{j+1}-e_j$, including the wraparound gap, are at least $\lfloor q/b\rfloor>2r$. Hence the radius-$r$ regions of distinct symbols are disjoint. Decoding returns $(\rho,u)$ exactly when every coefficient of $y$ lies in the region of its corresponding coefficient in $E(\rho,u)$: this is the centered-error condition, and the recovered integer is in the valid range. The last assertion follows from $r<q/2$.
\end{proof}

\begin{namedparagraph}{Capacity and decoding radius}
For fixed $n,b,\ell_s$ with $b^n\ge 2^{\ell_s}$, the largest whole-byte recovery field for this encoding is
\begin{equation}\label{eq:qtr-max-capacity}
  P_{\max}=\left\lfloor\frac{n\log_2 b-\ell_s}{8}\right\rfloor.
\end{equation}
For $2r<q$, any scalar cyclic code correcting all errors of magnitude at most $r$ uses disjoint regions of $2r+1$ residues per symbol. Its alphabet can therefore have at most $\lfloor q/(2r+1)\rfloor$ symbols, a bound attained by our floor-spaced encoding when this number is at least two. Equivalently, the largest radius for radix $b$ is
\[
  r_{\max}=\left\lfloor\frac{\lfloor q/b\rfloor-1}{2}\right\rfloor.
\]
This optimality concerns the scalar alphabet, not arbitrary vector codes. A larger radix increases recovery capacity at the cost of a smaller admissible radius. The first response polynomial must satisfy this radius, while the second must fit the transmitted representation.
\end{namedparagraph}

\subsection{Public-Normalized Preimage Sampling}\label{subsec:normalization}
We use a product Gaussian $D=\RSgaussdist$ with separate widths $\sigma_1,\sigma_2$, following ellipsoidal hash-and-sign sampling~\cite{C:ETWY22}. Besides producing short preimages, we need to simulate signing without the trapdoor. In a bounded signing loop, it is not enough to reproduce the response conditioned on success: we must reproduce failure probabilities as well.

Write $Z$ for the random response and put $K=q^n$. The Gaussian mass of the fibre at $c$ is $m_h(c)=\Pr_{z\gets D}[F_h(z)=c]$. Drawing a uniform target and sampling exactly from its conditional Gaussian gives
\[
 \Pr[Z=z]=\frac{D(z)}{K m_h(F_h(z))}.
\]
Low-mass fibres are thus overrepresented unless all fibre masses are equal. Retaining a preimage at $c$ with probability $Km_h(c)/C_0$, for a sufficiently large public constant $C_0$, would give accepted mass $D(z)/C_0$ at $z$. We implement this correction without evaluating $m_h(c)$: the scalar normalizers arising in recursive sampling suffice.

\begin{namedparagraph}{Recursive proposals}
Put $W_g=\operatorname{diag}(\sigma_1^{-1}I_n,\sigma_2^{-1}I_n)$; let $\nu_j$ be the inverse Gram--Schmidt lengths of $W_gB_{\mathrm{td}}$. Fix a particular preimage $z_c$, e.g., $(\mathsf{Center}(c),0)$. Every preimage is uniquely $z=z_c+B_{\mathrm{td}}k$ for $k\in\mathbb Z^{2n}$. The recursive sampler~\cite{STOC:GPV08} draws $k_{2n},\ldots,k_1$ in reverse order, using a scalar Gaussian of width $\nu_j$ and center $\mu_j$ determined by $k_{j+1},\ldots,k_{2n}$ (\ifnum\RSAppendices=1 Lemma~\ref{lem:ordered-basis}\else Appendix~A\fi{}).
\end{namedparagraph}

Writing $Z_j=Z_{\nu_j}(\mu_j)$, the Gram--Schmidt decomposition gives $\|W_gz\|^2=\sum_j(k_j-\mu_j)^2/\nu_j^2$. Multiplying the scalar conditional probabilities yields
\begin{equation}\label{eq:proposal-law}
 Q_c(z)=\frac{\RSgaussmass(z)}{\prod_{j=1}^{2n} Z_j},\qquad F_h(z)=c.
\end{equation}
It has zero mass off the fibre. Even at a fixed target, the denominator depends on the sampled path, so the proposal need not be the conditional Gaussian. We first use exact scalar draws and rejection decisions; finite arithmetic errors are treated separately.

\begin{namedparagraph}{Public normalization}
The rejection correction of Brakerski et al.~\cite[Sec.~5.2]{STOC:BLPRS13}, retaining a proposal with probability $\prod_j Z_j/Z_{\nu_j}(0)$, removes path dependence. Recent compact lattice signatures also use rejection correction~\cite{EPRINT:ZJRYYW25,EPRINT:YanZha26}; in particular, Falcon++ uses fresh targets and analyzes clipped rejection. Here we need an exact, unclipped law with a normalization common to all qualified keys. Under a uniform target, the corrected response mass is $D(z)/C_{\mathrm{td}}$, where the scale
\[
 C_{\mathrm{td}}=\frac{K\prod_j Z_{\nu_j}(0)}{Z_{\boldsymbol\sigma}}.
\]
depends on the trapdoor. In particular, even if the accepted response law is the same for all keys, their trial success probabilities may differ. We fix a public envelope $C_0\ge1$ independent of the key and qualify trapdoors by
\begin{equation}\label{eq:qualification}
 \prod_{j=1}^{2n}\coth(\pi^2\nu_j^2)\le C_0.
\end{equation}
We retain a single proposal with probability
\begin{equation}\label{eq:correction}
 \alpha_c(z)=\frac{K\prod_j Z_j}{C_0 Z_{\boldsymbol\sigma}}
 =\left(\prod_j\frac{Z_j}{Z_{\nu_j}(0)}\right)\frac{C_{\mathrm{td}}}{C_0}.
\end{equation}
The first factor corrects the recursive proposal; the second replaces its trapdoor-dependent scale by $C_0$. Neither factor is clipped. On rejection the sampler returns $\bot$, rather than repeating at the same target.
\end{namedparagraph}

\Needspace{5\baselineskip}
\begin{lemma}[Corrected preimage sampling]\label{lem:corrected-sampling}
Under~\eqref{eq:qualification}, the correction probability in~\eqref{eq:correction} belongs to $[0,1]$. At a fixed target $c$ the subprobability of returning $z$ is
\begin{equation}\label{eq:fixed-target-law}
 \frac{K}{C_0}D(z)\,\mathbf1_{\{F_h(z)=c\}}.
\end{equation}
\end{lemma}
\begin{proof}
By \ifnum\RSAppendices=1 Lemma~\ref{lem:scalar-mass}\else Appendix~A\fi{}, $Z_j\le Z_{\nu_j}(0)$, and $Z_{\nu_j}(0)\le\sqrt{2\pi}\nu_j\coth(\pi^2\nu_j^2)$. The weighted basis has determinant $K/(\sigma_1\sigma_2)^n$ in absolute value (Section~\ref{subsec:lattice}). Since the product of its Gram--Schmidt lengths equals that determinant, and $Z_s(0)\ge\sqrt{2\pi}s$, we have
\[
 K\prod_j\sqrt{2\pi}\nu_j=(2\pi\sigma_1\sigma_2)^n\le Z_{\boldsymbol\sigma}.
\]
The qualification condition now gives $K\prod_j Z_j\le C_{\mathrm{td}}Z_{\boldsymbol\sigma}\le C_0Z_{\boldsymbol\sigma}$, so~\eqref{eq:correction} is a probability. Multiplying the proposal mass~\eqref{eq:proposal-law} by this probability gives~\eqref{eq:fixed-target-law}.
\end{proof}
Summing~\eqref{eq:fixed-target-law} over the fibre gives acceptance probability $Km_h(c)/C_0$. Conditional on acceptance at this target, the response follows $D_{\boldsymbol\sigma,F_h^{-1}(c)}$ exactly. The lower acceptance of low-mass fibres compensates for their bias when the target is uniform. Repeating at a fixed target until acceptance would lose this effect. In QTR a rejected proposal ends the trial; the next trial draws a new salt. \ifnum\RSAppendices=1 Lemmas~\ref{lem:exact-envelope} and~\ref{lem:reciprocal-geometry}\else Appendix~A\fi{} give the sharp envelope and the reciprocal geometry used for concrete qualification.

\begin{namedparagraph}{From raw oracle words to targets}
The second oracle returns bits, not ring elements. Interpreting its $\ell_2$-bit output $w$ as an unsigned big-endian integer, put $T=K\lfloor 2^{\ell_2}/K\rfloor>0$. Define the bijection $I:\RSringq\to\{0,\ldots,K-1\}$ by $I(a)=\sum_{i=0}^{n-1}a_iq^i$, with coefficients $a_i\in\{0,\ldots,q-1\}$. The decoder $\mathsf{Mask}(w)$ returns $a(w)=I^{-1}(w\bmod K)$ for $w<T$ and $\bot$ otherwise. A uniform word is valid with probability $\gamma=T/2^{\ell_2}$. Every mask has exactly $T/K$ valid words, so conditional on validity the target $a(w)+e$ is uniform for any fixed offset $e$.
\end{namedparagraph}

Let $\mathcal P_{\mathrm{acc}}:\RSring^2\to\{0,1\}$ be the public response predicate and $\mathcal S_{\mathrm{acc}}=\{z\in\RSring^2:\mathcal P_{\mathrm{acc}}(z)=1\}$ its acceptance set. Section~\ref{subsec:algorithms} specifies the norm, recovery and canonical encoding checks; for the sampling result all that matters is that this set depends on the suite, not on the key or target.

A refreshed trial succeeds exactly when the raw word is valid, the corrected sampler returns a preimage, and the public predicate accepts it. The reduction must simulate the joint law of this response and the raw word, not just the decoded mask.

\Needspace{5\baselineskip}
\begin{samepage}
\begin{theorem}[Public-normalized sampling]\label{thm:public-law}
Fix a qualified key and an offset $e\in\RSringq$. Draw an independent uniform raw word $W_{\mathrm{raw}}$ and, if valid, a corrected preimage of $a(W_{\mathrm{raw}})+e$. Write $Z$ for the random response and $\RSaccept$ for the acceptance event. Accept only if the response lies in $\mathcal S_{\mathrm{acc}}$. For each $0\le w<2^{\ell_2}$ and $z\in\mathbb Z^{2n}$, the joint accepted law is
\begin{align}\label{eq:joint-public-law}
 \Pr[\RSaccept,W_{\mathrm{raw}}=w,Z=z]
 &=\frac{K D(z)}{2^{\ell_2} C_0}\,\mathbf1_{\{z\in\mathcal S_{\mathrm{acc}}\}}\nonumber\\[-2pt]
 &\quad\cdot\mathbf1_{\{w<T,\ a(w)=F_h(z)-e\}}.
\end{align}
In particular,
\begin{equation}\label{eq:public-law}
 \Pr[\RSaccept,Z=z]=\frac{\gamma}{C_0}D(z)\,\mathbf1_{\{z\in\mathcal S_{\mathrm{acc}}\}}.
\end{equation}
The trial succeeds with probability $p=(\gamma/C_0)D(\mathcal S_{\mathrm{acc}})$, independent of the qualified key and offset. If $p>0$, the accepted response follows $D\mid\mathcal S_{\mathrm{acc}}$; given that response, the raw word is uniform among its $T/K$ compatible representatives.
\end{theorem}
\end{samepage}
\begin{proof}
A valid word $w$ occurs with probability $2^{-\ell_2}$. Applying Lemma~\ref{lem:corrected-sampling} at $a(w)+e$ and including the public predicate gives~\eqref{eq:joint-public-law}; invalid words contribute no mass. For a fixed $z$, exactly $T/K$ valid words decode to $F_h(z)-e$. Summing their equal masses gives~\eqref{eq:public-law}, and summing over $z$ gives $p$. For $p>0$, conditioning on success yields $D\mid\mathcal S_{\mathrm{acc}}$; the equal masses of compatible words also give the stated uniform conditional distribution.
\end{proof}

\begin{namedparagraph}{Public generation and repeated trials}
Theorem~\ref{thm:public-law} lets the simulator reverse the order of generation. Conditional on success, for $p>0$, it draws a response first and then a compatible raw word:
\begin{equation}\label{eq:public-raw-lift}
 \begin{aligned}
 z&\gets D\mid\mathcal S_{\mathrm{acc}},\\
 j&\getsr\{0,\ldots,T/K-1\},\\
 w&=I(F_h(z)-e)+Kj.
 \end{aligned}
\end{equation}
This requires the public key but no trapdoor. The accepted target is determined by $z$ and need not be uniform. The same law holds for fixed salt, tag and recovery field if the raw word is independent of them. The simulator uses this conditional law together with the public success probability $p$.
\end{namedparagraph}

Let $R_\star$ be the public trial cap. With independently refreshed trials, the mass of returning $z$ at trial $j\in[R_\star]$ is $(1-p)^{j-1}$ times~\eqref{eq:public-law}, and the abort probability is $(1-p)^{R_\star}$. Actual signing uses shared random oracles, so independence is not automatic. Section~\ref{sec:security} relates the two experiments. The finite sampler's statistical error is bounded in \ifnum\RSAppendices=1 Lemma~\ref{lem:finite-corrected-sampling}\else Appendix D.2\fi{}.

\subsection{The QTR Construction}\label{subsec:algorithms}
Let $\Sigma_A=(\mathsf{KeyGen}_A,\mathsf{Sign}_A,\mathsf{Verify}_A)$ be an auxiliary signature scheme with fixed encoded length $L_A$ bytes. The construction operates on this byte representation and does not use any algebraic structure of the auxiliary signature.

\begin{namedparagraph}{Split and join}
The operation $\mathsf{Split}$ places the first $\min(P,L_A)$ bytes of the auxiliary signature in $u$, padded to $P$ bytes with zeros when necessary, and leaves the remaining bytes in $v$. Its partial inverse $\mathsf{Join}$ checks both lengths and any zero padding before recovering the original $L_A$ bytes. Thus complete recovery ($L_A\le P$) is simply the case $v=\varepsilon$; partial recovery leaves a suffix of $\max(0,L_A-P)$ bytes.
\end{namedparagraph}

For a fixed suite identifier $\mathsf{sid}$, canonical component public keys $pk_L,pk_A$ and an external message $m$, define
\begin{equation}\label{eq:contexts}
 M=\RSframe(\mathsf{sid},pk_L,pk_A,m),\qquad X=\RSframe(M,v).
\end{equation}
The suite identifier binds the component algorithms, parameters, encodings and any component-specific domain label. Sign first authenticates $M$ under the auxiliary key, splits the resulting signature, and only then forms $X$. This order avoids circularity and binds the transmitted suffix to the lattice component. Injective framing of the suite, both keys and external message is also used in the freshness arguments of Section~\ref{sec:security}.

\begin{namedparagraph}{Response representation}
Only $s_2$ is sent. Let $\mathsf{Enc}_2$ be a deterministic public partial encoder from $\RSring$ to $8B_{\mathrm{enc}}$ bits, with partial inverse $\mathsf{Dec}_2$. We require $\mathsf{Dec}_2(\mathsf{Enc}_2(s))=s$ on the encoder's domain and $\mathsf{Enc}_2(\mathsf{Dec}_2(\xi))=\xi$ on the decoder's domain, so accepted encodings are canonical. Together with the suite's integer coefficient bound $B_{\mathrm{coef}}$, these define the public predicate of Theorem~\ref{thm:public-law}:
\begin{equation}\label{eq:accept-predicate}
 \begin{aligned}
 \mathcal P_{\mathrm{acc}}(s_1,s_2)=1\quad\Longleftrightarrow\quad
 &\|(s_1,s_2)\|\le\beta,\quad \|s_1\|_\infty\le r,\\
 &\max(\|s_1\|_\infty,\|s_2\|_\infty)\le B_{\mathrm{coef}},\\
 &\mathsf{Enc}_2(s_2)\ne\bot.
 \end{aligned}
\end{equation}
These checks ensure shortness, recovery and representability; none depends on the target or on the key. The concrete partial codec is given in \ifnum\RSAppendices=1 Lemma~\ref{lem:canonical-response-codec}\else Appendix D.1\fi{}.
\end{namedparagraph}

\begin{namedparagraph}{Signature format}
The packer $\mathsf{Pack}$ concatenates the expected suite header, tag $t$, encoded response $\xi=\mathsf{Enc}_2(s_2)$, and suffix $v$ in that order. The suite is fixed externally, not by an untrusted header. For a non-byte-aligned tag, append zero bits on the right to the next byte boundary. The parser $\mathsf{Parse}$ checks the suite header, total length and these padding bits before returning $(t,\xi,v)$.
\end{namedparagraph}

\begin{namedparagraph}{Keys and algorithms}
Figure~\ref{fig:robust-sign} gives the algorithms. The generators $\mathsf{KeyGen}_L$ and $\mathsf{KeyGen}_A$ return the qualified lattice and auxiliary key pairs, respectively, or $\bot$. The lattice public key $pk_L=\mathsf{Serialize}_L(h)$ is an efficient deterministic canonical encoding of $h$, with no additional randomness or data; $\mathsf{PublicRingKey}$ inverts it on valid keys. The public-key parser checks canonical encodings and suite-specific syntax, not secret trapdoor qualification. The signing key contains both public keys and both secret keys for forming~\eqref{eq:contexts}.

Sign computes the auxiliary signature once, outside the lattice loop. Each of the at most $R_\star$ lattice trials invokes $\mathsf{Corrected}$ at most once (Lemma~\ref{lem:corrected-sampling}). Verify uses the transmitted tag to decode the mask before recovering $(\rho,u)$, then reconstructs $s_1$ and the auxiliary signature and checks both components. In Verify, failure of any parser, $\mathsf{PublicRingKey}$, $\mathsf{Dec}_2$, $\mathsf{Mask}$, $\mathsf{Decode}$ or $\mathsf{Join}$ causes immediate rejection.
\end{namedparagraph}

\ifnum\fullversion=1
  \begin{figure}[!t]
\else
  \begin{figure}[!t]
\fi
\centering
% Measure each algorithm so the frame follows the contents in both page formats.
\newsavebox{\QTRKeyGenBox}
\newsavebox{\QTRSignBox}
\newsavebox{\QTRVerifyBox}
\newlength{\QTRAlgorithmWidth}
\sbox{\QTRKeyGenBox}{\pseudocode{%
 \textbf{KeyGen}(1^\lambda)\\
 k_L\gets\mathsf{KeyGen}_L(1^\lambda);\quad k_A\gets\mathsf{KeyGen}_A(1^\lambda)\\
 \pcif k_L=\bot\ \lor\ k_A=\bot:\ \pcreturn\bot\\
 (pk_L,sk_L)\gets k_L;\quad (pk_A,sk_A)\gets k_A\\
 pk\gets(pk_L,pk_A);\quad \pcreturn (pk,(pk,sk_L,sk_A))
}}
\sbox{\QTRSignBox}{\pseudocode{%
 \textbf{Sign}(sk,m)\\
 ((pk_L,pk_A),sk_L,sk_A)\gets sk\\
 M\gets\RSframe(\mathsf{sid},pk_L,pk_A,m)\\
 \sigma_A\gets\mathsf{Sign}_A(sk_A,M)\\
 \pcif \sigma_A=\bot:\ \pcreturn\bot\\
 \pcif |\sigma_A|\ne 8L_A:\ \pcreturn\bot\\
 (u,v)\gets\mathsf{Split}(\sigma_A)\\
 X\gets\RSframe(M,v)\\
 \pcfor j\in[R_\star]\ \pcdo\\
 \quad \rho\getsr\{0,1\}^{\ell_s}\\
 \quad t\gets H_1(X,\rho,u)\\
 \quad a\gets\mathsf{Mask}(H_2(X,t))\\
 \quad \pcif a=\bot:\ \textbf{continue}\\
 \quad z\gets\mathsf{Corrected}(sk_L,a+E(\rho,u))\\
 \quad \pcif z=\bot:\ \textbf{continue}\\
 \quad \pcif \mathcal P_{\mathrm{acc}}(z)=0:\ \textbf{continue}\\
 \quad (s_1,s_2)\gets z\\
 \quad \pcreturn\mathsf{Pack}(\mathsf{sid},t,\mathsf{Enc}_2(s_2),v)\\
 \pcreturn\bot
}}
\sbox{\QTRVerifyBox}{\pseudocode{%
 \textbf{Verify}(pk,m,\sigma)\\
 \pcif \text{invalid public-key syntax}:\\
 \quad \pcreturn 0\\
 (pk_L,pk_A)\gets pk\\
 h\gets\mathsf{PublicRingKey}(pk_L)\\
 (t,\xi,v)\gets\mathsf{Parse}(\sigma)\\
 s_2\gets\mathsf{Dec}_2(\xi)\\
 M\gets\RSframe(\mathsf{sid},pk_L,pk_A,m)\\
 X\gets\RSframe(M,v)\\
 a\gets\mathsf{Mask}(H_2(X,t))\\
 (\rho,u)\gets\mathsf{Decode}(hs_2-a)\\
 \pcif t\ne H_1(X,\rho,u):\ \pcreturn 0\\
 s_1\gets\mathsf{Center}(a+E(\rho,u)-hs_2)\\
 \sigma_A\gets\mathsf{Join}(u,v)\\
 \pcreturn \mathcal P_{\mathrm{acc}}(s_1,s_2)\\
 \qquad \land\mathsf{Verify}_A(pk_A,M,\sigma_A)
}}
% Keep a small gutter on either side of the separating rule.
\setlength{\QTRAlgorithmWidth}{\dimexpr\wd\QTRSignBox+\wd\QTRVerifyBox+12pt+\fboxrule\relax}
\ifdim\wd\QTRKeyGenBox>\QTRAlgorithmWidth
  \setlength{\QTRAlgorithmWidth}{\wd\QTRKeyGenBox}
\fi
\fbox{\begin{minipage}{\QTRAlgorithmWidth}
\centering
\usebox{\QTRKeyGenBox}
\par\smallskip\hrule\smallskip
\noindent\hfill\begin{minipage}[t]{\wd\QTRSignBox}
\vspace{0pt}\centering\usebox{\QTRSignBox}
\end{minipage}\hfill\vrule width\fboxrule\hfill\begin{minipage}[t]{\wd\QTRVerifyBox}
\vspace{0pt}\centering\usebox{\QTRVerifyBox}
\end{minipage}\hfill\null
\end{minipage}}
\caption{QTR key generation, signing and verification for the fixed suite. $|\sigma_A|$ is the bit length. KeyGen uses independent component randomness and the qualified lattice generator of Section~\ref{subsec:assumptions}. Failed parsing, decoding or joining in Verify returns zero; the header must match the expected suite.}\label{fig:robust-sign}\label{fig:robust-verify}
\end{figure}
\subsection{Correctness}\label{subsec:correctness}
There are two correctness questions: does a returned signature verify, and how likely is the signer to return one within its cap? Assume~\eqref{eq:qtr-capacity},~\eqref{eq:qtr-separation} and~\eqref{eq:qualification} hold. We consider one honest invocation on a fixed admissible external message, with no prior queries to $H_1,H_2$, exact public operations, canonical parsing and independent uniform salts.

For an asymptotic family, require negligible key-generation and auxiliary correctness failures (including invalid auxiliary signature lengths on the framed messages), and negligible per-trial statistical deviation of the implemented corrected sampler, including rejection. Let $p=(\gamma/C_0)D(\mathcal S_{\mathrm{acc}})$ be the ideal refreshed-trial success probability. We require a polynomial cap $R_\star$, superlogarithmic salt and tag lengths, and $pR_\star=\omega(\log\lambda)$.

\begin{samepage}
\begin{theorem}[Correctness]\label{thm:correctness}
Under the parameter and sampling conditions of Section~\ref{subsec:correctness}, including its asymptotic failure and cap conditions, QTR is correct with overwhelming probability for an honest single invocation on a fixed admissible message with no prior lattice-oracle queries. With exact corrected sampling and public operations, every honestly returned signature verifies if key generation succeeds and the auxiliary signature is valid.
\end{theorem}
\end{samepage}
\begin{proof}
\begin{namedparagraph}{Verification correctness}
Canonical parsing and the codec inverse identities of Section~\ref{subsec:algorithms} (\ifnum\RSAppendices=1 Lemma~\ref{lem:canonical-response-codec}\else Appendix D.1\fi{} for the concrete codec) recover the original $t,v,s_2$. The verifier obtains the same mask $a$. The accepted preimage satisfies $s_1+hs_2=a+E(\rho,u)$ in $\RSringq$, with $\|s_1\|_\infty\le r$. Lemma~\ref{lem:qtr-recovery} therefore recovers $(\rho,u)$, and $r<q/2$ ensures that centering recovers the original integer $s_1$. The recomputed tag agrees and the public predicate holds for the recovered pair. Since $v$ is unchanged, $\mathsf{Join}$ returns the original auxiliary signature, which verifies on $M$ by hypothesis.
\end{namedparagraph}
\begin{namedparagraph}{Signing failure}
Let $\mathsf{Fail}$ be failure of key generation, honest signing or verification. Bound key-generation failure by $\epsilon_{\mathrm{KG}}$, and auxiliary failure (including invalid length or rejection on $M$) conditional on successful key generation by $\epsilon_{A,\mathrm{corr}}$. Let $\delta_{\mathrm{sign}}$ uniformly bound the statistical deviation of an implemented corrected trial from the ideal one, including rejection (zero for the ideal sampler).

Condition on successful key generation and a valid honestly generated auxiliary signature. The context and payload are independent of $H_1,H_2$ because lattice key generation is oracle-independent and auxiliary algorithms use only $H_A$. Sample $R_\star$ independent salts, uniform tags and fresh raw words, including unused trials, for an ideal refreshed experiment. Couple these values with the actual oracles by lazy sampling: until a salt or tag repeats, all queried addresses are distinct in their respective domains and the trial values agree. A union bound gives repetition probability at most $\binom{R_\star}{2}(2^{-\ell_s}+2^{-\ell_t})$. In the refreshed experiment each trial succeeds independently with probability $p$ by Theorem~\ref{thm:public-law}, so cap exhaustion has probability $(1-p)^{R_\star}$. Coupling each finite corrected sampler to the ideal one, conditional on its target and reached history, adds at most $R_\star\delta_{\mathrm{sign}}$. Including the initialization and auxiliary failures gives
\begin{equation}\label{eq:correctness-bound}
\begin{aligned}
 \Pr[\mathsf{Fail}]\le{}&\epsilon_{\mathrm{KG}}+\epsilon_{A,\mathrm{corr}}+(1-p)^{R_\star}\\
 &+\binom{R_\star}{2}(2^{-\ell_s}+2^{-\ell_t})+R_\star\delta_{\mathrm{sign}}.
\end{aligned}
\end{equation}
The cap term is at most $e^{-pR_\star}$ and hence negligible. The repetition and numerical terms remain negligible under the polynomial cap and the stated salt, tag and sampler conditions. The first two terms are negligible by hypothesis, giving asymptotic correctness.
\end{namedparagraph}
\end{proof}
For fixed suites, Section~\ref{sec:instantiations} uses the finite bound~\eqref{eq:correctness-bound}, with the numerical error from \ifnum\RSAppendices=1 Lemma~\ref{lem:finite-corrected-sampling}\else Appendix D.2\fi{}. This is a bound for one honest execution; it does not model signing in an adaptive adversarial oracle transcript, which is treated in Section~\ref{sec:security}.

\subsection{Communication Complexity}\label{subsec:communication}
We count detached signature bytes with both public keys already available to the verifier. To isolate the saving due to recovery, compare with independent composition using the same response-codec budget, the same single shared suite header, and an explicit salt of length $\ell_t$ (the length of the QTR tag).
\begin{proposition}[Signature length]\label{prop:communication}
For a header of $B_{\mathrm{hdr}}$ bytes, let $L_{\mathrm{lat}}=B_{\mathrm{hdr}}+\lceil\ell_t/8\rceil+B_{\mathrm{enc}}$ be the matched lattice envelope. The signature length of QTR and that of the corresponding independent composition satisfy
\begin{align*}
 L_{\mathrm{QTR}}&=L_{\mathrm{lat}}+\max(0,L_A-P),\\
 L_{\mathrm{ind}}-L_{\mathrm{QTR}}&=\min(L_A,P),\qquad
 L_{\mathrm{ind}}=L_{\mathrm{lat}}+L_A.
\end{align*}
In particular, $L_{\mathrm{QTR}}=L_{\mathrm{lat}}$ whenever $L_A\le P$.
\end{proposition}
\begin{proof}
The tag, header and encoded response cost $L_{\mathrm{lat}}$ bytes. The split operation leaves exactly $\max(0,L_A-P)$ auxiliary bytes to send, instead of $L_A$ under independent composition. Subtracting gives the saving.
\end{proof}
The saving is relative to the matched envelope, not to an arbitrary detached signature format; both component public keys remain necessary. The capacity bound~\eqref{eq:qtr-max-capacity} limits $P$ for a given radix and salt length. Section~\ref{sec:instantiations} gives concrete profiles, and Section~\ref{sec:evaluation} compares with independently optimized schemes using their own parameters.

\section{Security Analysis}\label{sec:security}
We first show how recovery transfers auxiliary unforgeability. We then construct the public signing simulator and justify its use with shared random oracles in the ROM and QROM. Finally, we combine the reductions in the ordinary and component-exposure experiments of Section~\ref{subsec:games}.

\subsection{Reduction to Auxiliary-Signature Unforgeability}\label{subsec:aux}
The auxiliary reduction extracts the recovered signature; it only needs to reproduce the signing interface, including failures. Use the auxiliary experiment of Section~\ref{subsec:games}, with the matching success-conditioned key and oracle law and access model. Framed messages must be admissible for $\Sigma_A$; local qualified key generation and wrapping must be efficient with negligible simulation error. For a failure-aware auxiliary bound we also require an inverse-polynomial lower bound on its key-generation success probability.

\begin{theorem}[Auxiliary security]\label{thm:aux-security}
Under the realization and matching-experiment conditions of Section~\ref{subsec:aux}, if $\Sigma_A$ is EUF-CMA secure in the ROM or QROM, then QTR is EUF-CMA secure in the corresponding model, including the protected-$A$ experiment of Definition~\ref{def:exposure}. No lattice-hardness assumption is required.
\end{theorem}
\begin{proof}
\begin{namedparagraph}{Simulation}
Let $\mathcal A$ be an adversary with protected component $A$. The reduction $\mathcal B_A$ receives $pk_A$ and the signing and oracle interfaces. It generates an independent qualified pair $(pk_L,sk_L)$. It gives $\mathcal A$ the combined public key, provides independent lattice oracles $H_1,H_2$ and forwards access to $H_A$ (coherently in the QROM). This realizes the joint successful initialization law of Section~\ref{subsec:games} (\ifnum\RSAppendices=1 Lemma~\ref{lem:successful-initialization}\else Appendix~B.1\fi{}). The exposure oracle returns $sk_L$.

On request $m$, log it and ask the auxiliary challenger to sign $M$ as defined in~\eqref{eq:contexts}. Run the rest of Sign in Figure~\ref{fig:robust-sign}, including length and failure checks, using the lattice trapdoor and the shared oracles. Every request is forwarded once, even if QTR signing fails.
\end{namedparagraph}
\begin{namedparagraph}{Forgery extraction}
On output $(m^*,\sigma^*)$, check freshness against the log and run Verify up to (but excluding) auxiliary verification. If reconstruction and these checks succeed, submit $(M^*,\sigma_A^*)$ to the challenger. Every QTR win entails a valid auxiliary signature on $M^*$. With fixed keys and suite, injective framing ensures that $M^*$ has not been queried. This uses the log of all requests, not only successful ones. Thus every win transfers under exact successful initialization and wrapping.
\end{namedparagraph}
\begin{namedparagraph}{Reduction bound}
The same simulation without exposure covers ordinary EUF-CMA. Accounting for local initialization and wrapping by $\Delta_A$, we obtain, for either $i\in\{0,A\}$,
\begin{equation}\label{eq:aux-security-bound}
 \Pr[\mathsf{Game}_{\mathrm{QTR},i}^{\mathcal A}(1^\lambda)=1]
 \leq \RSAdv_{\Sigma_A}^{\mathrm{euf}}(\mathcal B_A)+\Delta_A,
\end{equation}
where $\Delta_A=(1-p_L)^{J_L}+\delta_{\mathrm{wrap}}$. Here $p_L$ is the per-invocation lattice key-generation success probability, $J_L$ the retry cap, and $\delta_{\mathrm{wrap}}$ the wrapping deviation (zero when executing the target wrapper exactly). Appendix~\ifnum\RSAppendices=1\ref{app:aux-realization}\else B.1\fi{} gives the bounded realization. If the auxiliary game returns zero on initialization failure, its advantage must be divided by $p_A$; the local error is not divided. This yields the theorem under the stated efficiency and error conditions.
\end{namedparagraph}
\end{proof}

The reduction incurs no guessing loss and does not use the public sampling law.

\subsection{Trapdoor-Free Signing Simulation}\label{subsec:simulation}
The lattice reduction knows $h$, but cannot in general sample a short preimage of a prescribed target without the trapdoor. We use Theorem~\ref{thm:public-law} in the opposite direction: sample a public response and, if accepted, determine compatible oracle values. In an ideal refreshed trial, both the acceptance probability and the conditional response law are independent of the salt, tag and auxiliary field.

This does not yet justify signing with shared oracles. We first refresh both cells on each trial, then discard failed trials' replacements. The first change accounts for previously queried cells, the second for the writes omitted by the public simulator.

\begin{namedparagraph}{Refreshed signing}
Fix a qualified lattice key and the matching auxiliary initialization, and use ideal local sampling. In each lattice trial of Figure~\ref{fig:robust-sign}, draw $\rho$ as usual, replace $H_1(X,\rho,u)$ by a fresh uniform tag $t$, and replace $H_2(X,t)$ by a fresh uniform raw word $w$. In \emph{fully refreshed signing}, both replacements persist even if the trial fails. In \emph{accepted-only refreshed signing}, the same trial draws are made, but only the successful trial's replacements persist. Both experiments answer external queries using base random functions with classical replacement tables; a later write at the same address takes precedence.
\end{namedparagraph}

\begin{namedparagraph}{Public simulator}
Generate the auxiliary key and its oracles locally with the joint success-conditioned law. For each request, log $m$, invoke auxiliary signing once and form $M,X,u,v$ as in Sign, preserving failures and invalid-length rejections. For the lattice loop, use the following public rejection sampler ($D=\RSgaussdist$):
\begin{enumerate}
 \item For at most $R_\star$ trials, draw a Bernoulli coin of probability $\gamma/C_0$. On a positive outcome, draw $z\gets D$ and test $\mathcal P_{\mathrm{acc}}(z)$. Stop at the first positive coin with an accepted response; return $\bot$ if none is found.
 \item Draw $\rho\getsr\{0,1\}^{\ell_s}$ and $t\getsr\{0,1\}^{\ell_t}$ independently. Choose $k$ uniformly in $\{0,\ldots,T/K-1\}$ and set
 \[ w=I(F_h(z)-E(\rho,u))+Kk. \]
 This is the uniform raw-word lift of~\eqref{eq:public-raw-lift}; it samples all compatible representatives, not just a mask.
 \item Set $H_1(X,\rho,u):=t$ and $H_2(X,t):=w$, and return $\mathsf{Pack}(\mathsf{sid},t,\mathsf{Enc}_2(s_2),v)$ for $z=(s_1,s_2)$.
\end{enumerate}
No lattice-oracle read is needed during this simulated wrapping, and an abort leaves both tables unchanged. The simulator knows $sk_A$ and can disclose it. It makes no assumption on auxiliary unforgeability.
\end{namedparagraph}

\begin{lemma}[Public signing simulation]\label{lem:public-simulation}
For the ideal refreshed experiments and fixed qualified key of Section~\ref{subsec:simulation}, the public simulator and accepted-only refreshed signing induce identical joint distributions of signing outputs and lattice-oracle replacements. This holds for adaptive classical signing requests in both the ROM and QROM, including disclosure of the auxiliary secret key.
\end{lemma}
\begin{proof}
Fix a reached classical context $X,u,v$ after successful auxiliary signing of the correct length. Let $A(a)$ be the unconditional mass of a successful refreshed trial with record $a=(\rho,t,z,w)$. Theorem~\ref{thm:public-law} gives this mass as~\eqref{eq:joint-public-law} at offset $E(\rho,u)$ times $2^{-\ell_s-\ell_t}$. The public procedure gives the same mass: the factor $\gamma$ of the public acceptance coin and the factor $K/T$ of the uniform lift multiply to $K/2^{\ell_2}$. In particular, the total mass in each case is $p$.

The accepted record at trial $j$ therefore has mass $(1-p)^{j-1}A(a)$ in either loop, and cap exhaustion has probability $(1-p)^{R_\star}$ (\ifnum\RSAppendices=1 Lemma~\ref{lem:capped-simulation-law}\else Appendix~B.2\fi{}). A record determines the same signature and both table writes, while an abort leaves both tables unchanged. Auxiliary failures agree as well. Conditional on the reached classical inputs, the fresh local draws act independently of the exterior state. Atomic signing thus induces the same conditional channel in both experiments, even with a quantum exterior state. Composing these channels for adaptive requests proves the claim.
\end{proof}

The failure law is also important. Since success has constant probability over salt and tag labels, conditioning on failure leaves them uniform. In the accepted-only game they are unused thereafter, and can be sampled at the end conditional on the visible execution, reached contexts, payloads, counts and accepted records. The difference between the two refreshed interfaces is thus confined to addresses with hidden uniform labels. \ifnum\RSAppendices=1 Lemma~\ref{lem:discarded-labels} proves this property; Appendix~\ref{app:simulation-realization}\else Appendix~B.2 proves this property and\fi{} accounts for finite sampling errors. No collision-free conditioning is needed.

\subsection{Lattice Security in the ROM}\label{subsec:rom}
To extract from a forgery, recall that verification gives a short $z$ satisfying $F_h(z)=a+E(\rho,u)$. At a new first-oracle query $(X,\rho,u)$ the reduction sees the entire encoding and chooses the tag. This fixes the second address; if it is new, the reduction can prescribe the mask $a=c-E(\rho,u)$ for a uniform RISIS target $c$. A forgery consistent with these assignments gives a short preimage of $c$.

Let $S$ bound the signing requests, $Q_1,Q_2$ the adversary's classical queries to the lattice oracles, and $W=SR_\star$ the total trial budget. Write $\eta_s=2^{-\ell_s}$ and $\eta_t=2^{-\ell_t}$. We use the conditioned key laws of Section~\ref{subsec:games}, efficient auxiliary algorithms and efficient realization of their joint success-conditioned key and oracle law. The bounded samplers of Appendix~\ifnum\RSAppendices=1\ref{app:simulation-realization}\else B.2\fi{} incur accumulated error $\delta_{\mathrm{num}}$ (corrected and public trials and compatible lifts); denote the auxiliary initialization and remaining local errors by $\Delta_L$. We assume polynomial resource bounds, superlogarithmic salt and tag lengths, and negligible accumulated realization errors. The adversary may obtain $sk_A$, but not $sk_L$.

\begin{theorem}[Lattice security in the ROM]\label{thm:rom-security}
Under the resource, parameter and realization conditions of Section~\ref{subsec:rom} and Assumption~\ref{ass:risis} in the ROM, QTR is EUF-CMA secure in the ROM, even when the auxiliary secret key is disclosed as in Definition~\ref{def:exposure} (protected component $L$). No auxiliary unforgeability assumption is required.
\end{theorem}
\begin{proof}
\begin{namedparagraph}{Signing simulation}
In the first transition, use lazy sampling to couple the ordinary ideal loop and fully refreshed signing until a salt or tag selects a previously assigned cell. Before trial $j$, the assigned cells in domain $i$ come from at most $Q_i$ external queries and $j-1$ earlier trials. Up to the first hit the executions agree.

For the omission of failed replacements, use the accepted-only execution as reference. Its hidden failed labels remain uniform by Appendix~\ifnum\RSAppendices=1\ref{app:simulation-realization}\else B.2\fi{}. Only an external query or terminal verification read can observe a discarded write, since the signing computations in both refreshed experiments use new values. The union bounds for these two transitions give
\begin{equation}\label{eq:rom-signing-loss}
 D_{\mathrm{sgn}}=2W\big((Q_1+W+1)\eta_s+(Q_2+W+1)\eta_t\big).
\end{equation}
The detailed coupling is in \ifnum\RSAppendices=1 Lemma~\ref{lem:rom-signing-games}\else Appendix~B.3\fi{}. Lemma~\ref{lem:public-simulation} now allows the exact public simulation. The reduction can answer signing and exposure requests without a lattice trapdoor.
\end{namedparagraph}
\begin{namedparagraph}{Embedding targets}
We use the multi-target experiment of Section~\ref{subsec:assumptions} to avoid guessing the forgery query during the simulation. Given $h$ and $\tau=\max(1,Q_1)$ independent targets $c_1,\ldots,c_\tau$, the reduction maintains lazy-sampling tables, respecting accepted signing replacements. On an external query at a new, well-formed first address $x=(X,\rho,u)$, it samples a uniform $t$. Before returning $t$, it assigns the second cell $(X,t)$, aborting if this cell is already assigned. Otherwise associate the next unused target $c_j$ with $x$ and draw a uniform raw word $w_0$. If valid, write $w_0=Kk+i$ with $0\le i<K$, and set
\[
 w=Kk+I(c_j-E(\rho,u)).
\]
For an invalid word set $w=w_0$. It stores $H_1(x)=t$ and $H_2(X,t)=w$ and returns $t$.

Conditional on the preceding execution, the unused target $c_j$ is independent and uniform. Translating by the fixed encoding preserves this law, so averaging over $c_j$ preserves uniformity of the offset within each valid block. Keeping the block index and leaving invalid words unchanged preserves the entire raw-word law, including rejection. Thus early assignment differs from lazy sampling only by the conflict abort. There are at most $Q_2+S$ second entries from external reads and signing, plus earlier assignments. This costs at most $Q_1(Q_1+Q_2+S)\eta_t$. Existing first entries, malformed first inputs and direct second queries are handled by ordinary lookup and lazy sampling (\ifnum\RSAppendices=1 Lemma~\ref{lem:rom-target-embedding}\else Appendix~B.3\fi{}).
\end{namedparagraph}
\begin{namedparagraph}{Extraction}
Consider a winning forgery $(m^*,\sigma^*)$. Reconstruction gives $z^*=(s_1^*,s_2^*)$, $\rho^*,u^*$ and the first address $x^*=(X^*,\rho^*,u^*)$. By injectivity of framing, the freshness of $m^*$ ensures that $X^*$ differs from every signing context, so neither cell has been overwritten by signing. If $x^*$ was not queried, its first value is uniform and the tag check succeeds with probability at most $\eta_t$. Otherwise the well-formed $x^*$ has an assigned target $c_j$. Success forces the recorded tag and a valid second word; the conflict check ensures that no other target was assigned to that second cell. For the decoded mask $a^*$ we obtain
\[
 F_h(z^*)=a^*+E(\rho^*,u^*)=c_j,
 \qquad \|z^*\|\le\beta.
\]
Return $(j,z^*)$ to the RISIS challenger. Extraction uses only the lattice checks and message freshness; a full QTR win implies both. No target is assigned during terminal verification (\ifnum\RSAppendices=1 Lemma~\ref{lem:rom-terminal}\else Appendix~B.3\fi{}).
\end{namedparagraph}
\begin{namedparagraph}{Reduction bound}
For either $i\in\{0,L\}$, the preceding games and the finite realization yield an efficient multi-target solver $\mathcal B_L$ such that
\begin{equation}\label{eq:rom-security-bound}
\begin{aligned}
 \Pr[\mathsf{Game}_{\mathrm{QTR},i}^{\mathcal A}(1^\lambda)=1]
 &\le \epsilon_{\tau\text{-}\mathrm{RISIS},\mathrm{qual}}(\mathcal B_L;\beta)
       +D_{\mathrm{ROM}}+\delta_{\mathrm{num}}+\Delta_L,\\
 D_{\mathrm{ROM}}&=D_{\mathrm{sgn}}+\big[Q_1(Q_1+Q_2+S+1)+1\big]\eta_t.
\end{aligned}
\end{equation}
The additive terms charge the signing transitions, early assignment conflicts, terminal tag guessing and finite realization. The solver and its local resource accounting are detailed in Appendix~\ifnum\RSAppendices=1\ref{app:rom-realization}\else B.3\fi{}.
By the target-insertion argument following Assumption~\ref{ass:risis}, a single-target solver $\mathcal B'_L$ gives the same bound with the computational term replaced by $(\tau/\alpha_{\mathrm{list}})\epsilon_{\mathrm{RISIS},\mathrm{qual}}(\mathcal B'_L;\beta)$. Here $\alpha_{\mathrm{list}}$ is the success probability of bounded uniform list generation (\ifnum\RSAppendices=1 Lemma~\ref{lem:bounded-target-list}\else Appendix~B.3\fi{}), equal to one for exact uniform draws. This factor applies only to the computational term. The polynomial target budget and stated entropy and realization conditions make the bound negligible under the single-target assumption.
\end{namedparagraph}
\end{proof}
\subsection{Lattice Security in the QROM}\label{subsec:qrom}
In the QROM we cannot assign targets query by query. We instead use single-input measure-and-reprogram~\cite{C:DonFehMaj20}. Although verification uses two oracle values, one measurement suffices: after measuring $(X,\rho,u)$, an independent tag $\theta$ fixes the second address $(X,\theta)$. The context may depend on previous quantum queries, but the label is fresh, so we can refresh that cell with bounded disturbance. We treat terminal-output measurement separately, since reconstruction has already taken place at that boundary.

Use the conditions of Section~\ref{subsec:rom} in the quantum access model, requiring quantum polynomial-time realizations of the auxiliary algorithms and their conditioned key and oracle distribution. Signing and exposure remain classical and atomic. Retain $W,\eta_s,\eta_t$, and now let $Q_1,Q_2$ bound quantum queries in the separate-domain interface. Let $Q$ bound lattice-oracle calls of the adversary and terminal reconstruction and verification, including padding and terminal reads. Set $R=Q+2W+8$ (increased if necessary to bound actual base-oracle accesses). Let $q'_1$ bound first-base calls of the public-simulator adversary, with padding, and set $K_1=(2q'_1+1)^2$.

\begin{theorem}[Lattice security in the QROM]\label{thm:qrom-security}
Under the quantum access, resource and realization conditions of Section~\ref{subsec:qrom} and Assumption~\ref{ass:risis} for quantum solvers, QTR is EUF-CMA secure in the QROM, even when the auxiliary secret key is disclosed as in Definition~\ref{def:exposure} (protected component $L$). No auxiliary unforgeability assumption is required.
\end{theorem}
\begin{proof}
\begin{namedparagraph}{Signing simulation}
For the signing transitions, we replace classical collision counting by a distance bound. Adaptive refresh (cf.~\cite{AC:GrHoHuMa21}) uses the fact that after $R$ base accesses the purified random function is supported on Fourier configurations with at most $R$ nonzero cells. Replacing a cell selected by a fresh uniform $\ell$-bit label in a reached classical context costs at most $\sqrt{2R\,2^{-\ell}}$ in vector distance (\ifnum\RSAppendices=1 Lemma~\ref{lem:qrom-cell-refresh}\else Appendix~B.4\fi{}). In a reached signing trial, first refresh at the new salt, then at the independent tag drawn by the first refresh. Atomic signing ensures no adversarial query intervenes. Summing the two costs over the trial budget gives
\begin{equation}\label{eq:qrom-refresh-loss}
 D_{\mathrm{ref}}^{\mathrm{cap}}=W(\sqrt{2R\eta_s}+\sqrt{2R\eta_t}).
\end{equation}

For the second transition, the interfaces can differ only at discarded addresses, even if some of the writes coincide. At each accepted-only prefix, the unused labels are uniform jointly with the exterior state (Appendix~\ifnum\RSAppendices=1\ref{app:simulation-realization}\else B.2\fi{}). Thus the expected squared query mass on the difference set is at most $W(\eta_s+\eta_t)$. Two addition unitaries agreeing off this set differ on a query state by at most twice the norm of its projection onto the set. A hybrid over the $Q$ query slots, including final reads, gives (\ifnum\RSAppendices=1 Lemma~\ref{lem:qrom-signing-games}\else Appendix~B.4\fi{})
\begin{equation}\label{eq:qrom-hidden-loss}
 D_{\mathrm{hid}}^{\mathrm{cap}}=2Q\sqrt{W(\eta_s+\eta_t)}.
\end{equation}
By Lemma~\ref{lem:public-simulation}, the resulting ideal game is the public simulation. Account for the initial real-to-ideal replacement, bounded public trials and lifts, and local initialization by $\delta_{\mathrm{num}}+\Delta_L$, as in the ROM. We charge these errors before extraction, rather than multiplying them by the extraction loss.
\end{namedparagraph}
\begin{namedparagraph}{Measuring one input}
For $i\in\{1,2\}$, write $H_i^{\mathrm{base}}$ for the base function and $T_i$ for the signing replacement table. The effective function $\widetilde H_i$ returns $T_i[x]$ if a replacement exists at $x$ and $H_i^{\mathrm{base}}(x)$ otherwise. We apply measure-and-reprogram to the first base function, leaving the signing table in place. Each effective first query uses one base call, while simulated wrapping and terminal reconstruction (before the tag check) use none. Thus $q'_1=Q_1$ suffices in the separate-domain interface with appropriate padding and no further first-base calls.

We wrap the adversary to output the first address reconstructed from its forgery, along with the forgery, the results of the public lattice checks other than the tag check, and the signing log. For a supplied first input and tag, the relaxed success predicate requires successful reconstruction, the lattice checks, message freshness, agreement with that reconstructed input and equality of the transmitted tag to the supplied tag. It makes no further oracle query and does not require auxiliary verification. Freshness ensures that the forgery's address is not masked by the signing table.

Let $P_{\mathrm{sim}}$ be the full winning probability in the finite public-simulator game and $P_{\mathrm{rel}}$ the relaxed success probability when the challenge is the first-base value at the reconstructed address. All first-base calls (including padding) precede reconstruction. We use the telescoping proof of Don, Fehr and Majenz~\cite[Lemma~1]{C:DonFehMaj20}, separating the term for measuring the terminal output before applying Cauchy--Schwarz. In this term the transmitted tag has already been fixed, so an independent tag agrees with probability at most $\eta_t$.

For $q'_1>0$, choose uniformly one of the $2q'_1$ query alternatives: measure the input to the selected call, choose a uniform challenge tag and reprogram that input either before or after evaluating the call. Let $P_{\mathrm{qry}}$ denote relaxed success in this experiment. Applying the triangle inequality with the terminal contribution kept separate gives
\begin{equation}\label{eq:qrom-mr-loss}
 P_{\mathrm{sim}}\le P_{\mathrm{rel}},\qquad
 \sqrt{P_{\mathrm{rel}}}\le \sqrt{\eta_t}+2q'_1\sqrt{P_{\mathrm{qry}}}.
\end{equation}
For $q'_1=0$ we have $P_{\mathrm{rel}}\le\eta_t$ directly. The derivation is given in \ifnum\RSAppendices=1 Lemma~\ref{lem:qrom-query-extraction}\else Appendix~B.4\fi{}.
\end{namedparagraph}
\begin{namedparagraph}{Refreshing the second oracle}
At the measured input $x=(X,\rho,u)$, use the challenge tag $\theta$, sampled independently of the measured prefix, to select the second base cell $(X,\theta)$. The first selected call accesses only the first base function; the second refresh may therefore take place before this call in either reprogramming order. The continuation reconstructs the forgery after the refresh and tests the same relaxed predicate in both experiments. The fresh-cell estimate gives
\begin{equation}\label{eq:qrom-extraction-amplitude}
 \sqrt{P_{\mathrm{qry}}}\le \sqrt{P_{\mathrm{fresh}}}+\sqrt{2R\eta_t},
\end{equation}
where $P_{\mathrm{fresh}}$ is the success probability after the refresh. The disturbance can use the number of second-base calls before the measurement instead of $R$ (\ifnum\RSAppendices=1 Lemma~\ref{lem:qrom-second-refresh}\else Appendix~B.4\fi{}).
\end{namedparagraph}
\begin{namedparagraph}{Extraction}
Embed the independent RISIS challenge $c$, which has not been used before the measurement, at the refreshed second cell. As in the ROM, draw a uniform raw word and replace only the offset of a valid word by $I(c-E(\rho,u))$; invalid words retain their original values. Averaged over the unused challenge, the word is uniform conditional on the measured prefix and tag. This is a statement about the random challenge, not about a fixed $c$.

On relaxed success, the reconstructed first address equals the measured one, and the tag equals $\theta$. The fresh external message excludes signing overrides at both cells, giving $a^*=c-E(\rho,u)$ and hence $F_h(z^*)=c$, with $\|z^*\|\le\beta$. Malformed inputs and invalid words cannot yield success. Output $z^*$. Bounded uniform selection of the query alternative succeeds with probability $\alpha_{\mathrm{MR}}$ (one for a power-of-two range), giving $P_{\mathrm{fresh}}\le\epsilon_{\mathrm{RISIS},\mathrm{qual}}(\mathcal B_L;\beta)/\alpha_{\mathrm{MR}}$.
\end{namedparagraph}
\begin{namedparagraph}{Reduction bound}
For $q'_1>0$, combine the two amplitude inequalities and the extraction bound (the sharper expression is given in Appendix~\ifnum\RSAppendices=1\ref{app:qrom-realization}\else B.4\fi{}). Since $R\ge1$, we can absorb $\sqrt{\eta_t}$ into $\sqrt{2R\eta_t}$ and use $K_1=(2q'_1+1)^2$. For either $i\in\{0,L\}$ this gives an efficient quantum RISIS solver $\mathcal B_L$ with
\begin{equation}\label{eq:qrom-security-bound}
\begin{aligned}
 \Pr[\mathsf{Game}_{\mathrm{QTR},i}^{\mathcal A}(1^\lambda)=1]
 &\le \delta_{\mathrm{num}}+\Delta_L+D_{\mathrm{ref}}^{\mathrm{cap}}+D_{\mathrm{hid}}^{\mathrm{cap}}\\
 &\quad+K_1\big(\sqrt{\epsilon_{\mathrm{RISIS},\mathrm{qual}}(\mathcal B_L;\beta)/\alpha_{\mathrm{MR}}}
                    +\sqrt{2R\eta_t}\big)^2.
\end{aligned}
\end{equation}
When $q'_1=0$, the relaxed success is at most $\eta_t$ and the same bound holds with an aborting solver and $\alpha_{\mathrm{MR}}=1$. The solver uses one target and finite replacement tables; the purified random functions are only a proof device. Bounded-query realizations and resource accounting appear in Appendix~\ifnum\RSAppendices=1\ref{app:qrom-realization}\else B.4\fi{}. Polynomial resources, superlogarithmic salt and tag lengths, and negligible realization errors make the bound negligible under the stated RISIS assumption.
\end{namedparagraph}
\end{proof}
In particular, the quadratic measure-and-reprogram factor is incurred once. Refreshing the second cell adds a disturbance within the amplitude bound; it does not introduce another query-selection factor.

\subsection{Assumption Robustness and Component Exposure}\label{subsec:robustness}
Both reductions bound the same ordinary winning event. Exposure requires distinguishing a fixed protected component from an adaptive choice of the exposed key.

\Needspace{6\baselineskip}
\begin{theorem}[Assumption robustness]\label{thm:robustness}
Fix $\mathcal M\in\{\mathrm{ROM},\mathrm{QROM}\}$ and suppose the realization and parameter conditions of Theorem~\ref{thm:aux-security} and the corresponding lattice-security theorem (Theorem~\ref{thm:rom-security} or~\ref{thm:qrom-security}) hold in $\mathcal M$. QTR is EUF-CMA secure in $\mathcal M$ if, in $\mathcal M$, either qualified RISIS is hard or the auxiliary scheme is EUF-CMA secure. Under either hypothesis, security holds even if the other component's secret key is disclosed, as in Definition~\ref{def:exposure}.
\end{theorem}
\begin{proof}
Let $B_A(\mathcal A)$ be the right-hand side of~\eqref{eq:aux-security-bound} and $B_L^{\mathcal M}(\mathcal A)$ that of~\eqref{eq:rom-security-bound} (or its single-target form) or~\eqref{eq:qrom-security-bound}, in the specified model. Each includes the losses and errors at the respective solver's resources. Since both upper-bound the ordinary winning probability,
\begin{equation}\label{eq:robust-security-bound}
 \RSAdv_{\mathrm{QTR}}^{\mathrm{euf}}(\mathcal A)
 \leq \min\{B_A(\mathcal A),B_L^{\mathcal M}(\mathcal A)\}.
\end{equation}
If either hypothesis holds, its corresponding bound is negligible, as required by Definition~\ref{def:robustness}. This argument does not require independence of forgery events. The fixed-exposure guarantees follow by using the corresponding reduction in the protected-component game.
\end{proof}

\begin{namedparagraph}{Adaptive component exposure}
Replace the exposure oracle of Figure~\ref{fig:euf-game} by one taking an index in $\{L,A\}$. The first request returns the selected key; subsequent requests for that key return it again, and requests for the other key return $\bot$. All other interfaces and the winning condition are unchanged.
\end{namedparagraph}
\begin{corollary}[Adaptive component exposure]\label{cor:adaptive-exposure}
Under the conditions of Theorem~\ref{thm:robustness}, for either component whose security hypothesis holds, the probability of a successful forgery without disclosure of that component's secret key is negligible. In particular, if both hypotheses hold, QTR is EUF-CMA secure in the adaptive single-key exposure experiment.
\end{corollary}
\begin{proof}
Let $\mathsf{Win}$ denote a successful fresh-message forgery in the adaptive experiment. For $i\in\{L,A\}$, let $C_i$ denote non-disclosure of $sk_i$. In the fixed protected-component experiment, $\mathcal A_i$ runs the adaptive adversary $\mathcal A$, forwarding its first request for $sk_{\bar i}$ and caching the reply. It returns cached keys or $\bot$ on subsequent requests according to the adaptive interface, and terminates without a forgery if the first request selects $i$. The remaining interfaces and initialization agree, so its winning probability equals $\Pr[\mathsf{Win}\land C_i]$. Hence
\begin{equation}\label{eq:surviving-component-bound}
\begin{aligned}
 \Pr[\mathsf{Win}\land C_L]&\leq B_L^{\mathcal M}(\mathcal A_L),\\
 \Pr[\mathsf{Win}\land C_A]&\leq B_A(\mathcal A_A).
\end{aligned}
\end{equation}
Each wrapper incurs polynomial overhead. Every execution leaves at least one key undisclosed, so
\begin{equation}\label{eq:adaptive-exposure-bound}
 \Pr[\mathsf{Win}]
 \leq B_L^{\mathcal M}(\mathcal A_L)+B_A(\mathcal A_A).
\end{equation}
Each joint event is negligible under its own hypothesis, and the sum is negligible under both.
\end{proof}
The minimum in the ordinary game cannot simply be carried over to adaptive exposure: each protected-component reduction bounds only wins in which its own key remains undisclosed. If just one hypothesis holds, the adversary could choose to expose that component, so only the corresponding joint-event guarantee is asserted.

\begin{namedparagraph}{Common security model}
Both bounds in the minimum must hold in the same oracle model. An auxiliary ROM proof alone does not establish its QROM bound, although the quantum lattice guarantee remains valid under its own conditions. Section~\ref{sec:instantiations} specifies the model of each instantiation.
\end{namedparagraph}

\begin{namedparagraph}{Scope of unforgeability}
Recovery is public, not a confidentiality mechanism. A holder of the lattice trapdoor can take the auxiliary signature recovered from a valid QTR signature and wrap it again on the same framed message. Thus robust strong unforgeability under lattice-key exposure is not provided. This does not violate fresh-message EUF-CMA. Nor do we claim non-separability or security under cross-protocol reuse of the signing keys: the recovered auxiliary signature verifies on the framed message, and the games give no standalone signing oracle under the dedicated keys.
\end{namedparagraph}

\section{Concrete Instantiations}\label{sec:instantiations}
We select the lattice profiles independently of the auxiliary scheme, then instantiate the auxiliary interface. The same profiles support complete and partial recovery.

\subsection{Parameter Selection}\label{subsec:params}
We fix $P=200$ bytes and consider two lattice profiles of ring degree 512: \mbox{QTR-512-C} (QTR-C, compact) and \mbox{QTR-512-E} (QTR-E, extended entropy). The latter uses a longer hidden salt and a tag that costs 22 additional bytes. The full suite fixes the auxiliary algorithm separately (Section~\ref{subsec:games}).

\begin{namedparagraph}{Common parameters}
We take $n=512$, $q=12289$, $B_{\mathrm{enc}}=500$, $B_{\mathrm{hdr}}=1$, $B_{\mathrm{coef}}=2047$, and $\beta=3000$. The widths are $(\sigma_1,\sigma_2)=(105,53)$, with $C_0=5.05$ and $R_\star=3000$. The smaller width of $s_2$ facilitates its 500-byte encoding; $s_1$ is instead constrained by the recovery radius. Both enter the norm check and qualification. The raw lattice public key occupies $512\cdot14/8=896$ bytes, excluding external framing. Taking $\ell_2=7088$ bits gives $\gamma>1-2^{-128}$ (Section~\ref{subsec:normalization}).
\end{namedparagraph}

\begin{namedparagraph}{Recovery and entropy}
For each salt length choose the smallest radix satisfying~\eqref{eq:qtr-capacity} and the largest radius satisfying~\eqref{eq:qtr-separation}. QTR-E uses all 2048 bits for the 448-bit salt and 1600-bit recovery field. The larger radix reduces the radius and hence acceptance. Table~\ref{tab:qtr-parameters} gives the bounds and complete-recovery lengths (Proposition~\ref{prop:communication}).
\end{namedparagraph}

\begin{table}[!htbp]
\centering
\caption{Lattice profiles and certified bounds for ideal refreshed sampling. Signature lengths assume complete auxiliary recovery. Bounds are rounded outwards.}\label{tab:qtr-parameters}
\small
\renewcommand{\arraystretch}{1.12}
\begin{tabular}{@{}l@{\hspace{1cm}}r@{\hspace{1cm}}r@{}}
\toprule
 & QTR-512-C & QTR-512-E \\
\midrule
Encoding radix $b$ & 13 & 16 \\
Hidden salt $\ell_s$ (bits) & 248 & 448 \\
Tag $\ell_t$ (bits) & 272 & 448 \\
Recovery radius $r$ & 472 & 383 \\
Salt and field (bits) & 1848 & 2048 \\
Signature (bytes) & 535 & 557 \\
\midrule
Ambient acceptance mass $\ge$ & 68.54\% & 60.21\% \\
Trial success $\ge$ & 13.57\% & 11.92\% \\
Mean ideal trials $\le$ & 7.37 & 8.39 \\
Ideal cap-abort probability $\le$ & $2^{-631}$ & $2^{-549}$ \\
\bottomrule
\end{tabular}
\end{table}

\begin{namedparagraph}{Trapdoor qualification}
Both profiles retain keys satisfying~\eqref{eq:qualification}, with squared leaf widths $\nu_j^2\in[0.16,4]$ and unweighted Gram--Schmidt lengths at most $1.17\sqrt q$ (Appendix~\ifnum\RSAppendices=1\ref{app:reciprocal-geometry}\else A\fi{}). The weighted geometry supports normalization and bounded sampling; the unweighted geometry supports the ring-SIS reduction. The bounds hold uniformly over qualified keys.
\end{namedparagraph}

\begin{namedparagraph}{Signing correctness and acceptance}
The ambient acceptance mass $D(\mathcal S_{\mathrm{acc}})$ accounts for recovery, codec and norm checks. By Theorem~\ref{thm:public-law}, the trial probability is $p=\gamma D(\mathcal S_{\mathrm{acc}})/C_0$, including mask validity and normalization. \ifnum\RSAppendices=1 Proposition~\ref{prop:concrete-acceptance}\else Appendix D.4\fi{} certifies the bounds in Table~\ref{tab:qtr-parameters}; the mean $1/p$ concerns uncapped ideal trials.

With $\delta_{\mathrm{sign}}<2^{-222}$, Equation~\eqref{eq:correctness-bound} gives lattice-side failure below $2^{-210}$ for either profile in the honest single-invocation experiment of Section~\ref{subsec:correctness}, conditional on successful key generation and a valid auxiliary signature. This includes cap exhaustion, repeated addresses and finite sampling error under the arithmetic hypotheses. The payload-independent law applies to all auxiliary choices below; key-generation and auxiliary failures are separate.
\end{namedparagraph}

\subsection{Concrete Security}\label{subsec:concrete-security}
Both profiles use the same qualified key law and norm bound, hence the same qualified RISIS assumption (Assumption~\ref{ass:risis}). The oracle-dependent losses differ.

The generator samples candidates from independent finite Gaussian coefficient weights of width $\sigma_k=1.17\sqrt{q/(2n)}\approx4.0532$. Appendix~\ifnum\RSAppendices=1\ref{app:key-law}\else C\fi{} specifies QTR-KG-v1, with deterministic completion and certified qualification. The bounded reference generator preserves its success-conditioned law (\ifnum\RSAppendices=1 Lemma~\ref{lem:key-cap}\else Appendix~C\fi{}).

\begin{namedparagraph}{Reduction to qualified ring-SIS}
Draw a hidden Gaussian sample $Z$ using public parameters and give $c=F_h(Z)$ to a RISIS solver. For a valid response $z$, $Z-z$ is in the lattice kernel. The reciprocal Gram--Schmidt geometry controls the target distribution, difference norm and nonzeroness conditional on solver success. \ifnum\RSAppendices=1 Proposition~\ref{prop:qualified-bridge} and Corollary~\ref{cor:finite-bridge} justify\else Appendix~C justifies\fi{} the following transfer with one solver invocation:
\[
 0.69\,\epsilon_{\mathrm{RISIS},\mathrm{qual}}(\mathcal B;3000)
 \le\epsilon_{\mathrm{RSIS},\mathrm{qual}}(\mathcal B';4200)+\Delta_{\mathrm{bridge}},
\]
where $\Delta_{\mathrm{bridge}}<2^{-486}$ and $\mathcal B'$ uses the same qualified key law at the enlarged solver resources. The reduction increases the norm bound to 4200. Conditioning the finite Gaussian NTRU quotient law on qualification with probability $p_I$ gives a further upper bound by the base ring-SIS advantage divided by $p_I$ (\ifnum\RSAppendices=1 Proposition~\ref{prop:key-conditioning}\else Appendix~C\fi{}). Neither step assumes uniform ring keys.
\end{namedparagraph}

\begin{namedparagraph}{Structured key recovery}
The quality conditions in Appendix~\ifnum\RSAppendices=1\ref{app:key-law}\else C\fi{} imply the Falcon-type witness condition of Gao, Han and Hu~\cite[Theorem~12.2]{EPRINT:GaoHanHu26}: the coefficient norms of $(f,g)$ and of its scaled reciprocal pair are at most $1.17\sqrt q$. Their classical recovery algorithm applies to every such public key in the stated asymptotic modulus window, independently of the additional weighted qualification. A recovered basis with Gram--Schmidt lengths at most $1.17\sqrt q$ also solves our norm-only RISIS problem: applying nearest-plane to a lift of any target gives a preimage of norm at most $1.17\sqrt{nq/2}<2076$ at our parameters, below $\beta=3000$. This implication does not require the recovered trapdoor to pass the weighted sampling test, but it does not by itself yield a signature satisfying the recovery and encoding predicates. The recovery theorem is asymptotic, with time and space $2^{O(n/\ln\ln n)}$; it does not give a concrete recovery cost at $n=512$. The lattice assumption remains conditional.
\end{namedparagraph}

\begin{namedparagraph}{Heuristic attack cost estimates}
Table~\ref{tab:attack-costs} reports Lattice Estimator~\cite{MISC:LatticeEstimator} results: a Falcon-512 calibration, generic SIS proxies at the verification and bridge norms, and nominal NTRU key-recovery estimates using the unconditioned width. Rough and full use different heuristic cost models. These motivate a classical 128-bit design target, not a lower bound on structured attack cost or a concrete forgery advantage. Appendix~\ifnum\RSAppendices=1\ref{app:estimator-method}\else C\fi{} records the exact inputs, cost conventions and limitations.
\end{namedparagraph}

\begin{table}[!htbp]
\centering
\caption{Heuristic $\log_2$ operation-cost estimates (ADPS16 rough and MATZOV full). NTRU entries minimize the returned estimates in each run.}\label{tab:attack-costs}
\small\renewcommand{\arraystretch}{1.12}
\begin{tabular}{@{}l@{\hspace{1cm}}r@{\hspace{1cm}}r@{}}
\toprule
Model input & Rough & Full \\
\midrule
Falcon-512 SIS reference & 121.2 & 146.3 \\
QTR SIS proxy, norm 3000 & 157.4 & 180.5 \\
QTR SIS bridge proxy, norm 4200 & 137.2 & 161.5 \\
Nominal NTRU key recovery & 140.5 & 160.6 \\
\bottomrule
\end{tabular}
\end{table}

\begin{namedparagraph}{Concrete reduction bounds}
Consider $S=2^{32}$ signing requests and $Q_1=Q_2=2^{64}$ queries in the separate-domain interface. Table~\ref{tab:oracle-errors} bounds the additive oracle-dependent terms of~\eqref{eq:rom-security-bound} and~\eqref{eq:qrom-security-bound}, using $(a+b)^2\le2a^2+2b^2$ to separate the latter. The ROM single-target factor is $2^{64}/\alpha_{\mathrm{list}}$, with $\alpha_{\mathrm{list}}\ge1-2^{-192}$ for cap $J=256$. The QROM measure-and-reprogram factor is about $2^{130}$ before separation. The numerical error is below $2^{-178}$ under the finite-arithmetic hypotheses; it dominates the extended profile's ROM oracle-error bound. Solver advantages and other realization errors are separate. Appendix~\ifnum\RSAppendices=1\ref{app:concrete-ledger}\else C\fi{} gives the expressions and their dependence on the query budget.
\end{namedparagraph}

\begin{table}[!htbp]
\centering
\caption{Upper bounds on separated oracle-dependent errors for $S=2^{32}$ and $Q_1=Q_2=2^{64}$. Computational and realization terms are excluded. Exponents are rounded down.}\label{tab:oracle-errors}
\small\renewcommand{\arraystretch}{1.12}
\begin{tabular}{@{}l@{\hspace{1cm}}r@{\hspace{1cm}}r@{}}
\toprule
Model & QTR-512-C & QTR-512-E \\
\midrule
ROM & $2^{-139.3}$ & $2^{-318.9}$ \\
QROM & $2^{-36.2}$ & $2^{-135.7}$ \\
\bottomrule
\end{tabular}
\end{table}

Omitting failed-trial replacements dominates the QROM error. QTR-E reduces this separated oracle-error bound by approximately $2^{99.5}$ for 22 additional bytes, making the extended profile the natural choice for the large-query regime considered here. The compact profile illustrates the trade-off between signature length and oracle-programming error. The compact bound $2^{-36.2}$ is not an attack cost; the extended bound $2^{-135.7}$ is not a full 128-bit forgery guarantee.

\subsection{A Compact Lattice--Isogeny Instantiation}\label{subsec:isogeny}
We select SQIsign for evaluation: the round-3 specification (v3.0, September 2026) gives an 83-byte public key and a 200-byte signature for $p_{324.3}$~\cite[Sections~5--7]{SPEC:SQIsign3}, fitting the field exactly. Sign the framed message $M$ of~\eqref{eq:contexts} once before the lattice loop. Since $L_A=P=200$, we have $u=\sigma_A$ and $v=\varepsilon$. With $a=\mathsf{Mask}(H_2(X,t))$, decoding gives
\[
 (\rho,\sigma_A)=\mathsf{Decode}(hs_2-a).
\]
The verifier passes the recovered bytes unchanged to SQIsign after the lattice checks. No change to its algorithms or format is needed; we use dedicated keys and independent oracle domains (Section~\ref{subsec:games}).

The lengths are $1+34+500=535$ and $1+56+500=557$ bytes, with a raw public-key pair of $896+83=979$ bytes. Both save 200 bytes over the matched independent composition of Proposition~\ref{prop:communication}, whose explicit salt has the tag length. In Section~\ref{sec:evaluation}, Independent-C uses a 31-byte salt, so the saving there is 197 bytes.

\begin{namedparagraph}{Security model}
Under the hypotheses of Theorem~\ref{thm:robustness}, the ROM bound~\eqref{eq:robust-security-bound} uses SQIsign EUF-CMA directly. The specification's quantum extension assumes the Algebraic Isogeny Model~\cite[Remark~8.1.8]{SPEC:SQIsign3}. Moreover, a recent preprint~\cite{EPRINT:EndRing26} reports a conditional subexponential quantum endomorphism-ring algorithm with lower key-recovery cost estimates for round-3 SQIsign. We do not assign SQIsign an independent concrete quantum security level. Under its parameter, realization and qualified RISIS hardness conditions, Theorem~\ref{thm:qrom-security} holds in the unrestricted QROM without assuming SQIsign unforgeability, even on disclosure of its key. The auxiliary branch requires EUF-CMA in the matching model (Appendix~\ifnum\RSAppendices=1\ref{app:aux-instantiation}\else C\fi{}).
\end{namedparagraph}

\subsection{Other Complete and Partial Recovery Instantiations}\label{subsec:additional}
The 535- and 557-byte envelopes are independent of the auxiliary choice. An auxiliary signature contributes $\max(0,L_A-200)$ additional bytes and saves $\min(L_A,200)$ bytes over matched composition (Proposition~\ref{prop:communication}); see Table~\ref{tab:auxiliary-examples}.

\begin{table}[!htbp]
\centering
\caption{Representative auxiliary choices (bytes). Lengths are deduced from the format, not a security-matched performance comparison. Key pair denotes the two raw public keys.}\label{tab:auxiliary-examples}
\small\renewcommand{\arraystretch}{1.12}
\begin{tabular}{@{}l@{\hspace{0.6cm}}r@{\hspace{0.6cm}}r@{\hspace{0.6cm}}r@{\hspace{0.6cm}}r@{}}
\toprule
Auxiliary & Aux. sig. & Key pair & QTR-C & QTR-E \\
\midrule
SQIsign $p_{324.3}$ & 200 & 979 & 535 & 557 \\
Ed25519 & 64 & 928 & 535 & 557 \\
SLH-DSA-SHA2-128s & 7856 & 928 & 8191 & 8213 \\
\bottomrule
\end{tabular}
\end{table}

\begin{namedparagraph}{Traditional--post-quantum signatures}
Ed25519~\cite[Section~5.1]{RFC:8032} has a 32-byte public key and 64-byte signature. Pad the signature on $M$ with 136 zero bytes, checked by $\mathsf{Join}$. Complete recovery saves 64 bytes. Ed25519 is a traditional component; its unforgeability is not needed for the lattice-side QROM reduction, subject to that reduction's interface and hardness conditions.
\end{namedparagraph}

\begin{namedparagraph}{Partial recovery with a hash-based signature}
SLH-DSA-SHA2-128s~\cite[Table~2]{NIST:FIPS205} has a 32-byte public key and 7856-byte signature. Recover the first 200 bytes and transmit the remaining 7656 in $v$, bound in the lattice context. The 200-byte saving is about $2.4\%$ of the matched extended-profile composition.
\end{namedparagraph}

The additional examples have archived recovery and verification records (Appendix~\ifnum\RSAppendices=1\ref{app:additional-aux}\else C\fi{}), not new timing or SLH-DSA conformance tests. Each must satisfy the interface and matching-model auxiliary hypothesis for the auxiliary branch of Section~\ref{sec:security}. In the evaluation we use SQIsign throughout to isolate architectural differences.

\section{Evaluation}\label{sec:evaluation}
\subsection{Evaluation Methodology}\label{subsec:evaluation-method}
We first compare recovery mechanisms under common lattice parameters, then compare the resulting sizes with independent compositions of compact lattice signatures. Throughout, we use SQIsign v3 (200-byte signatures and 83-byte public keys; Section~\ref{subsec:isogeny}) to isolate the contribution of the lattice component.

\begin{namedparagraph}{Controlled comparisons}
\emph{Independent} transmits a salted lattice hash-and-sign signature and the auxiliary signature. \emph{Partial-MR} adapts lattice message recovery~\cite{EPRINT:GunLyuSch26,PKC:CheHanLiu26} to carry the auxiliary signature and salt in the target, but still transmits part of $s_1$ to reconstruct the target. The first control measures the saving from recovery relative to separate transmission; the second measures the saving from omitting the remaining first-polynomial coefficients.

For each control we use compact (C) and extended-entropy (E) configurations corresponding to Section~\ref{subsec:params}. The controls share qualified keys with QTR within each group, matching $n,q,\beta$, Gaussian widths, public correction, 500-byte $s_2$ codec and trial cap. Salt and prefix entropies are comparable, not identical (Appendix~\ifnum\RSAppendices=1\ref{app:eval-controls}\else E\fi{}). Partial-MR is our adaptation, not a byte-for-byte implementation of either reference. The controls match lattice parameters, not concrete security bounds.
\end{namedparagraph}

\begin{namedparagraph}{Comparisons with existing signatures}
Falcon-512~\cite{SPEC:Falcon20} (padded and compressed) is our detached hash-and-sign reference. We also consider Falcon$^{\mathrm{ws}}$~\cite{EPRINT:ZJRYYW25} (weak smoothness), ellipsoidal Falcon~\cite{C:ETWY22} and Falcon++~\cite{EPRINT:YanZha26}, which shorten the lattice signature itself. Each is composed independently with SQIsign at its own lattice parameters and encoding. These comparisons test compactness, not relative concrete security; Appendix~\ifnum\RSAppendices=1\ref{app:eval-amortization}\else E\fi{} gives size provenance and the respective security conventions.
\end{namedparagraph}

\begin{namedparagraph}{Implementation and measurements}
Representation sizes come from 1200 signatures per native configuration (50 common messages on each of 24 key groups) and 240 signatures for the Falcon++ Python reference. In a separate timing campaign, we benchmark prepared-key native QTR and its controls alongside optimized OQS Falcon~\cite{SPEC:OQSFalcon}, with a common official SQIsign v3 backend. We sign eight common messages on each of four independent key groups, in shuffled order on one pinned logical CPU (Linux; processor model unrecorded). Each group shares the auxiliary key; Falcon lattice keys are independently generated. Both campaigns use their respective implementation key-generation policies (Appendix~\ifnum\RSAppendices=1\ref{app:key-law}\else C\fi{}). The exact QTR reference is not timed. Appendix~\ifnum\RSAppendices=1\ref{app:eval-timing}\else E\fi{} records the campaign details and implementation provenance. The companion implementation and its evaluation materials are maintained separately from the manuscript\ifnum\RSAnonymous=0{} at \url{https://github.com/nserser/QTR}\fi.
\end{namedparagraph}

\subsection{Communication Efficiency}\label{subsec:comparison}
Table~\ref{tab:eval-sizes} includes both public keys and the combined signature, excluding external protocol framing. Fixed-format lengths follow directly from the encodings and are confirmed by the implementation. We report observed medians for compressed Falcon and the Falcon++ reference, and published projections where indicated. Falcon uses its serialized public-key length (Appendix~\ifnum\RSAppendices=1\ref{app:eval-amortization}\else E\fi{}). Let $\gamma_{\mathrm{ellip}}$ denote the ellipsoidal Falcon parameter.

\begin{table}[!htb]
\centering
\caption{Combined representation sizes (bytes) with SQIsign. Measured medians and published projections are distinguished; the other signature lengths are fixed. The controls are constructed in this work.}\label{tab:eval-sizes}
\renewcommand{\arraystretch}{1.08}
\begin{tabular}{@{}l@{\hspace{1cm}}r@{\hspace{1cm}}r@{}}
\toprule
Construction & Public key & Signature \\
\midrule
\multicolumn{3}{@{}l}{\emph{Controlled comparisons (Section~\ref{subsec:evaluation-method})}}\\
Independent-C & 979 & 732\\
Partial-MR-C & 979 & 675\\
QTR-512-C & 979 & \textbf{535}\\
\addlinespace[2pt]
Independent-E & 979 & 757\\
Partial-MR-E & 979 & 704\\
QTR-512-E & 979 & \textbf{557}\\
\midrule
\multicolumn{3}{@{}l}{\emph{Independent compositions of existing schemes}}\\
Falcon (padded)~\cite{SPEC:Falcon20} & 980 & 866\\
Falcon (compressed, median)~\cite{SPEC:Falcon20} & 980 & 855\\
Falcon$^{\mathrm{ws}}$ (projection)~\cite{EPRINT:ZJRYYW25} & 723 & 674\\
Falcon ellip. ($\gamma_{\mathrm{ellip}}=8$, proj.)~\cite{C:ETWY22} & 979 & 610\\
Falcon ellip. ($\gamma_{\mathrm{ellip}}=10$, proj.)~\cite{C:ETWY22} & 979 & 590\\
Falcon++ (median)~\cite{EPRINT:YanZha26} & 659 & 630\\
Falcon++ (projection)~\cite{EPRINT:YanZha26} & 659 & 619\\
\bottomrule
\end{tabular}
\end{table}

\begin{namedparagraph}{Effect of quantized recovery}
Consider the extended profile. In addition to the one-byte header and the 500-byte second polynomial, Independent-E sends a 56-byte salt and a 200-byte auxiliary signature. Partial-MR-E sends neither but requires 203 bytes to encode 184 coefficients of $s_1$. QTR-E instead sends a 56-byte tag; it recovers the auxiliary signature and reconstructs $s_1$ without transmitting any of its coefficients (Proposition~\ref{prop:communication}). The resulting 557-byte signature saves 200 bytes (26.4\%) over Independent-E and 147 bytes (20.9\%) over Partial-MR-E. For the compact profile the corresponding savings are 197 and 140 bytes: Independent-C uses a 31-byte salt rather than a 34-byte tag. Both gains retain the same auxiliary signature and second-polynomial size.
\end{namedparagraph}

\begin{namedparagraph}{Comparison with existing signatures}
QTR-512-E is 34.9\% shorter than the measured median compressed-Falcon composition and 11.6\% shorter than the measured Falcon++ median. It also improves on the listed projections, including the 590-byte ellipsoidal Falcon composition. Some of these variants have smaller public keys, so the signature lengths alone need not determine the communication cost.
\end{namedparagraph}

\begin{namedparagraph}{Public-key reuse}
Suppose a public-key pair is sent once for $N\geq 1$ signatures. For construction $i$ let $C_i(N)=L_{\mathrm{pk},i}+NL_{\mathrm{sig},i}$, using Table~\ref{tab:eval-sizes}.
\begin{samepage}
If $L_{\mathrm{sig,QTR}}<L_{\mathrm{sig},i}$, QTR saves communication precisely for
\[
 N>\frac{L_{\mathrm{pk,QTR}}-L_{\mathrm{pk},i}}{L_{\mathrm{sig},i}-L_{\mathrm{sig,QTR}}}.
\]
\end{samepage}
This expression is exact for fixed lengths and a median-length model for variable formats. We plot QTR-E, whose longer salt and tag cost 22 bytes (Section~\ref{subsec:concrete-security}). The first favorable integer $N$ is 3 against Falcon$^{\mathrm{ws}}$, 5 against the Falcon++ median and 6 against its projection; QTR-C needs 2, 4 and 4, respectively. Against the other listed compositions both profiles save bytes from the first signature. At $N=2^{12}$, QTR-E saves approximately 299 kB relative to the Falcon++ median-length model and 602 kB relative to Partial-MR-E. Figure~\ref{fig:eval-amortization} extrapolates these lengths; relative savings approach the signature-size reductions as $N$ grows.
\end{namedparagraph}

\begin{figure}[!htb]
\centering
\includegraphics[width=0.78\linewidth]{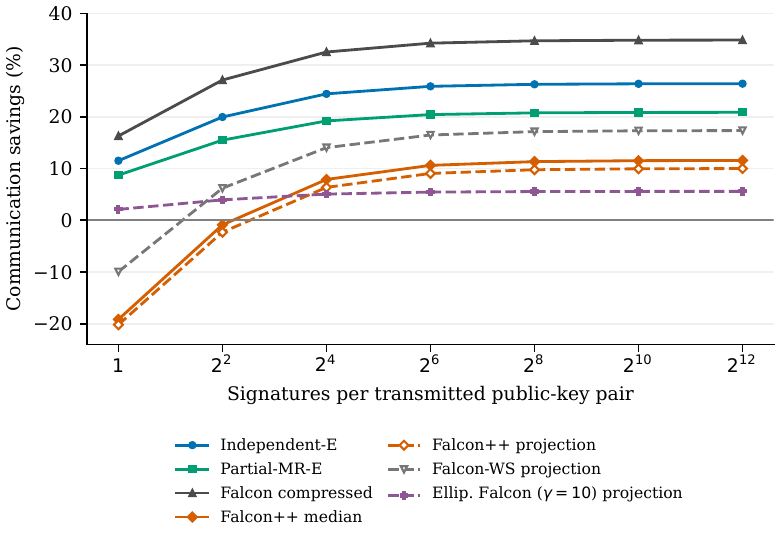}
\caption{Relative communication savings of QTR-512-E, $100(1-C_{\mathrm{QTR}}(N)/C_i(N))$, for selected baselines with one transmitted public-key pair. Positive values favor QTR. Measured variable-length encodings use their medians; dashed curves use published size projections.}\label{fig:eval-amortization}
\end{figure}

\subsection{Computational Efficiency}\label{subsec:implementation}
Table~\ref{tab:eval-timing} reports prepared-key costs, separating the lattice operations from the complete operations that include SQIsign. QTR uses exact streaming arithmetic for the canonical response codec of Appendix~\ifnum\RSAppendices=1\ref{app:encoding}\else D\fi{}. All measured signing calls in the timing campaign succeeded. Verification uses the standard API (no reusable workspace); we take the median of three repetitions per signature, then the median across signatures.

\begin{table}[!htb]
\centering
\caption{Prepared-key signing and verification (ms), 32 signatures per configuration over four key groups. Signing reports median and mean; other times are medians. Lattice verification includes public recovery and checks, excluding auxiliary verification.}\label{tab:eval-timing}
\renewcommand{\arraystretch}{1.08}
\begin{tabular}{@{}l@{\hspace{0.34cm}}rr@{\hspace{0.38cm}}r@{\hspace{0.38cm}}rr@{}}
\toprule
 & \multicolumn{2}{c}{Full sign} & Lattice sign & \multicolumn{2}{c}{Verify}\\
\cmidrule(lr){2-3}\cmidrule(lr){5-6}
Construction & Med. & Mean & Med. & Full & Lattice\\
\midrule
\QTRTimingRows
\bottomrule
\end{tabular}
\end{table}

\begin{namedparagraph}{Controlled performance}
Both profiles have lower observed median signing and verification times than their controls in this implementation comparison. For QTR-E, the observed median lattice signing time is 0.82 ms, compared with 2.97 and 2.90 ms for the controls (about 72\% lower); lattice verification is 0.166 ms, compared with 0.312 and 0.384 ms (47\% and 57\% lower). These are implementation comparisons, not a causal estimate of the benefit of recovery alone. Complete signing and verification exhibit smaller differences because the auxiliary work is common. Lattice verification favors QTR in all four key groups. The descriptive bootstrap intervals for paired complete-signing ratios include one for both controls (Appendix~\ifnum\RSAppendices=1\ref{app:eval-timing}\else E\fi{}); the timing sample does not establish a general end-to-end speedup.
\end{namedparagraph}

\begin{namedparagraph}{Cost relative to Falcon}
Against the optimized compressed-Falcon composition, QTR-E pays median end-to-end signing and verification overheads of \QTRSignOverhead\% and \QTRVerifyOverhead\%, respectively, for the 34.9\% signature-size reduction. The lattice operations themselves are about 3.4 and 3.1 times as costly as Falcon's signing and verification operations; the common auxiliary component accounts for most of the full-operation cost. These measurements compare implementations on the same host, not Falcon++ or the projected variants, for which we do not report matched native timings.
\end{namedparagraph}

\begin{namedparagraph}{Numerical fallback}\label{subsec:tradeoffs}
The guarded sampler resolves ambiguous numerical decisions by exact computation with the same randomness. No fallback occurred in the 32 signing calls for either QTR profile. The earlier representation-size campaign, however, recorded one QTR-C and three QTR-E fallbacks among 1200 calls per profile; the three extended-profile fallbacks accounted for 7.48 seconds (13.4\% of its aggregate signing time). The timing distributions in Appendix~\ifnum\RSAppendices=1\ref{app:eval-timing}\else E\fi{} include observed fallback costs; the absence of fallbacks in the smaller campaign does not bound their probability.
\end{namedparagraph}

\begin{namedparagraph}{Key generation and preparation}
Qualified lattice-key generation took a median of 2.74 seconds over four keys; signing preparation through certified reload took 226 ms, including precision retries. These setup costs are excluded from the prepared-key timings and are amortized when keys and prepared signing state are reused. Memory and side-channel costs were not measured.
\end{namedparagraph}

\ifnum\RSFull=0\Needspace{5\baselineskip}\fi
\section{Conclusion}\label{sec:conclusion}
QTR reduces the communication cost of combining signatures by treating the omitted first lattice response as a bounded decoding error. The same mechanism supports complete and partial recovery of auxiliary signatures without modifying their signing and verification algorithms. Public-normalized preimage sampling gives a trapdoor-free simulator in the accepted-only refreshed-target experiment. Under the stated parameter and realization conditions, the reductions establish fresh-message unforgeability from either hypothesis in a common security model, even with disclosure of the other key in the fixed-component game.

The two 200-byte recovery profiles require 535 and 557 bytes when recovery is complete. With SQIsign, the extended profile saves 147 bytes over our partial-message-recovery control, and the observed prepared-key median lattice signing time is 0.82 ms in the timing experiment. The auxiliary choice affects the residual signature length, public-key size and computational cost, but does not change the recovery mechanism or the structure of the lattice-side reduction. Auxiliary security requires its own compatible hypothesis in the relevant model; it is not inferred from the compactness of the instantiation.

\bibliographystyle{alpha}
\bibliography{add}

@inproceedings{STOC:GPV08,
  author = {Craig Gentry and Chris Peikert and Vinod Vaikuntanathan},
  title = {Trapdoors for Hard Lattices and New Cryptographic Constructions},
  booktitle = {STOC 2008},
  pages = {197--206}, year = {2008},
  url = {https://dblp.org/rec/conf/stoc/GentryPV08.html}
}

@inproceedings{C:DonFehMaj20,
  author = {Jelle Don and Serge Fehr and Christian Majenz},
  title = {The Measure-and-Reprogram Technique 2.0: Multi-Round {Fiat--Shamir} and More},
  booktitle = {Advances in Cryptology -- CRYPTO 2020},
  series = {LNCS}, volume = {12172}, pages = {602--631}, year = {2020},
  doi = {10.1007/978-3-030-56877-1_21},
  url = {https://arxiv.org/abs/2003.05207}
}

@inproceedings{AC:GrHoHuMa21,
  author = {Alex B. Grilo and Kathrin H{\"o}velmanns and Andreas H{\"u}lsing and Christian Majenz},
  title = {Tight Adaptive Reprogramming in the {QROM}},
  booktitle = {Advances in Cryptology -- ASIACRYPT 2021},
  series = {LNCS}, volume = {13090}, pages = {637--667}, year = {2021},
  doi = {10.1007/978-3-030-92062-3_22},
  url = {https://arxiv.org/abs/2010.15103}
}

@inproceedings{C:ETWY22,
  author = {Thomas Espitau and Mehdi Tibouchi and Alexandre Wallet and Yang Yu},
  title = {Shorter Hash-and-Sign Lattice-Based Signatures},
  booktitle = {Advances in Cryptology -- CRYPTO 2022}, year = {2022},
  doi = {10.1007/978-3-031-15979-4_9}, url = {https://eprint.iacr.org/2022/785}
}

@inproceedings{EC:Janneck26,
  author = {Jonas Janneck}, title = {Bird of Prey: Practical Signature Combiners Preserving Strong Unforgeability},
  booktitle = {Advances in Cryptology -- EUROCRYPT 2026}, year = {2026},
  doi = {10.1007/978-3-032-25317-0_8}, url = {https://eprint.iacr.org/2025/1844}
}

@inproceedings{PKC:CheHanLiu26,
  author = {Bohang Chen and Shuai Han and Shengli Liu},
  title = {On Post-Quantum Signature with Message Recovery from Hash-and-Sign in {QROM}},
  booktitle = {Public-Key Cryptography -- PKC 2026}, year = {2026},
  doi = {10.1007/978-3-032-26731-3_10}, url = {https://eprint.iacr.org/2026/557}
}

@misc{EPRINT:GunLyuSch26,
  author = {Felix G{\"u}nther and Vadim Lyubashevsky and Rolfe Schmidt},
  title = {{FALCON} with Message Recovery, a Specification}, year = {2026},
  howpublished = {Cryptology ePrint Archive, Report 2026/420}, url = {https://eprint.iacr.org/2026/420}
}

@misc{EPRINT:YanZha26,
  author = {Hao Yan and Nicholas Zhao}, title = {{FALCON++}: Shorter Signatures without {NTRU} Smoothing Estimates},
  year = {2026}, howpublished = {Cryptology ePrint Archive, Report 2026/2226}, url = {https://eprint.iacr.org/2026/2226}
}

@misc{EPRINT:ZJRYYW25,
  author = {Shiduo Zhang and Huiwen Jia and Delong Ran and Yang Yu and Yu Yu and Xiaoyun Wang},
  title = {{GPV} Preimage Sampling with Weak Smoothness and Its Applications to Lattice Signatures}, year = {2025},
  howpublished = {Cryptology ePrint Archive, Report 2025/1940}, url = {https://eprint.iacr.org/2025/1940}
}

@misc{EPRINT:BinHal23,
  author = {Nina Bindel and Britta Hale}, title = {A Note on Hybrid Signature Schemes}, year = {2023},
  howpublished = {Cryptology ePrint Archive, Report 2023/423}, url = {https://eprint.iacr.org/2023/423}
}

@inproceedings{PQC:DevGueRom26,
  author = {Julien Devevey and Morgane Guerreau and Maxime Rom{\'e}as},
  title = {Compact, Efficient and Non-Separable Hybrid Signatures},
  booktitle = {Post-Quantum Cryptography -- PQCrypto 2026},
  series = {LNCS}, volume = {16492}, pages = {143--177}, year = {2026},
  doi = {10.1007/978-3-032-22698-3_5}, url = {https://eprint.iacr.org/2025/2059}
}

@misc{SPEC:SQIsign3,
  author = {{SQIsign Team}}, title = {{SQIsign} Specification}, year = {2026},
  note = {Version 3.0, September 1, 2026},
  url = {https://sqisign.org/spec/sqisign-20260901.pdf}
}

@misc{SPEC:OQSFalcon,
  author = {{Open Quantum Safe}}, title = {Falcon Algorithm Documentation},
  note = {Accessed 15 December 2026}, url = {https://openquantumsafe.org/liboqs/algorithms/sig/falcon}
}

@misc{NIST:FIPS205,
  author = {{National Institute of Standards and Technology}}, title = {Stateless Hash-Based Digital Signature Standard},
  year = {2024}, howpublished = {FIPS 205}, doi = {10.6028/NIST.FIPS.205}, url = {https://doi.org/10.6028/NIST.FIPS.205}
}

@inproceedings{AC:BDFFLSZ11,
  author = {Dan Boneh and {\"O}zg{\"u}r Dagdelen and Marc Fischlin and Anja Lehmann and Christian Schaffner and Mark Zhandry},
  title = {Random Oracles in a Quantum World},
  booktitle = {Advances in Cryptology -- ASIACRYPT 2011},
  series = {LNCS}, volume = {7073}, pages = {41--69}, year = {2011},
  url = {https://theory.stanford.edu/~dabo/abstracts/quantumRO.html}
}

@inproceedings{EC:FGGJK26,
  author = {Pierre-Alain Fouque and Phillip Gajland and Hubert de Groote and Jonas Janneck and Eike Kiltz},
  title = {A Closer Look at {Falcon}},
  booktitle = {Advances in Cryptology -- EUROCRYPT 2026}, year = {2026},
  url = {https://eprint.iacr.org/2024/1769}
}

@inproceedings{FOCS:Zhandry12,
  author = {Mark Zhandry}, title = {How to Construct Quantum Random Functions},
  booktitle = {53rd Annual IEEE Symposium on Foundations of Computer Science (FOCS)},
  year = {2012}, doi = {10.1109/FOCS.2012.37}, url = {https://eprint.iacr.org/2012/182}
}

@inproceedings{STOC:BLPRS13,
  author = {Zvika Brakerski and Adeline Langlois and Chris Peikert and Oded Regev and Damien Stehl{\'e}},
  title = {Classical Hardness of Learning with Errors},
  booktitle = {STOC 2013}, pages = {575--584}, year = {2013},
  doi = {10.1145/2488608.2488680}, url = {https://arxiv.org/abs/1306.0281}
}

@misc{MISC:LatticeEstimator,
  author = {{Lattice Estimator contributors}},
  title = {Lattice Estimator},
  howpublished = {Software and documentation},
  url = {https://lattice-estimator.readthedocs.io/},
  note = {Archived source and native output used for the estimates}
}

@misc{EPRINT:GaoHanHu26,
  author = {Yiming Gao and Xuyuan Han and Honggang Hu},
  title = {Provable Subexponential Algorithms for {NIST} Third-Round Lattice Families},
  year = {2026},
  url = {https://arxiv.org/abs/2610.11254}
}

@misc{MISC:SQIsignHintReport,
  author = {Markku-Juhani O. Saarinen},
  title = {{SQIsign-6}: Hint-distinguishing premise of Theorem 8.1.7 is false as printed},
  year = {2026}, note = {Public technical report, updated November 15, 2026; accessed December 16, 2026},
  url = {https://ngcc.dev/nist/reports/SQIsign-6.html}
}

@misc{RFC:8032,
  author = {Simon Josefsson and Ilari Liusvaara},
  title = {Edwards-Curve Digital Signature Algorithm ({EdDSA})},
  year = {2017}, howpublished = {RFC 8032}, doi = {10.17487/RFC8032},
  url = {https://www.rfc-editor.org/rfc/rfc8032.html}
}

@misc{SPEC:Falcon20,
  author = {Pierre-Alain Fouque and Jeffrey Hoffstein and Paul Kirchner and Vadim Lyubashevsky and Thomas Pornin and Thomas Prest and Thomas Ricosset and Gregor Seiler and William Whyte and Zhenfei Zhang},
  title = {{Falcon}: Fast-Fourier Lattice-based Compact Signatures over {NTRU}},
  year = {2020}, howpublished = {Specification v1.2},
  url = {https://falcon-sign.info/falcon.pdf}
}

@inproceedings{PQC:BHMS17,
  author = {Nina Bindel and Udyani Herath and Matthew McKague and Douglas Stebila},
  title = {Transitioning to a Quantum-Resistant Public Key Infrastructure},
  booktitle = {Post-Quantum Cryptography -- PQCrypto 2017},
  series = {LNCS}, volume = {10346}, year = {2017},
  doi = {10.1007/978-3-319-59879-6_22}, url = {https://eprint.iacr.org/2017/460}
}

@inproceedings{EC:BellareR96,
  author = {Mihir Bellare and Phillip Rogaway},
  title = {The Exact Security of Digital Signatures -- How to Sign with {RSA} and Rabin},
  booktitle = {Advances in Cryptology -- EUROCRYPT 1996}, year = {1996},
  url = {https://dblp.org/rec/conf/eurocrypt/BellareR96.html}
}

@inproceedings{SCN:DelPinoLP16,
  author = {Rafael del Pino and Vadim Lyubashevsky and David Pointcheval},
  title = {The Whole is Less Than the Sum of Its Parts: Constructing More Efficient Lattice-Based {AKEs}},
  booktitle = {Security and Cryptography for Networks -- SCN 2016},
  series = {LNCS}, volume = {9841}, year = {2016},
  url = {https://eprint.iacr.org/2016/435}
}

@misc{NIST:AdditionalSig,
  author = {{National Institute of Standards and Technology}},
  title = {Post-Quantum Cryptography: Additional Digital Signature Schemes},
  howpublished = {NIST Computer Security Resource Center},
  note = {Accessed 17 December 2026},
  url = {https://csrc.nist.gov/projects/pqc-dig-sig}
}

@misc{EPRINT:EndRing26,
  author = {{Anthropic}},
  title = {A subexponential quantum algorithm for the supersingular endomorphism ring problem},
  year = {2026},
  note = {Preprint},
  url = {https://hexagonmath.org/pdf/2612.05516v1}
}
\ifnum\RSAppendices=1
\appendix
\section{Gaussian Sampling and Trapdoor Qualification}\label{app:sampling}
We establish the Gaussian mass bounds and recursive NTRU geometry underlying Lemma~\ref{lem:corrected-sampling}. The scalar bounds and reciprocal unweighted geometry also give the coset-mass estimates used in Appendix~\ref{app:bridge}.

\subsection{Scalar Gaussian masses and normalization}
\Needspace{5\baselineskip}
\begin{lemma}[Uniform scalar Gaussian masses]\label{lem:scalar-mass}
For $s>0$ and $\mu\in\mathbb R$,
\begin{align*}
 \sqrt{2\pi}s&\le Z_s(0),\\
 Z_s(\mu)&\le Z_s(0)\le\sqrt{2\pi}s\coth(\pi^2s^2),\\
 \left|\frac{Z_s(\mu)}{\sqrt{2\pi}s}-1\right|
 &\le\frac{2}{e^{2\pi^2s^2}-1}.
\end{align*}
\end{lemma}
\begin{proof}
Poisson summation in the width convention of Section~\ref{subsec:notation} gives
\[
 \frac{Z_s(\mu)}{\sqrt{2\pi}s}
 =1+2\sum_{k\ge1}e^{-2\pi^2s^2k^2}\cos(2\pi k\mu).
\]
All cosine factors equal one at $\mu=0$, so $Z_s(0)$ is maximal and at least $\sqrt{2\pi}s$. Taking absolute values of the nonconstant terms and using $k^2\ge k$ bounds their sum by
\[
 2\sum_{k\ge1}e^{-2\pi^2s^2 k}
 =\frac{2}{e^{2\pi^2s^2}-1}.
\]
Adding one to the latter bound gives $\coth(\pi^2s^2)$.
\end{proof}

\Needspace{5\baselineskip}
\begin{lemma}[Exact normalization envelope]\label{lem:exact-envelope}
For a fixed trapdoor, replace $C_0$ in~\eqref{eq:correction} by a positive constant $C$. Before applying the public acceptance predicate, the resulting correction is a probability at every target and proposal if and only if $C\ge C_{\mathrm{td}}$, where
\[
 C_{\mathrm{td}}=\frac{K\prod_j Z_{\nu_j}(0)}{Z_{\boldsymbol\sigma}}.
\]
Moreover, $1\le C_{\mathrm{td}}\le\prod_j\coth(\pi^2\nu_j^2)$.
\end{lemma}
\begin{proof}
By Lemma~\ref{lem:scalar-mass}, every path normalizer is at most its zero-centered value, so the retention probability is at most $C_{\mathrm{td}}/C$. This bound is attained for the zero response at the zero target: the energy decomposition of Section~\ref{subsec:normalization} forces $k_j=\mu_j$ for every coordinate on this path. Each center is then an integer, and periodicity of $Z_{\nu_j}$ gives equality. Thus any $C<C_{\mathrm{td}}$ produces a retention probability greater than one on that proposal.

For $C=C_{\mathrm{td}}$, multiply the proposal law~\eqref{eq:proposal-law} by the correction probability, and average over a uniform target. Each response lies in exactly one fibre, so the total retention probability is $\sum_z D(z)/C_{\mathrm{td}}=1/C_{\mathrm{td}}\le1$. Finally, the weighted determinant identity of Lemma~\ref{lem:corrected-sampling} gives $K\prod_j\sqrt{2\pi}\nu_j\le Z_{\boldsymbol\sigma}$. Applying Lemma~\ref{lem:scalar-mass} to every zero-centered factor gives the asserted upper bound.
\end{proof}

\subsection{Weighted NTRU Gram form}\label{app:ordered-geometry}
Write $b_j$ for the columns of $W_gB_{\mathrm{td}}$ and $\widetilde b_j$ for their Gram--Schmidt vectors. The scalar width is $\nu_j=1/\|\widetilde b_j\|$. The center at step $j$ of reverse recursive sampling is
\begin{equation}\label{eq:recursive-center}
 \mu_j=-\frac{\langle W_g z_c+\sum_{i>j}k_i b_i,\widetilde b_j\rangle}
 {\|\widetilde b_j\|^2}.
\end{equation}
Indeed, the projection of $W_gz$ onto $\widetilde b_j$ has coefficient $k_j-\mu_j$; earlier basis columns are orthogonal to $\widetilde b_j$. Summing the squared projection lengths gives the energy identity in Section~\ref{subsec:normalization}.

Work in the real extension of $\RSring$ (rational for rational widths), with involution $\bar a(Y)=a(Y^{-1})$. Write $C(a)$ for the matrix of multiplication by $a$ in the coefficient basis. Then $C(\bar a)=C(a)^\top$. Let
\[
 G_{11}=\frac{\bar g g}{\sigma_1^2}+\frac{\bar f f}{\sigma_2^2},\qquad
 G_{12}=\frac{\bar g G}{\sigma_1^2}+\frac{\bar f F}{\sigma_2^2},\qquad
 G_{22}=\frac{\bar G G}{\sigma_1^2}+\frac{\bar F F}{\sigma_2^2}.
\]
\Needspace{5\baselineskip}
\begin{lemma}[Weighted Gram decomposition]\label{lem:weighted-gram}
The weighted Gram form has diagonal blocks $C(G_{11}),C(G_{22})$ and off-diagonal blocks $C(G_{12}),C(\overline{G_{12}})$. Its Schur complement after elimination of the first block is $C(\kappa G_{11}^{-1})$, where $\kappa=q^2/(\sigma_1^2\sigma_2^2)$.
\end{lemma}
\begin{proof}
Over the real ring extension, put
\[
 B_{\mathrm{ring}}=\begin{pmatrix}g&G\\-f&-F\end{pmatrix},\qquad
 D_g=\operatorname{diag}(\sigma_1^{-1},\sigma_2^{-1}).
\]
The ring Gram matrix is $B_{\mathrm{ring}}^\dagger D_g^2 B_{\mathrm{ring}}$, where $\dagger$ denotes conjugate transpose. Its entries are the stated weights. Since $\det B_{\mathrm{ring}}=fG-gF=q$, its ring determinant is $\kappa$. At every complex embedding the matrix $B_{\mathrm{ring}}$ is invertible, hence the Gram matrix is positive definite and $G_{11}$ has strictly positive eigenvalues. In particular $G_{11}$ is invertible. Expanding the ring determinant and dividing by $G_{11}$ yields
\[
 G_{22}-\overline{G_{12}}G_{11}^{-1}G_{12}=\kappa G_{11}^{-1}.
\]
Taking coefficient matrices preserves multiplication and inversion, giving the asserted Schur complement.
\end{proof}
For coefficient blocks $x,y\in\mathbb R^n$ and their center pair $(\xi,\zeta)$, put $u_0=x-\xi+C(G_{11}^{-1}G_{12})(y-\zeta)$. Completing the square expresses the quadratic energy as
\begin{align*}
 \langle u_0,C(G_{11})u_0\rangle
 +\langle y-\zeta,C(\kappa G_{11}^{-1})(y-\zeta)\rangle.
\end{align*}
The recursive proposal therefore draws the second block first, then the first at the shifted center $\xi-C(G_{11}^{-1}G_{12})(y-\zeta)$. For $z_c=(c_0,0)$ with $c_0=\mathsf{Center}(c)$, the coefficient center is $-B_{\mathrm{td}}^{-1}z_c$, or $(Fc_0/q,-fc_0/q)$ in polynomial coordinates. The coefficient vector of this pair is permuted to the column order of $B_{\mathrm{td}}$ when computing $-B_{\mathrm{td}}^{-1}z_c$.

\subsection{Recursive coefficient-basis decomposition}\label{app:recursive-geometry}
At each recursive level the even-indexed coefficient block precedes the odd-indexed block, with the same ordering applied within each block. Let $G_\circ$ be a positive Hermitian weight at a node of power-of-two degree $m>1$. Write $G_\circ=A(V)+YB(V)$ with $V=Y^2$, in the degree-$m/2$ negacyclic subring. Separating even and odd coefficients gives the multiplication matrix in block form
\[
 \begin{pmatrix} C(A)&C(VB)\\ C(B)&C(A)\end{pmatrix}.
\]
For even and odd blocks $x,y$ in the degree-$m/2$ subring, the identity follows by multiplying $A+YB$ by $x+Yy$ and collecting even and odd terms. Hermiticity makes the two off-diagonal blocks transposes. The even block is positive definite. Eliminating it leaves the odd Schur weight
\begin{equation}\label{eq:recursive-schur}
 H=A-BA^{-1}VB.
\end{equation}
For centers $(\xi,\zeta)$ in these coordinates, the recursive proposal draws the odd block at $\zeta$, then the even block at $\xi-C(A^{-1}VB)(y-\zeta)$. Repeating until degree one gives scalar Gaussian draws with squared width equal to the inverse leaf weight. The block decompositions factor the Gaussian weight, but do not by themselves compute normalized Gaussian marginals; the resulting proposal is the one corrected in Section~\ref{subsec:normalization}.

\Needspace{5\baselineskip}
\begin{lemma}[Ordered-basis correspondence]\label{lem:ordered-basis}
The recursive even--odd decomposition of the two top-level weights yields the squared Gram--Schmidt lengths of the weighted coefficient basis in its specified bit-reversal order. The reverse recursion uses the corresponding conditional centers.
\end{lemma}
\begin{proof}
For a positive-definite real block matrix $M=\left(\begin{smallmatrix}A_0&B_0\\ B_0^\top&C_0'\end{smallmatrix}\right)$, set $H_0=C_0'-B_0^\top A_0^{-1}B_0$. Block elimination gives
\[
 M=\begin{pmatrix}I&0\\B_0^\top A_0^{-1}&I\end{pmatrix}
 \begin{pmatrix}A_0&0\\0&H_0\end{pmatrix}
 \begin{pmatrix}I&A_0^{-1}B_0\\0&I\end{pmatrix}.
\]
Substituting the ordered $LDL^\top$ factorizations of the two diagonal blocks produces a unit lower triangular factor and the concatenation of their diagonal pivots. Uniqueness of $LDL^\top$ therefore identifies these pivots with those of $M$. For a Gram matrix these are the squared Gram--Schmidt lengths.

For blocks $x,y$ with centers $\xi,\zeta$, put $u=x-\xi+A_0^{-1}B_0(y-\zeta)$. The same factorization gives the quadratic form $u^\top A_0u+(y-\zeta)^\top H_0(y-\zeta)$. In reverse ordered elimination the second block is sampled first at $\zeta$. Once fixed, its contribution to the center of the first is exactly $-A_0^{-1}B_0(y-\zeta)$. Further elimination within each block gives the scalar center of~\eqref{eq:recursive-center}, as it is the unique coefficient of the corresponding squared term.

We induct on the degree of the ring weight. For degree one, the positive scalar weight and supplied center determine the same scalar proposal. For degree $m>1$, the ordered coefficient blocks are even then odd; their Schur complement is~\eqref{eq:recursive-schur}. The block identity gives the ordered pivots, and completing the square gives the center of the even block after sampling the odd one. Applying the induction hypothesis to the odd block and then to the even block with this updated center gives equality of each scalar width and conditional center for every later-coordinate history. The top-level split follows by the same block identity and Lemma~\ref{lem:weighted-gram}. Multiplication of the scalar conditional probabilities gives equality of the complete recursive and ordered Gram--Schmidt proposals, as claimed.
\end{proof}

\Needspace{6\baselineskip}
\subsection{Reciprocal geometry and qualification}\label{app:reciprocal-geometry}
\Needspace{5\baselineskip}
\begin{lemma}[Reciprocity]\label{lem:reciprocal-geometry}
The multiset of squared Gram--Schmidt lengths of the weighted trapdoor basis can be partitioned into pairs $(v_i,\kappa/v_i)$ for $i\in[n]$.
\end{lemma}
\begin{proof}
For a positive Hermitian weight $G_\circ$, let $\mathcal L(G_\circ)$ denote the multiset of its recursive leaf weights. We prove by induction on its degree $m$ that
\[
 \mathcal L(\kappa/G_\circ)=\{\kappa/v:v\in\mathcal L(G_\circ)\},
\]
with multiplicities. At degree one the only leaf is the scalar weight, so the identity holds. At degree $m>1$, consider paired roots $r,-r$ of $Y^m+1$ with positive eigenvalues $x,y$. The corresponding root in the lower-degree ring is $r^2$. Since $A(r^2)=(x+y)/2$ and $rB(r^2)=(x-y)/2$, the two child eigenvalues are
\[
 a=\frac{x+y}{2},\qquad h_\circ=\frac{2xy}{x+y}.
\]
Indeed, the second is $a-(x-y)^2/(4a)$ by~\eqref{eq:recursive-schur}. For the reciprocal weight these eigenvalues become $\kappa/h_\circ$ and $\kappa/a$: the arithmetic child of the reciprocal weight is the reciprocal of the harmonic child, and conversely. This holds at every lower-degree root, hence identifies the two reciprocal child weights as ring elements. Apply the induction hypothesis to each child and take the multiset union. This proves the claimed identity at degree $m$. The two top-level weights are $G_{11}$ and $\kappa/G_{11}$ by Lemma~\ref{lem:weighted-gram}; Lemma~\ref{lem:ordered-basis} now gives the asserted pairing of squared Gram--Schmidt lengths.
\end{proof}
In particular the corresponding product of the scalar widths $\nu_j$ is $\kappa^{-n/2}$, in agreement with the weighted determinant identity in the main text. The same calculation with both widths set to one pairs the unweighted lengths as $\ell_i^{\mathrm{GS}}$ and $q/\ell_i^{\mathrm{GS}}$.

\Needspace{5\baselineskip}
\begin{corollary}[Mean-weight qualification]\label{cor:mean-weight}
Every leaf of a positive Hermitian weight $G_\circ$ of degree $m$ is at most its constant coefficient $(G_\circ)_0$.
\end{corollary}
\begin{proof}
Each arithmetic child averages two inputs, and each harmonic child is at most their arithmetic mean. At depth $j$, the eigenvalues on any fixed recursive branch are bounded by the means of disjoint groups of $2^j$ original eigenvalues: the assertion is immediate at depth zero, and each split merges two equally sized groups. At a leaf, the group contains all $m$ eigenvalues. Their mean is $\operatorname{Tr} C(G_\circ)/m=(G_\circ)_0$, since every diagonal entry in the coefficient multiplication matrix is the constant coefficient.
\end{proof}
Thus the two unweighted block means suffice to bound the maximum length, as used in Appendix~\ref{app:bridge}. The weighted envelope, however, is checked on the actual weighted leaves.

\begin{namedparagraph}{Exact arithmetic and qualification}
Rational inversion can be implemented recursively using $a(Y)^{-1}=a(-Y)/(a(Y)a(-Y))$, with the even denominator inverted in the smaller ring. This yields the exact shifts above. The concrete suites retain the additional squared-width interval $\nu_j^2\in[0.16,4]$ and unweighted length cap $1.17\sqrt q$, in addition to the public envelope in~\eqref{eq:qualification}. These are conditions on the actual sampled trapdoor. Finite sampling uses bounded scalar and correction decisions, analyzed separately in Appendix~\ref{app:encoding}. For an asymptotic parameter family, we require efficient sampling and qualification and adequate acceptance.
\end{namedparagraph}

\section{Detailed Security Proofs}\label{app:security}
\subsection{Local Realization of the Auxiliary Reduction}\label{app:aux-realization}
The auxiliary reduction knows the lattice trapdoor, whereas both lattice reductions generate the auxiliary component locally. We first specify how either reduction realizes the successful key law.

\Needspace{5\baselineskip}
\begin{lemma}[Successful initialization]\label{lem:successful-initialization}
Let $p_L,p_A>0$ be the respective per-invocation success probabilities. The joint successful initialization law is the product of the qualified lattice key law, independent uniform lattice functions, and the auxiliary key/oracle law conditioned jointly on auxiliary success. Independent retries of component $i$ up to $J_i$ times give its exact successful law conditional on returning a key, with failure probability $(1-p_i)^{J_i}$.
\end{lemma}
\begin{proof}
Let $G_L,G_A$ denote the two success events, $U_L,U_A$ component events (the latter including the auxiliary function), and $V$ an event of the lattice functions. Independence before conditioning gives
\[
 \Pr[U_L,U_A,V\mid G_L,G_A]
 =\Pr[U_L\mid G_L]\Pr[U_A\mid G_A]\Pr[V].
\]
For one component, let $Y$ denote its entire invocation record, including its function if applicable, and $G$ its success event. The probability of returning a record in $U$ is
\[
 \sum_{j=1}^{J_i}(1-p_i)^{j-1}\Pr[Y\in U,G]
 =\big(1-(1-p_i)^{J_i}\big)\Pr[Y\in U\mid G].
\]
The formula includes $p_i=1$. For the auxiliary component each retry samples a fresh independent $H_A$; only the function of the successful invocation is retained. The auxiliary reduction instead receives this joint law from its challenger and never resamples its function. The lattice reduction receives $h$ and constructs $pk_L=\mathsf{Serialize}_L(h)$, without generating a lattice trapdoor. The auxiliary reduction retries only the lattice component. An inverse-polynomial lower bound on $p_i$ gives a polynomial retry cap with negligible failure.
\end{proof}

\begin{namedparagraph}{Bounded oracle evaluation}
For $S$ signing queries and $Q_i$ adversarial queries to $H_i$ ($i=1,2$), the reduction makes at most $S$ auxiliary signing queries and $N_i=Q_i+SR_\star+1$ local evaluations in domain $i$, including final reconstruction. Its additional work is bounded by $J_L$ key-generation invocations, $SR_\star$ wrapping trials, public reconstruction and oracle evaluation.
In the ROM, lazy sampling suffices. In the QROM, use independent $2N_i$-wise independent families on the padded domains. For example, embed each domain in a binary extension field of degree at least the input and output bit lengths, evaluate a uniformly random polynomial of degree less than $2N_i$, and project its output to the required bits. Interpolation gives independence, and reversible evaluation has polynomial overhead.

By Zhandry's bounded-query result~\cite{FOCS:Zhandry12}, replacing a uniform function by such a family preserves averaged output probabilities of an $N_i$-query quantum algorithm. Replace each independent domain separately, fixing the other function and independent auxiliary initialization and coins. The query bound includes classical signing calls and final reconstruction; the complete winning event includes the challenger's auxiliary verification. Thus the winning probability is preserved. Neither local oracle seed is exposed, and the lattice secret key and cached public data are independent of them. If the matching challenger supplies the independent lattice domains, direct forwarding suffices.
\end{namedparagraph}

\begin{namedparagraph}{Wrapper and extraction}
The reduction logs every requested message $m$, forwards its injectively framed message $M$ once, and, if the auxiliary signature is admissible, executes the target finite lattice wrapper with its own trapdoor, using the same functions as the adversary. Auxiliary failure or a failed wrapper returns $\bot$ without removing the log entry. Exposure returns the locally generated lattice secret key. On a winning forgery, reconstruction yields a valid auxiliary pair $(M^*,\sigma_A^*)$; injectivity for the fixed suite and public keys gives $M^*\notin\{M:M\text{ was forwarded}\}$. All public checks before auxiliary verification are performed by the reduction, and the challenger performs the last verification. Thus, conditional on successful local initialization, the exact wrapper transfers every win to an auxiliary win.

For an ideal-to-finite replacement, let $\delta_{\mathrm{sign}}$ uniformly bound the conditional statistical deviation, including rejection, for every relevant fixed key, target and reached classical history. Conditional on the fixed functions and history, couple the classical trial outputs using fresh local coins; the common quantum continuation cannot increase their distinguishing distance. Replacing at most $W=SR_\star$ reached trials gives $\delta_{\mathrm{wrap}}\le W\delta_{\mathrm{sign}}$ when all other operations are exact, without assuming independent real trials. Executing the target finite wrapper itself incurs no such error. The auxiliary signing oracle is not approximated. Combining this bound with Lemma~\ref{lem:successful-initialization} gives~\eqref{eq:aux-security-bound}; the failure-aware conversion divides the auxiliary advantage by $p_A$, not the local error.
\end{namedparagraph}

\subsection{Public Simulation and Failed-Trial Records}\label{app:simulation-realization}
Recall the two refreshed experiments of Section~\ref{subsec:simulation}. Both draw fresh local salt, tag, raw word and corrected proposal in each reached trial, irrespective of the current oracle tables. In the accepted-only experiment we retain the discarded addresses of failed trials in a private record, without using them to answer queries or generate later signing outputs.

\Needspace{5\baselineskip}
\begin{lemma}[Joint capped simulation law]\label{lem:capped-simulation-law}
For fixed reached signing inputs $X,u,v$ and qualified ring key $h$, the ideal accepted-only loop and the public simulator have the same joint law of their response and persistent replacements, including abort.
\end{lemma}
\begin{proof}
Let $L=(\rho,t)$ range over a label space of size $m_L=2^{\ell_s+\ell_t}$. Write $A(\rho,t,z,w)$ for the unconditional mass of a successful refreshed trial with that record. Theorem~\ref{thm:public-law} gives
\begin{align*}
 A(\rho,t,z,w)
 &=\frac{K D(z)}{m_L2^{\ell_2}C_0}
 \mathbf1_{\{z\in\mathcal S_{\mathrm{acc}}\}}\\
 &\qquad\cdot\mathbf1_{\{0\le w<T,\ a(w)=F_h(z)-E(\rho,u)\}}.
\end{align*}
The public simulator draws the coin of probability $\gamma/C_0$, samples $z$ from $D$, tests acceptance, draws the labels uniformly and then draws one of $T/K$ compatible words uniformly. The resulting successful mass is exactly $A$, since $\gamma=T/2^{\ell_2}$. Its total mass is $p=(\gamma/C_0)D(\mathcal S_{\mathrm{acc}})$. For either procedure the probability of first accepting record $a$ at trial $j$ is $(1-p)^{j-1}A(a)$; the probability of abort is $(1-p)^{R_\star}$. These identities hold also at $p=0$ and $p=1$ (the factor for $j=1$ is one). On success, the identical record determines the same returned signature and replacements; on abort neither table changes. Conditional on a reached classical history and the current auxiliary result, the fresh local draws act independently of the exterior quantum state. The equal classical transition kernels, acting on the same exterior state and current tables, induce equal channels. The conditional channel equality therefore persists at each adaptive signing call, including exposure and auxiliary failures.
\end{proof}

\Needspace{5\baselineskip}
\begin{lemma}[Deferred discarded labels]\label{lem:discarded-labels}
In the accepted-only experiment the failed labels may be sampled at the end of the execution, independently and uniformly conditional on the reached contexts, payloads, counts and accepted records. This remains true jointly with the exterior quantum state.
\end{lemma}
\begin{proof}
For each label $l$, the failed-trial mass is $(1-p)/m_L$, since $p$ is constant over labels. For $f<R_\star$ failures with prescribed labels $l_1,\ldots,l_f$ followed by a particular accepted record $a$, independence of fresh draws gives
\[
 \Pr[l_1,\ldots,l_f,a,\ f\text{ failures}]
 =\big((1-p)/m_L\big)^f A(a).
\]
For cap exhaustion with $R_\star$ prescribed labels the corresponding mass is $((1-p)/m_L)^{R_\star}$. In either case, conditional on an event of positive mass fixing the count and accepted record or abort, the discarded labels are independent uniforms. Auxiliary failures before a lattice trial have no discarded labels.

Inductively maintain the analysis history $d$ containing the visible classical history, reached contexts, payloads, counts and accepted records, but not the unused labels. If $f(d)$ is the number of failed trials, the joint classical--quantum state has the form
\[
 \sum_d P(d)|d\rangle\langle d|\otimes
 U_L^{\otimes f(d)}\otimes\omega_E^d,
\]
where $U_L$ is the classical uniform label state and $\omega_E^d$ contains all remaining registers, including the base-oracle state. Use a separate label-register block for each length $f(d)$ (or pad unused registers with a fixed symbol). The initial state has $f=0$. Each signing call extends the history and appends independent uniform labels by the preceding calculation. Queries, measurements, exposure and auxiliary operations act only on the remaining registers and history, so preserve the factorization, even after conditioning on their outcomes of positive probability. Induction establishes the claim at every prefix. No condition is imposed on collisions in the all-replacements experiment.
\end{proof}

For a common sequence of inputs and local draws, the two refreshed tables differ only at discarded addresses: initially the difference set is empty; a failed write can add only its own address, and a common accepted write removes any difference there. This induction uses last-write semantics, including coincident addresses. It holds up to each common prefix, without identifying executions after they diverge.

\begin{namedparagraph}{Oracle tables}
Each domain has a base random function and a table of classical replacements, where the most recent entry at an address determines the answer. The table contains at most one accepted replacement per signing call in each domain in the public simulator. Classical queries are answered by looking up the table before querying the base function. For a coherent query, compute membership and the stored value reversibly. On addresses in the table, swap the answer register with a fresh register in the uniform superposition over all output strings. Query the base function once and undo the controlled swap. Since XOR leaves the uniform superposition invariant, the base query has no effect on the answer at overridden addresses; elsewhere it is the ordinary base query. XOR the stored value into the answer on the overridden addresses and uncompute the lookup. Thus a coherent query to the modified oracle requires at most one query to the base function and polynomial additional work for polynomial-size tables. The auxiliary domain is unaffected. The game transitions are analyzed separately below.
\end{namedparagraph}

\begin{namedparagraph}{Bounded realization}
The ideal simulator uses at most $R_\star$ public trials and one compatible lift per signing request. It need not evaluate $D(\mathcal S_{\mathrm{acc}})$ or sample directly from a conditional Gaussian. It can implement the public trials of Lemma~\ref{lem:public-simulation} by efficient approximations of the Bernoulli coin and the ambient scalar Gaussian draws. For a polynomial-time family we require polynomial-time public operations, polynomial $R_\star$, and negligible accumulated errors of the samplers and lift. Local auxiliary initialization and the realization of its oracle interface must also be efficient; any error in them is accounted for separately. A bounded lift for a range of size $T/K$ uses uniform bit draws with rejection; each attempt succeeds with probability greater than $1/2$ unless the range has power-of-two size, when it succeeds with certainty.

Let $W=SR_\star$ bound the number of reached trials over $S$ signing queries. Write $\delta_{\mathrm{sign}}$ for a uniform conditional deviation of the actual finite corrected trial from the ideal one, including rejection, $\delta_{\mathrm{pub}}$ for the public-trial deviation, and $\delta_{\mathrm{lift}}$ for the deviation of one bounded lift, including failure. Pad each adaptive experiment with inactive trial slots up to its cap. In a hybrid replacing one slot, condition on the common preceding history $d$ and on its fixed classical inputs. If that slot is reached, the two classical output distributions, including failure, have total variation distance at most the corresponding $\delta$; if it is not reached the distance is zero. Fresh local coins are independent of the exterior state given these inputs. The resulting classical--quantum output states therefore have trace distance at most $\delta$ averaged over $d$, and any common continuation, including oracle updates and final verification, is contractive. Telescoping over at most $W$ corrected-trial slots, $W$ public-trial slots and $S$ lift slots gives the total numerical term
\begin{equation}\label{eq:simulation-numerical}
 \delta_{\mathrm{num}}\le W(\delta_{\mathrm{sign}}+\delta_{\mathrm{pub}})+S\delta_{\mathrm{lift}}.
\end{equation}
On lift failure the finite simulator returns $\bot$ without programming either cell. Lemmas~\ref{lem:finite-corrected-sampling} and~\ref{lem:finite-public-sampling} give, for the concrete bounded reference, $\delta_{\mathrm{sign}}<2^{-222}$, $\delta_{\mathrm{pub}}<2^{-230}$ and $\delta_{\mathrm{lift}}\le2^{-256}$ under its arithmetic hypotheses. This term is charged once in the lattice reduction, separately from oracle-game losses and any other realization error. The ideal cap abort is reproduced by the simulator and is not an additional distinguishing error.
\end{namedparagraph}

\subsection{Classical Signing Games and Target Embedding}\label{app:rom-realization}
We give the probability and realization details for Theorem~\ref{thm:rom-security}. All comparisons use ideal local sampling until the final realization step. The two lattice domains are independent of auxiliary initialization and auxiliary oracle operations.

\Needspace{5\baselineskip}
\begin{lemma}[Classical refresh and omission bounds]\label{lem:rom-signing-games}
The two signing-game changes cost at most
\begin{align*}
 D_{\mathrm{ref}}^\sharp&=(WQ_1+\tbinom W2)\eta_s+
 (WQ_2+\tbinom W2)\eta_t,\\
 D_{\mathrm{hid}}&=W((Q_1+1)\eta_s+(Q_2+1)\eta_t).
\end{align*}
\end{lemma}
\begin{proof}
\begin{namedparagraph}{Refresh}
Use lazy sampling to couple actual signing to refreshed signing with all replacements. Condition on a common execution prefix. The assigned cells in domain $i$ come from external queries and earlier signing trials, at most $Q_i+j-1$ before the $j$-th reached trial. For a reached trial with fixed $X,u$, a fresh uniform salt hits a previously assigned first cell with probability at most $(Q_1+j-1)\eta_s$. If the first cell is new, its freshly drawn tag is uniform, and the second address hits an assigned second cell with probability at most $(Q_2+j-1)\eta_t$. Couple the actual and refreshed evaluations at new cells, and use the same local proposal coins. Until the first hit the entire execution, including the signing response or abort, agrees. These bounds can be evaluated at refreshed prefixes, charging the first hit without conditioning subsequent draws on global collision avoidance. Summing over at most $W$ trials gives
\[
 D_{\mathrm{ref}}^\sharp=\sum_{j=1}^W((Q_1+j-1)\eta_s+(Q_2+j-1)\eta_t).
\]
\end{namedparagraph}

\begin{namedparagraph}{Omitting failed replacements}
Couple the two refreshed games using the same base functions and fresh local trial draws at common calls. The internal signing computation in both experiments ignores old cells. For a common sequence of draws, the two tables can differ only at the discarded addresses, by the last-write argument of Appendix~\ref{app:simulation-realization}. Use the accepted-only execution as the reference: conditional on its full visible history, including reached contexts, payloads and failure counts, the discarded salt and tag labels are uniform in their respective spaces. Each external first-domain query (and the final first-domain verification read, if reached) can hit any particular preceding discarded first address with probability at most $\eta_s$; the analogous second-domain probability is at most $\eta_t$. Union bounding over at most $W$ discarded addresses and $Q_i+1$ reads in each domain gives
\[
 W\big((Q_1+1)\eta_s+(Q_2+1)\eta_t\big)=D_{\mathrm{hid}}.
\]
Before a first hit, the adversary sees identical answers and makes identical adaptive requests under the coupling. Coinciding accepted and discarded addresses cause no additional error: a common later replacement may only remove a difference. Internal signing reads do not contribute to this bound, since refreshed trials use local fresh values. Adding the two estimates is bounded by the conservative expression in~\eqref{eq:rom-signing-loss}. The bound includes final verification, even if its second-oracle read determines the first address.
\end{namedparagraph}

\end{proof}

\Needspace{5\baselineskip}
\begin{lemma}[Early assignment and target embedding]\label{lem:rom-target-embedding}
Early assignment changes the public-simulator game by at most
$D_{\mathrm{early}}^\sharp=(Q_1(Q_2+S)+\binom{Q_1}{2})\eta_t$.
Replacing its fresh raw words by the target-dependent words in the ROM reduction preserves the resulting joint visible law exactly.
\end{lemma}
\begin{proof}
In the public-simulator game, consider an additional operation on each external query to a previously unassigned, syntactically well-formed first address $(X,\rho,u)$ (of the prescribed salt and field lengths). Do not require the auxiliary field to encode a valid signature. After drawing $t$, assign a uniform raw word to $(X,t)$ if it is new, and abort otherwise. Assigning an unseen value early does not change the random-function law. Before the $j$-th such operation, the second table has at most $Q_2+S+j-1$ entries, from external reads, accepted signing replacements and earlier early assignments. Conditional on the common prefix, the fresh tag is uniform. Summing over at most $Q_1$ operations, the conflict probability is at most $\big(Q_1(Q_2+S)+\binom{Q_1}{2}\big)\eta_t$, bounded by $Q_1(Q_2+S+Q_1)\eta_t$ in the main proof. A repeated or already assigned first address returns its current value without new assignment, and malformed queries are answered normally. The most recent signing replacement determines the oracle value, including at previously assigned addresses.

For the target-embedding version, sample the independent target list before execution. Consume its next entry only at a new well-formed first query with a new second address. The unused targets are independent of the visible history and all previously consumed targets. Conditional on that history, the original raw word's valid block index is uniform within its range conditional on validity. Translation by the fixed encoding preserves the uniform ring law of the unused target, and $I$ is a bijection. Replacing the offset by $I(c_j-E(\rho,u))$ therefore leaves it uniform in $[0,K)$, independently of the block index. Invalid raw words are unchanged. More explicitly, for any valid word $w=Kk+i$, the probability of the old word lying in block $k$ is $K/2^{\ell_2}$ and the probability of the replacement offset $i$ is $1/K$, giving probability $2^{-\ell_2}$ for $w$. Invalid words retain their original mass $2^{-\ell_2}$. The full raw word is therefore uniform, not merely its decoded mask. This establishes exact equality with the early-assignment game after averaging over the independent challenge list. No assertion of uniformity conditional on the value of the challenge itself is needed.
\end{proof}

\Needspace{5\baselineskip}
\begin{lemma}[ROM extraction]\label{lem:rom-terminal}
The ideal target-embedding game yields a multi-target RISIS solution on every winning forgery except for an event of probability at most $\eta_t$.
\end{lemma}
\begin{proof}
The reduction first checks freshness, parsing and decoding, making at most one final second-domain read. It does not run the early-assignment rule at the final first-domain read. For a fresh message, the reconstructed context cannot be any context used in a signing request, even if that request aborted; this follows from injective framing, irrespective of the suffix. Thus no first entry in that context can have been assigned by signing. Every reconstructed first address of a publicly well-formed forgery is syntactically eligible for early assignment. If it was never queried externally, its value is still independent uniform conditional on the transcript, the forgery, the terminal second read and the decoded address, before testing the tag. Early assignments at other first addresses do not read this first cell. The tag equality costs at most $\eta_t$. Otherwise, if the final tag matches, the queried first address has an associated target and its second entry has not been overwritten by signing. The early-assignment conflict rule precludes another target assignment at the same second address. If the winning second word is valid, its decoded mask is $a^*=c_j-E(\rho^*,u^*)$. The reconstructed response therefore satisfies $F_h(z^*)=c_j$ and the verified norm gives $\|z^*\|\le\beta$. Output $(j,z^*)$. The argument can reject any malformed output or failed lattice check and ignore auxiliary verification, which can only increase the extraction success event relative to QTR verification.
\end{proof}

Combining Lemmas~\ref{lem:rom-signing-games}, \ref{lem:capped-simulation-law}, \ref{lem:rom-target-embedding} and~\ref{lem:rom-terminal} gives the sharper ideal-game error
\begin{align}\label{eq:rom-sharp}
 D_{\mathrm{ROM}}^\sharp
 &=\big(W(2Q_1+1)+\tbinom W2\big)\eta_s\nonumber\\
 &\quad+\big(W(2Q_2+1)+\tbinom W2\big)\eta_t\nonumber\\
 &\quad+\big(Q_1(Q_2+S)+\tbinom{Q_1}{2}+1\big)\eta_t.
\end{align}
In order, the games are the actual finite signer, the ideal signer, all-replacements refreshed signing, accepted-only refreshed signing, ideal public simulation, early assignment, target embedding and finally the bounded solver. Charge finite realization separately. The displayed error is at most $D_{\mathrm{ROM}}$ in~\eqref{eq:rom-security-bound}; we retain the latter for the concrete tables.

\begin{namedparagraph}{Local resources and numerical realization}
The solver receives $h$ from its challenger and computes $pk_L=\mathsf{Serialize}_L(h)$; it does not generate or approximate the lattice secret key. It generates an independent auxiliary oracle and key using the actual joint successful law. If auxiliary key generation can fail, retry independently with a freshly sampled auxiliary oracle on each invocation, retaining the oracle table of the successful invocation. For per-invocation success $p_A$ and cap $J_A$, the resulting law conditional on success is exact and the failure probability is $(1-p_A)^{J_A}$. An inverse-polynomial success probability permits a polynomial cap with negligible error. In the ROM, each auxiliary function admits lazy evaluation, including during key generation, local auxiliary signing and adversarial queries, using their common retained table. Their total number of evaluations and all work of the auxiliary algorithms are included in the solver's resources.

The lattice tables require at most $Q_1+S+1$ first-domain entries and $Q_2+Q_1+S+1$ second-domain entries in the extraction game, including terminal reads. The solver stores at most $\tau$ targets and $Q_1$ target/address associations, runs at most $S$ auxiliary signing invocations and $W$ public trials, and makes at most $S$ accepted raw lifts. In addition to table operations, it performs at most $Q_1$ offset substitutions, public encoding, and one terminal reconstruction. The concrete finite trials and lifts satisfy Lemmas~\ref{lem:finite-corrected-sampling} and~\ref{lem:finite-public-sampling}; their sequential replacement is charged in Appendix~\ref{app:simulation-realization}. Let $\Delta_L=(1-p_A)^{J_A}+\delta_{\mathrm{other}}$, where the latter term bounds any remaining realization error (zero for exact remaining operations). These errors are additive by sequential coupling, and do not include the ideal signing-abort probability, which is already reproduced. Equation~\eqref{eq:simulation-numerical} accounts for the numerical term once. Polynomial representations, query budgets and sampling caps give a polynomial-time classical solver. The routine invokes the adversary once.
\end{namedparagraph}

\Needspace{6\baselineskip}
\begin{lemma}[Bounded single-target conversion]\label{lem:bounded-target-list}
For $\tau\ge1$, a bounded single-target solver obtained from a $\tau$-target solver $\mathcal B_L$ has success
\[
 \epsilon_{\mathrm{RISIS},\mathrm{qual}}(\mathcal B'_L;\beta)
 =\frac{\alpha_{\mathrm{list}}}{\tau}
 \epsilon_{\tau\text{-}\mathrm{RISIS},\mathrm{qual}}(\mathcal B_L;\beta),
\]
where $\alpha_{\mathrm{list}}=\alpha_\tau\alpha_K^{\tau-1}\ge1-\tau2^{-J}$ and $\alpha_m=1-(1-m/2^{\lceil\log_2 m\rceil})^J$ for a common retry cap $J\ge1$.
\end{lemma}
\begin{proof}
To sample an integer in $[0,m)$, draw $\lceil\log_2 m\rceil$ bits per attempt and accept when the result is below $m$, aborting after $J$ failures. For $m=1$ return zero immediately. Each accepted integer has equal mass, and success has probability $\alpha_m\ge1-2^{-J}$. Choose the insertion index this way and independently generate $\tau-1$ ring elements using $I^{-1}$ on bounded uniform integers in $[0,K)$. Abort before invoking $\mathcal B_L$ if any draw fails. Their joint success has probability $\alpha_{\mathrm{list}}$, independent of the key and input challenge, and a union bound gives the stated lower bound. Conditional on success, the insertion index is uniform and independent of the full target list, since every list consists of independent uniform targets for every index. Run $\mathcal B_L$ on that list and return its response only if its winning index equals the insertion index. Conditional on the list and the solver output, this happens with probability $1/\tau$, even if some slots were never used. Multiplying proves the equality. The case $\tau=1$ needs no sampling. With $J=\lambda+\lceil\log_2\tau\rceil+1$ the failure is negligible for polynomial lists; at $\tau=2^{64}$, $J=256$ gives $\alpha_{\mathrm{list}}\ge1-2^{-192}$. The strictly bounded conversion thus multiplies only the computational term by $\tau/\alpha_{\mathrm{list}}$.
\end{proof}

\subsection{Quantum Signing Games and Single-Input Extraction}\label{app:qrom-realization}
We prove the signing-game estimates and the extraction inequalities of Theorem~\ref{thm:qrom-security}. All oracle domains are finite and padded as in Section~\ref{subsec:notation}. We first work with truly random base functions; their bounded realization is given at the end of the proof.

\Needspace{5\baselineskip}
\begin{lemma}[Adaptive cell refresh]\label{lem:qrom-cell-refresh}
Represent a uniform random bit-string function by a purified table. After at most $r$ accesses, the table is supported on Fourier configurations with at most $r$ nonzero cells. Given a reached classical context, let a fresh independent uniform $\ell$-bit label select a cell injectively within that context. Replacing the cell by an independent uniform value, retaining the old register in the environment, changes the joint purified vector by norm at most $\sqrt{2r2^{-\ell}}$. The same quantity bounds the trace distance of the visible states and the difference of success amplitudes under a common continuation and success test.
\end{lemma}
\begin{proof}
Write $|\widehat f\rangle$ for a Fourier configuration of the table, and $\operatorname{wt}(f)$ for the number of its nonzero labels. Initially every cell has Fourier label zero. An addition query, in the Fourier basis of its answer register, acts on a basis state as
\[
 |x,\widehat a\rangle|\widehat f\rangle
 \longmapsto |x,\widehat a\rangle|\widehat{f\oplus e_{x,a}}\rangle,
\]
where $e_{x,a}$ has value $a$ at $x$ and zero elsewhere. Hence one query increases the maximum weight by at most one. Every exterior operation commutes with the projector onto the weight-at-most-$r$ subspace, including each measurement operator for a classical outcome. Induction proves the support statement in every reached branch of positive probability. For independent tables the argument applies separately to each; accesses to another table are exterior operations.

Let $d$ be a reached context and $|\psi_d\rangle$ the normalized joint conditional state (with a purification if necessary). Write $\Pi_y$ for the projector onto a nonzero label at cell $y$. Then $\sum_y\|\Pi_y\psi_d\|^2\le r$. For the injective cell map $b\mapsto y(d,b)$,
\[
 2^{-\ell}\sum_b\|\Pi_{y(d,b)}\psi_d\|^2\le r2^{-\ell}.
\]
Introduce a register in the zero Fourier state and let $S_y$ exchange it with cell $y$. The swap fixes the zero-label component. On its orthogonal complement the original and swapped vectors are orthogonal, as only the swapped vector has a nonzero label in the new register. Thus
\[
 \|(I-S_y)|\psi_d,\widehat 0\rangle\|^2=2\|\Pi_y\psi_d\|^2.
\]
Retain orthogonal history and label registers in both purifications and average this identity over $d,b$. The norm bound follows; the swap cannot increase the support weight of the main table. Trace distance is at most the vector distance, and for a common continuation isometry $U$ and success projector $P$, the reverse triangle inequality bounds the difference of $\|PU\Psi\|$ and $\|PU\Psi'\|$ by $\|\Psi-\Psi'\|$. This proves all assertions without assuming the exterior state is independent of the selected context or table.
\end{proof}

\Needspace{5\baselineskip}
\begin{lemma}[Quantum signing games]\label{lem:qrom-signing-games}
For the capped signing experiments of Section~\ref{subsec:simulation}, the refresh and failed-replacement omission losses are bounded by~\eqref{eq:qrom-refresh-loss} and~\eqref{eq:qrom-hidden-loss}, respectively.
\end{lemma}
\begin{proof}
\begin{namedparagraph}{Refresh}
Compare reached trials in chronological order, padding to $W$ slots. At a reached trial first compare the ordinary first-cell read with a refresh followed by the same read. Conditional on the reached context and auxiliary field, the salt is fresh, and its address map is injective. Lemma~\ref{lem:qrom-cell-refresh} bounds the trace distance by $\sqrt{2R\eta_s}$. In the resulting experiment the newly read tag is uniform independently of the second table and the prefix before its generation. Signing is atomic, so no adversarial query intervenes between the reads. Apply the lemma to the second-cell refresh with this fresh tag, costing $\sqrt{2R\eta_t}$. Earlier swaps do not increase support; at most two base reads per signing trial, together with the other reads and padding, are covered by $R$. Unreached slots have zero cost. Summing the conditional bounds, weighted by reach probabilities (each at most one), yields~\eqref{eq:qrom-refresh-loss}.

The fully refreshed experiment draws fresh salt, tag, raw word and proposal in each reached trial. Fix a reached classical address $y$ and write $\omega_{F_yF_{\ne y}E}$ for the conditional joint state, with $E$ the exterior registers. Swapping in an independent uniform cell and reading its value classically gives, after tracing out the old cell,
\[
 \frac{1}{|\mathcal Y|}\sum_{w\in\mathcal Y}
 |w\rangle\langle w|\otimes\operatorname{Tr}_{F_y}\omega,
\]
where $\mathcal Y$ is the cell's range and $w$ records its new value. The same reduced state is obtained by keeping the old cell inaccessible to future queries at $y$, sampling $w$ independently and recording it in the replacement table. Subsequent coherent queries act identically on the active cells and exterior registers in both representations: at $y$ they add $w$ without accessing the old register. This equality of reduced channels holds also when the old cell is entangled with the exterior. Composition gives the last-write representation, including repeated writes.
\end{namedparagraph}
\begin{namedparagraph}{Omission}
Maintain both last-write tables and all private failed records with common local draws. A failed write can introduce a difference only at its own address, and a common accepted write removes any difference there. Thus the current difference set $B$ is contained in the union of failed addresses. In an accepted-only prefix, Lemma~\ref{lem:discarded-labels} gives uniform discarded labels conditional on the reached contexts, payloads, counts and accepted records, jointly with the exterior state. For a normalized conditional query state, the expected squared input mass at any one discarded first-domain address is at most $\eta_s$: the sum of input masses over its injectively indexed salt labels is at most one. The second-domain estimate is $\eta_t$. By the union bound on the squared masses, the joint expected mass on $B$ is at most $W(\eta_s+\eta_t)$, including a coherent combined-domain query.

For the addition unitaries $O,O'$ of the two interfaces, $(O-O')(I-\Pi_B)=0$ and
\[
 \|(O-O')\psi\|\le2\|\Pi_B\psi\|.
\]
For $0\le j\le Q$, let $G^{(j)}$ use the accepted-only interface for the first $j$ query slots and the all-replacements interface thereafter; pad inactive slots with identity channels. Both games maintain both tables and the private records with the same local signing transitions, which are independent of base values. Adjacent hybrids share the accepted-only prefix at slot $j$. Their query channels differ only on $B$ at that slot. Applying the vector estimate to a joint purification with orthogonal classical records bounds their trace distance by $2\sqrt{W(\eta_s+\eta_t)}$. The remaining adaptive computation is a common channel on the resulting states, so contractivity preserves this bound even if subsequent histories differ. The triangle inequality over the $Q$ slots, including final reads, gives~\eqref{eq:qrom-hidden-loss}. No collision-free conditioning is needed.
\end{namedparagraph}
\end{proof}

\begin{namedparagraph}{Domain-specific signing bounds}
Using separate support budgets $R_1,R_2$ in the refresh proof gives $D_{\mathrm{ref}}^\sharp=W(\sqrt{2R_1\eta_s}+\sqrt{2R_2\eta_t})$. For classically selected domains, condition at each query slot on the reached history and domain choice in the accepted-only prefix. If $p_{j,i}$ is the probability that slot $j$ selects domain $i$, the conditional trace-distance bounds are weighted by $p_{j,i}$. Summing gives
\[
 D_{\mathrm{hid}}^\sharp=2\sqrt W(\widehat Q_1\sqrt{\eta_s}+\widehat Q_2\sqrt{\eta_t}),
\]
when every execution has at most $\widehat Q_i$ slots in domain $i$, since $\sum_j p_{j,i}\le\widehat Q_i$. The conditional discarded-label law is preserved by the classical choice. For a coherent combined-domain interface use the common bound instead. We retain the conservative signing estimates in Theorem~\ref{thm:qrom-security}.
\end{namedparagraph}

\begin{namedparagraph}{Wrapped algorithm and predicate}
After the signing comparisons, use Lemma~\ref{lem:public-simulation} and replace ideal public trials and lifts by their bounded realizations as in~\eqref{eq:simulation-numerical}. Auxiliary initialization is realized by the independent capped retries of Lemma~\ref{lem:successful-initialization}; any additional bounded local deviation is included in $\Delta_L$. Initialization aborts are nonwinning outputs of the wrapped algorithm, not conditioned away. All these errors are charged before extraction.

Fix the qualified key, independent second and auxiliary functions and independent local coins. The finite wrapped algorithm has no further dependence on the first base function $H$ except through its designated calls. Purify adaptive measurements by retaining their outcomes in orthogonal history registers. Between scheduled first-base calls, use the classical control state to advance each branch until its next first-base call or termination, retaining discarded registers in the environment. The polynomial running-time cap bounds the length of each such controlled computation. Branches reaching a call supply its input and answer registers; terminated branches supply a fixed malformed padded input with an XOR-invariant answer register. A common base evaluation then advances the reached calls and acts trivially on the padded branches. Iterating gives $q'_1$ scheduled calls separated by $H$-independent isometries, with all padding before terminal reconstruction. Selecting a padding input cannot satisfy the predicate below.

The classical signing and exposure operations require no first-base calls in the public simulator. By Appendix~\ref{app:simulation-realization}, a coherent effective query uses one base call; the signing table takes precedence over reprogramming of that base. Thus $q'_1=Q_1$ suffices in the stated separate-domain interface. For a coherently selected combined lattice domain, implement the query by a scheduled call to each base function, using the same invariant-answer construction on the inactive domain and retaining the domain register. The extraction measurement is at the compiled first-base boundary, which accesses only that base. Use the actual compiled base-call counts, including inactive calls and padding, in the extraction and signing budgets. The ledger in Appendix~\ref{app:concrete-ledger} uses the separate-domain budgets.

The final side output $o$ records the raw forgery, transmitted tag, reconstructed address $x_{\mathrm{out}}$, reconstructed response, public lattice checks other than the first tag check, and signing log. Use a malformed padded address as sentinel for an abort or failed reconstruction. For supplied $x,\theta$, define $V(x,\theta,o)$ to require a well-formed $x=x_{\mathrm{out}}$, successful canonical reconstruction and public lattice checks, message freshness, and transmitted tag $\theta$. It uses no further oracle evaluation. A fresh message has a context different from every signing context by injectivity of~\eqref{eq:contexts}, so neither lattice signing table masks the forgery's cells, even after subsequent signing requests. Every full success therefore satisfies $V$ with challenge $H(x_{\mathrm{out}})$, establishing $P_{\mathrm{sim}}\le P_{\mathrm{rel}}$.
\end{namedparagraph}

\Needspace{5\baselineskip}
\begin{lemma}[Terminal-separated extraction]\label{lem:qrom-query-extraction}
For the wrapped algorithm just defined, the query-only experiment of Section~\ref{subsec:qrom} satisfies
\[
 \sqrt{P_{\mathrm{rel}}}\le\sqrt{\eta_t}+2q'_1\sqrt{P_{\mathrm{qry}}}
 \qquad(q'_1>0).
\]
For $q'_1=0$, $P_{\mathrm{rel}}\le\eta_t$.
\end{lemma}
\begin{proof}
We use the telescoping argument of Don, Fehr and Majenz~\cite[Lemma~1]{C:DonFehMaj20}, separating the terminal term before applying Cauchy--Schwarz. With the independent side information fixed, put $n_1=q'_1$. For a fixed $H,x,\theta$ write $H'=H[x\leftarrow\theta]$. Let $\phi_i^H$ be the state just before call $i$ ($0\le i<n_1$), and $\phi_{n_1}^H$ the final state. Write $A_{i\to j}^H$ for the operations from boundary $i$ to $j$ using $H$, including the inter-query isometries, so that $\phi_j^H=A_{i\to j}^H\phi_i^H$. The initial boundary includes the operations before the first call. Let $X_i$ project the call-$i$ input onto $x$ and $G_{x,\theta}$ project the final classical output onto $V(x,\theta,o)=1$.

Set $w_i=A_{i\to n_1}^{H'}\phi_i^H$. Since the two base unitaries agree off $x$,
\[
 w_i-w_{i+1}=A_{i+1\to n_1}^{H'}
 (A_{i\to i+1}^{H'}-A_{i\to i+1}^H)X_i\phi_i^H.
\]
Define $v_{i,0}=G_{x,\theta}A_{i\to n_1}^{H'}X_i\phi_i^H$ and $v_{i,1}=G_{x,\theta}A_{i+1\to n_1}^{H'}A_{i\to i+1}^HX_i\phi_i^H$. They are the unnormalized success vectors for measuring call $i$ and reprogramming before or after its evaluation. Applying $G_{x,\theta}$ and telescoping gives the exact identity
\begin{equation}\label{eq:qrom-telescope}
 G_{x,\theta}\phi_{n_1}^{H'}=G_{x,\theta}\phi_{n_1}^H+
 \sum_{i=0}^{n_1-1}(v_{i,0}-v_{i,1}).
\end{equation}

Take the weighted Hilbert direct sum of these vectors over $H,\theta,x$ and independent side information $\omega$, with squared norm $\mathbb E_{H,\theta,\omega}\sum_x\|v\|^2$. For each fixed $x$, the pair $(H',\theta)$ has the law of a uniform function and its value at $x$. Therefore the squared norm of the left side is exactly $P_{\mathrm{rel}}$. The first term on the right has squared norm $P_{\mathrm{term}}$, the probability of measuring the terminal address and then testing the predicate with an independent uniform tag. Each query vector has squared norm $P_{i,b}$, the success probability of its particular alternative. The triangle inequality and Cauchy--Schwarz give
\begin{align*}
 \sqrt{P_{\mathrm{rel}}}&\le\sqrt{P_{\mathrm{term}}}+\sum_{i,b}\sqrt{P_{i,b}}\\
 &\le\sqrt{P_{\mathrm{term}}}+2n_1\sqrt{P_{\mathrm{qry}}},
\end{align*}
where $P_{\mathrm{qry}}=(2n_1)^{-1}\sum_{i,b}P_{i,b}$. In the terminal term the transmitted tag has already been fixed before the independent uniform challenge, so $P_{\mathrm{term}}\le\eta_t$. When $n_1=0$, the wrapped output is independent of $H$, so the same tag-guessing estimate applies directly. This proves~\eqref{eq:qrom-mr-loss} and the zero-query case.
\end{proof}

\Needspace{5\baselineskip}
\begin{lemma}[Second-cell refresh and extraction]\label{lem:qrom-second-refresh}
Let $R_{2,\mathrm{pre}}$ bound the number of second-base calls before the selected query measurement. The query-only experiment satisfies
\[
 \sqrt{P_{\mathrm{qry}}}\le\sqrt{P_{\mathrm{fresh}}}+\sqrt{2R_{2,\mathrm{pre}}\eta_t}.
\]
The refreshed experiment can embed a single independent RISIS target and extract a valid short preimage on every successful branch.
\end{lemma}
\begin{proof}
Return to the joint random-function experiment by averaging over the independent side functions and coins. Choose a query alternative uniformly and measure its input. For valid measured $x=(X,\rho,u)$, sample a uniform tag $\theta$ after the measurement. Conditional on the measured prefix, the context may be correlated with the second table, but the new tag is independent. The map $\theta\mapsto(X,\theta)$ is injective. Apply Lemma~\ref{lem:qrom-cell-refresh} to this base cell, retaining all signing overrides and the original first-call reprogramming order. The refresh can precede the selected first call in both orders, since this call accesses only the first base table. For a malformed input leave the second table unchanged and assign zero success. Neither experiment conditions on eventual success.

The same continuation performs terminal reconstruction after the refresh and tests $V$; no earlier reconstruction is part of the side output. The common-success amplitude estimate proves the inequality. In the separate-domain public simulator, there are no signing base reads and terminal reconstruction follows every first-base call, including padding. Thus $R_{2,\mathrm{pre}}\le Q_2$ if no additional pre-boundary second-base calls are made. In all cases $R_{2,\mathrm{pre}}\le R$ by definition.

For target embedding, receive a uniform independent $c\in\RSringq$ from the qualified RISIS challenger and leave it unused until this boundary. Draw $w_0$ uniformly in $\{0,\ldots,2^{\ell_2}-1\}$, and set
\[
 w=\begin{cases}
 K\lfloor w_0/K\rfloor+I(c-E(\rho,u)),&w_0<T,\\
 w_0,&w_0\ge T.
 \end{cases}
\]
Conditional on the measured prefix and $\theta$ (but averaging over $c$), each valid word $Kj+i$ has probability $(K/2^{\ell_2})/K=2^{-\ell_2}$. Each invalid word has its original probability $2^{-\ell_2}$. Hence the replacement word is exactly uniform and independent of the prefix and the remaining base function, after averaging over the unused independent target. The fresh-cell experiment and the solver's classical replacement of the base cell have the same visible law by the last-write argument above. This does not assert uniformity for a fixed challenge value.

On success $V$ enforces $x_{\mathrm{out}}=x$ and transmitted tag $\theta$. Freshness excludes any signing override at $(X,\theta)$, so the valid decoded mask is $a=c-E(\rho,u)$. Reconstruction enforces $F_h(z^*)=a+E(\rho,u)=c$ and the lattice checks give $\|z^*\|\le\beta$. Output $z^*$; unsuccessful branches may abort. This uses only the one received target and does not require the auxiliary unforgeability hypothesis.
\end{proof}

\begin{namedparagraph}{Bounded solver and assembly}
For $q'_1>0$ the solver selects one of $m=2q'_1$ query alternatives before invoking the adversary. Draw $b=\lceil\log_2 m\rceil$ bits per attempt and accept an index below $m$, with a cap $J_{\mathrm{MR}}$. This succeeds with probability
\[
 \alpha_{\mathrm{MR}}=1-(1-m/2^b)^{J_{\mathrm{MR}}}\ge1-2^{-J_{\mathrm{MR}}}.
\]
Conditional on success the alternative is uniform; for a power-of-two range the selection is exact in one draw. On failure abort. The selection is independent of the challenge and all other randomness. Thus the bounded solver has success at least $\alpha_{\mathrm{MR}}P_{\mathrm{fresh}}$, including initialization aborts. A polynomial cap such as $J_{\mathrm{MR}}=\lambda+1$ suffices. The extraction operations are exact; finite signing and initialization deviations have already been charged outside the extraction loss.

The solver runs the adversary once with at most $S$ auxiliary signatures, $W$ public trials, $S$ bounded lifts, $S$ accepted overrides per lattice domain and one extraction override per domain. It reconstructs the forgery once. In the stated separate-domain interface the two base-call bounds are $Q_1$ and $Q_2+1$ (including the terminal second read); any other calls must be included in the actual budgets. For each independent base function with at most $N$ evaluations in the complete bounded circuit, use a $2N$-wise independent bit-string function~\cite{FOCS:Zhandry12}. The output probabilities of the circuit agree with those for a uniform function, including adaptive measurements and success tests. This follows by purifying the circuit: each output amplitude is a polynomial of degree at most $N$ in the indicators of individual function values, and its squared norm has degree at most $2N$. Independence matches every such moment. Use independent random polynomials over binary extension fields large enough for the padded inputs and outputs, truncating outputs to the desired lengths. A field degree that is a power of two and at least the larger bit length suffices. Construct it by successive quadratic extensions: over $\mathbb F_{2^d}$ choose an element $a$ of absolute trace one by testing a basis, and adjoin a root of $Z^2+Z+a$. The trace is a nonzero linear functional, and the image of $z\mapsto z^2+z$ is its kernel, so this polynomial is irreducible. Field construction and arithmetic in this tower have polynomial cost. Evaluating a polynomial of degree less than $2N$ with independent uniform coefficients at distinct input encodings gives the required independence, also after output truncation.

Count all auxiliary key-generation attempts, signing, exposure, padding and terminal evaluations; use independent functions in the capped initialization attempts, and analyze the complete circuit before conditioning. With the running-time cap of the adversary, the local algorithms' polynomial resource bounds and the polynomial caps on trials, initialization and selection, the complete solver has polynomial running time in these resources and the security parameter. This includes reversible function evaluation, table lookup and compilation of adaptive control. The exponential purified tables are not part of the solver.

Put $p=\epsilon_{\mathrm{RISIS},\mathrm{qual}}(\mathcal B_L;\beta)/\alpha_{\mathrm{MR}}$ and $\Delta=\delta_{\mathrm{num}}+\Delta_L+D_{\mathrm{ref}}^{\mathrm{cap}}+D_{\mathrm{hid}}^{\mathrm{cap}}$. For either $i\in\{0,L\}$ and $q'_1>0$, the preceding lemmas yield
\begin{equation}\label{eq:qrom-query-sharp}
\begin{aligned}
 \Pr[\mathsf{Game}_{\mathrm{QTR},i}^{\mathcal A}(1^\lambda)=1]
 &\le \Delta+\big[\sqrt{\eta_t}+2q'_1\big(\sqrt p\\
 &\hspace{35mm}+\sqrt{2R_{2,\mathrm{pre}}\eta_t}\big)\big]^2.
\end{aligned}
\end{equation}
Since $R\ge1$ and $R_{2,\mathrm{pre}}\le R$, the expression in square brackets is at most $(2q'_1+1)(\sqrt p+\sqrt{2R\eta_t})$. Squaring recovers~\eqref{eq:qrom-security-bound} with the new solver and selector. For $q'_1=0$ the bound is $\Delta+\eta_t$, which also implies the conservative bound with an aborting solver and $\alpha_{\mathrm{MR}}=1$. The numerical ledger in Appendix~\ref{app:concrete-ledger} therefore retains valid upper bounds.
\end{namedparagraph}

\section{Concrete Hardness and Instantiation Details}\label{app:hardness}
We first specify the concrete reference key law, including bounded generation and qualification, then relate its short-preimage problem to homogeneous ring-SIS. The reduction also applies to other qualified key laws with the same geometry.

\subsection{Qualified key generation}\label{app:key-law}
\begin{namedparagraph}{Candidate law}
For $n=512$, $q=12289$, put $L=(117/100)^2q$ and $\sigma_k^2=L/(2n)$. Draw the $2n$ coefficients of $(f,g)$ independently from $[-64,64]\cap\mathbb Z$ with probabilities $w_j/W_k$, where
\[
 w_j=\left\lceil 2^{256}\exp(-j^2/(2\sigma_k^2))\right\rceil,
 \qquad W_k=\sum_{j=-64}^{64}w_j.
\]
The reference generator, QTR-KG-v1, draws each coefficient by sampling a uniform 260-bit integer, repeating at most 256 times until it is below $W_k$, then applying the inverse cumulative weight table in increasing coefficient order. Exhaustion of a scalar draw aborts key generation. For each of at most 4096 complete candidates, apply the following tests in order:
\begin{enumerate}
\item Require both coefficient sums to be odd and $\|f\|^2+\|g\|^2\le L$.
\item In the rational ring, put $D_0=\bar f f+\bar g g$. Require $q^2(D_0^{-1})_0\le L$, where the subscript denotes the constant coefficient. Require $f$ invertible in $\RSringq$.
\item Compute $(F,G)$ by the deterministic solver below; reject on solver failure or if any coefficient of $F,G$ has absolute value greater than 127.
\item Compute the weighted leaves of Appendix~\ref{app:recursive-geometry} using $D=\bar g g/105^2+\bar f f/53^2$ and $q^2/(105^2 53^2D)$. Require all squared widths $\nu_j^2\in[4/25,4]$ and the certified envelope test below.
\end{enumerate}
On the first accepted candidate return $(h,(f,g,F,G))$ with $h=g/f\bmod q$, encoded as 512 canonical 14-bit residues in coefficient order, most significant bits first; if the candidate cap is reached, return $\bot$. Arithmetic faults are implementation failures, not candidate rejection rules.
\end{namedparagraph}

\begin{namedparagraph}{Canonical NTRU completion}
We use the recursive norm descent and lifting technique of Falcon~\cite{SPEC:Falcon20}, with exact rational reductions. At degree $m>1$, let $N_m(a)$ be the unique element of $\mathbb Z[V]/(V^{m/2}+1)$ satisfying $a(X)a(-X)=N_m(a)(X^2)$ in $\mathbb Z[X]/(X^m+1)$. Write $\operatorname{Lift}(b)=b(X^2)$. At degree one, use the integer extended Euclidean algorithm with floor quotients and nonnegative gcd (initial Bezout rows $(1,0),(0,1)$). If the gcd is not one return failure; otherwise, for $uf+vg=1$ return $(-qv,qu)$.
At degree $m>1$, recursively complete $(N_m(f),N_m(g))$ to $(F',G')$, propagating failure. Initialize
\[
 F=\operatorname{Lift}(F')g(-X),\qquad
 G=\operatorname{Lift}(G')f(-X).
\]
Let $b(a,b')$ be the maximum bit length of the absolute coefficients of the pair (zero has bit length zero). For at most 4096 iterations at this level compute
\begin{align*}
 t&=\max(0,b(F,G)-b(f,g)-24),\\
 V&=(F\bar f+G\bar g)/(f\bar f+g\bar g),\\
 k&=2^t\operatorname{RoundEven}(2^{-t}V).
\end{align*}
In the last line the rational coefficients are rounded to the nearest integer, with ties to even. Stop successfully if $k=0$ and $t=0$; if $k=0$ and $t>0$, return failure. Otherwise update $(F,G)\gets(F-kf,G-kg)$. Return failure if the loop ends without successful termination. Check the exact NTRU residual before returning from each nontrivial level.
\end{namedparagraph}

\Needspace{6\baselineskip}
\begin{lemma}[Exact completion]\label{lem:key-completion}
On a candidate passing the parity and reciprocal checks, the procedure deterministically returns either failure or a completion satisfying $fG-gF=q$.
\end{lemma}
\begin{proof}
Odd coefficient sums imply nonzero input polynomials. Each cyclotomic polynomial $X^m+1$ at a power-of-two degree is irreducible over $\mathbb Q$; its norm maps nonzero elements to nonzero elements, and the denominator $f\bar f+g\bar g$ has positive values at all embeddings. All rational divisions are thus defined. The scalar Bezout equation implies $f(qu)-g(-qv)=q$. By induction the recursive output satisfies $N_m(f)G'-N_m(g)F'=q$. The lifted difference is
\[
 fG-gF=\operatorname{Lift}(N_m(f)G'-N_m(g)F')=q.
\]
Each update subtracts $kfg$ from both terms of the difference and leaves it invariant. The floor-quotient Euclidean algorithm, exact rounding and finite loop bounds fix all choices and termination decisions. No claim that every candidate admits an accepted completion is needed.
\end{proof}

\begin{namedparagraph}{Numerical qualification}
The two unweighted block means are $(D_0)_0=\|f\|^2+\|g\|^2$ and $q^2(D_0^{-1})_0$. By Corollary~\ref{cor:mean-weight}, their bounds by $L$ imply the required cap $\sqrt L$ on all unweighted Gram--Schmidt lengths. Lemma~\ref{lem:weighted-gram} identifies the two weighted block weights, so only $(f,g)$ determines the squared widths used in qualification.

For reproducible real-number comparisons we use the following integer enclosure. For rational $0\le x_-\le x\le x_+$, fix a scale $M=2^b$ and Taylor degree $T$. Set $a=\lfloor Mx_-\rfloor$, $c=\lceil Mx_+\rceil$ and require $2c\le M(T+2)$. Starting with $l_0=u_0=M$, compute
\[
 l_i=\left\lfloor\frac{a l_{i-1}}{Mi}\right\rfloor,
 \qquad u_i=\left\lceil\frac{c u_{i-1}}{Mi}\right\rceil.
\]
Use $S_-=\sum_{i=0}^T l_i$, $S_+=\sum_{i=0}^T u_i+2u_{T+1}$ and define
\[
 E_-=\left\lfloor M^2/S_+\right\rfloor,
 \qquad E_+=\left\lceil M^2/S_-\right\rceil.
\]
The candidate table uses $(b,T)=(420,512)$ and $x_-=x_+=j^2/(2\sigma_k^2)$; the ceilings of $2^{256}E_-/M$ and $2^{256}E_+/M$ coincide for every nonzero $j$, while $w_0=2^{256}$. The companion program certifies these integer comparisons and $5\cdot2^{260}<8W_k\le 8\cdot2^{260}$.

For the envelope use Machin's identity
\[
 \pi=16\arctan(1/5)-4\arctan(1/239).
\]
Bound each arctangent by its first 64 alternating terms and that sum plus its first omitted term. For each leaf use the resulting rational bounds on $x=2\pi^2\nu_j^2$, with $(b,T)=(192,256)$, and let $e_j=E_+$ at this scale. Beginning at $P_0=M$, set
\[
 P_j=\left\lceil P_{j-1}\frac{M+e_j}{M-e_j}\right\rceil.
\]
Accept if $20P_{2n}\le101 M$. This outward-rounded test is itself part of the reference predicate.
\end{namedparagraph}

\Needspace{6\baselineskip}
\begin{lemma}[Qualification soundness]\label{lem:key-qualification}
Every reference output meets the algebraic and geometric qualification conditions of Section~\ref{subsec:params}.
\end{lemma}
\begin{proof}
Induction on $i$ gives $l_i/M\le x^i/i!\le u_i/M$. After term $T+1$ the successive term ratios are at most $c/(M(T+2))\le1/2$. Consequently $S_-/M\le e^x\le S_+/M$, and taking reciprocals gives $E_-/M\le e^{-x}\le E_+/M$. On the specified leaf interval the resulting $e_j$ are strictly below $M$ (already the lower Taylor sum through degree one exceeds $M$ by more than one scale unit). Monotonicity of $(1+y)/(1-y)$ on $[0,1)$ and induction on $j$ give
\[
 M\prod_{i=1}^{j}\coth(\pi^2\nu_i^2)\le P_j.
\]
Thus the test enforces~\eqref{eq:qualification}. The width and unweighted length conditions follow from the preceding exact comparisons. The NTRU relation follows from Lemma~\ref{lem:key-completion} and invertibility is explicitly checked.
\end{proof}

\Needspace{6\baselineskip}
\begin{lemma}[Bounded qualified key law]\label{lem:key-cap}
Let $A$ be reference qualification of a fully drawn candidate, $p_k=\Pr[A]>0$, and $\mu_k$ the joint output law conditioned on $A$. With independent uniform bits, the bounded reference generator has conditional output law $\mu_k$. Its probability of scalar exhaustion is below $2^{-340}$.
\end{lemma}
\begin{proof}
For each $r<W_k$, its probability of being returned in one capped scalar call is
\[
 2^{-260}\sum_{i=0}^{255}(1-W_k/2^{260})^i.
\]
This is independent of $r$, so conditional on return the coefficient has exactly the specified law. Let $s=(1-(1-W_k/2^{260})^{256})^{2n}$ be the probability of completing all scalar calls in an attempt. Conditional on completion the $2n$ coefficients are independent. An attempt continues with probability $c_k=s(1-p_k)$. For any joint output event $E$, its probability of being returned within $J_k=4096$ attempts is
\[
 sp_k\mu_k(E)\sum_{i=0}^{J_k-1} c_k^i.
\]
Dividing by the probability of any successful output gives $\mu_k(E)$. Candidate-cap failure has probability $c_k^{J_k}$, and scalar exhaustion probability $(1-s)\sum_{i=0}^{J_k-1}c_k^i$. Since $W_k/2^{260}>5/8$, a union bound over at most $2^{22}$ scalar calls gives
\[
 2^{22}(3/8)^{256}<2^{-340}.
\]
\end{proof}

The reference test vector with seed 0 supplies a qualifying candidate of exact probability at least $2^{-4133}$, certifying $p_k>0$ (the certificate computes the product of its coefficient probabilities). This lower bound establishes existence, not an efficient asymptotic acceptance rate. In 16 paired test streams (793 candidates), the exact and representation-size generators returned identical first accepted keys and completions; four further randomized reference runs produced qualified keys. These tests complement the exact reference specification.

\begin{namedparagraph}{Evaluation key policies}
The representation-size campaign used the same coefficient table, with a floating reciprocal screen before the exact check and a floating Babai completion checked by exact residuals. Its generator and preparation source are identified in the companion records; the 24 accepted keys required 1383 candidates. The optimized timing campaign uses fresh qualified keys under its implementation policy. The measurements in Section~\ref{sec:evaluation} concern these implementations, not the exact reference generator. For each generator the security assumption concerns its own successful public-key law.
\end{namedparagraph}

\subsection{Reduction to qualified ring-SIS}\label{app:bridge}
We use the random-preimage collision idea underlying GPV-style lattice signatures~\cite{STOC:GPV08}, specialized to the qualified geometry and concrete norm bounds. We first bound shifted Gaussian masses, then use the reciprocal pairs to sharpen these bounds uniformly over qualified keys.

\Needspace{5\baselineskip}
\begin{lemma}[Shifted Gaussian coset masses]\label{lem:shifted-mass}
Let $\Lambda\subset\mathbb R^d$ be a full-rank lattice with an ordered basis of Gram--Schmidt lengths $g_1,\ldots,g_d$. For $s>0$ define
\[
 e_s(g)=\frac{2}{e^{2\pi^2s^2/g^2}-1},\qquad
 \mathcal Z_{\Lambda+a}(s)=\sum_{x\in\Lambda+a}e^{-\|x\|^2/(2s^2)}.
\]
If $e_s(g_j)<1$ for every $j$, then for every real shift $a$,
\begin{align*}
 \mathcal Z_{\Lambda+a}(s)&\ge
 \frac{(\sqrt{2\pi}s)^d}{\det\Lambda}\prod_{j=1}^d(1-e_s(g_j)),\\
 \mathcal Z_{\Lambda+a}(s)&\le
 \frac{(\sqrt{2\pi}s)^d}{\det\Lambda}\prod_{j=1}^d(1+e_s(g_j)).
\end{align*}
\end{lemma}
\begin{proof}
Write each coset element uniquely as $x=a+\sum_j k_j b_j$ with $k_j\in\mathbb Z$, where $b_j$ is the ordered basis. Its squared norm is $\sum_j g_j^2(k_j-\mu_j)^2$, where $\mu_j$ depends only on the shift and later coordinates. For fixed later coordinates, summation over $k_1$ contributes $Z_{s/g_1}(\mu_1)$. By Lemma~\ref{lem:scalar-mass} this factor lies between $(\sqrt{2\pi}s/g_1)(1-e_s(g_1))$ and $(\sqrt{2\pi}s/g_1)(1+e_s(g_1))$, uniformly in the center. Pull these constants outside the remaining nonnegative sums and repeat for $k_2,\ldots,k_d$. Since $\prod_jg_j=\det\Lambda$, the two bounds follow.
\end{proof}

\Needspace{5\baselineskip}
\begin{lemma}[Extremal reciprocal products]\label{lem:reciprocal-products}
Let $s,q>0$, $G_\star\ge\sqrt q$, and let $g,g'>0$ satisfy $gg'=q$ and $g,g'\le G_\star$. Write $G_{\min}=q/G_\star$. If $e_s(G_\star)<1$, then
\begin{align*}
 (1-e_s(g))(1-e_s(g'))&\ge(1-e_s(G_\star))(1-e_s(G_{\min})),\\
 (1+e_s(g))(1+e_s(g'))&\le(1+e_s(G_\star))(1+e_s(G_{\min})).
\end{align*}
\end{lemma}
\begin{proof}
Parameterize the pair by $g=\sqrt q\,e^{t/2}$ and $g'=\sqrt q\,e^{-t/2}$. Then $|t|\le2\ln(G_\star/\sqrt q)$. Put $u=(2\pi^2s^2/q)e^{-t}$ and $E(t)=2/(e^u-1)=e_s(g)$. The function $e_s(g)$ is increasing in $g$, so $E(t)<1$ throughout the interval. Differentiating gives
\[
 E'(t)=\frac{2ue^u}{(e^u-1)^2},\qquad
 E''(t)=E'(t)(u\coth(u/2)-1)>0.
\]
The last inequality follows from $\tanh x<x$ for $x>0$. For $f_-(t)=\ln(1-E(t))$,
\[
 f_-''(t)=-\frac{E''(t)}{1-E(t)}-\frac{E'(t)^2}{(1-E(t))^2}<0.
\]
Hence $f_-(t)+f_-(-t)$ is even and concave; its minimum is attained at an endpoint. For $f_+(t)=\ln(1+E(t))=\ln\coth(u/2)$, differentiation gives
\[
 f_+'(t)=\frac{u}{\sinh u},\qquad
 f_+''(t)=\frac{u}{\sinh u}(u\coth u-1)>0.
\]
The even convex sum $f_+(t)+f_+(-t)$ is maximized at an endpoint. Exponentiating and noting that either endpoint gives the pair $(G_\star,G_{\min})$ proves both inequalities.
\end{proof}

For the concrete qualified keys, put $d=2n$, $G_\star=1.17\sqrt q$, and $G_{\min}=q/G_\star$. Lemma~\ref{lem:reciprocal-geometry} pairs the unweighted Gram--Schmidt lengths as $\ell_i^{\mathrm{GS}}$ and $q/\ell_i^{\mathrm{GS}}$. Define
\begin{align*}
 L_s^\star&=[(1-e_s(G_\star))(1-e_s(G_{\min}))]^n,\\
 U_s^\star&=[(1+e_s(G_\star))(1+e_s(G_{\min}))]^n.
\end{align*}
For any $s$ with positive lower factors, Lemmas~\ref{lem:shifted-mass} and~\ref{lem:reciprocal-products} bound the mass of every real shift of $\Lambda_h$ between $(\sqrt{2\pi}s)^d L_s^\star/q^n$ and $(\sqrt{2\pi}s)^d U_s^\star/q^n$, since $\det\Lambda_h=q^n$.

\Needspace{7\baselineskip}
\begin{proposition}[Qualified homogeneous bridge]\label{prop:qualified-bridge}
For the concrete qualified geometry of Section~\ref{subsec:params}, a single-target qualified RISIS solver at norm $3000$ yields a qualified homogeneous ring-SIS solver at norm $4200$, with one invocation of the former and success preservation greater than $0.69$ in the ideal sampling experiment. This holds for classical or quantum solvers with classical challenge and response, on the same qualified public-key distribution.
\end{proposition}
\begin{proof}
Let $\mathcal B$ be the RISIS solver, $\beta=3000$, and $B=4200$. Given a qualified public key $h$, the homogeneous solver $\mathcal B'$ proceeds as follows:
\begin{enumerate}
 \item Draw $Z\gets D_{\mathbb Z^d,s}$ and set $c=F_h(Z)$.
 \item Invoke $z\gets\mathcal B(h,c)$. Return $\bot$ unless $z\in\mathbb Z^d$, $F_h(z)=c$ and $\|z\|\le\beta$.
 \item Return $y=Z-z$ if $y\ne0$ and $\|y\|\le B$; otherwise return $\bot$.
\end{enumerate}
The reduction receives no trapdoor.

\emph{Target distribution.} The fibres of $F_h$ are cosets of $\Lambda_h$. Their Gaussian masses have the uniform lower bound above, and the ambient normalizer is at most $(\sqrt{2\pi}s)^d(1+e_s(1))^d$ by Lemma~\ref{lem:scalar-mass}. Thus, for every $c_0\in\RSringq$,
\[
 \Pr[F_h(Z)=c_0\mid h]\ge\frac{\alpha_s^\star}{q^n},
 \qquad \alpha_s^\star=\frac{L_s^\star}{(1+e_s(1))^d}.
\]
Write $p_{\mathcal B}(h,c_0)$ for the probability of a valid response on $(h,c_0)$, over the solver's execution. The probability of a valid response to the planted target at fixed $h$ is
\begin{align*}
 &\sum_{c_0\in\RSringq}\Pr[F_h(Z)=c_0\mid h]p_{\mathcal B}(h,c_0)\\
 &\hspace{1em}\ge \frac{\alpha_s^\star}{q^n}\sum_{c_0\in\RSringq}p_{\mathcal B}(h,c_0).
\end{align*}
Averaging over the unchanged qualified key distribution gives success at least $\alpha_s^\star\epsilon_{\mathrm{RISIS},\mathrm{qual}}(\mathcal B;\beta)$.

\emph{Conditional distribution.} Given $h,c$, the solver receives only those inputs and has independent internal randomness (or an independent quantum initial state). Its classical output is therefore conditionally independent of the hidden sample $Z$. In particular, for outputs of positive probability,
\[
 \Pr[Z=x\mid h,c,z]=\Pr[Z=x\mid h,c].
\]
The latter distribution is the ambient Gaussian restricted to the fibre $F_h^{-1}(c)$. This argument also holds for a quantum solver with classical inputs and output, since its output law is a function of $h,c$ alone.

\emph{Difference norm and nonzeroness.} Fix any valid output $z$ and choose $0<\vartheta<1$. Put $s'=s/\sqrt{1-\vartheta}$. Completing the square gives
\begin{align*}
 -\|Z\|^2+\vartheta\|Z-z\|^2
 ={}&-(1-\vartheta)\left\|Z+\frac{\vartheta}{1-\vartheta}z\right\|^2\\
 &+\frac{\vartheta}{1-\vartheta}\|z\|^2.
\end{align*}
The conditional exponential moment is a ratio of Gaussian sums over the shifted fibre and the original fibre, multiplied by $\exp(\vartheta\|z\|^2/(2s^2(1-\vartheta)))$. Using the upper mass bound at $s'$ and lower bound at $s$, and $\|z\|\le\beta$, gives
\begin{align*}
 &\mathbb E[e^{\vartheta\|Z-z\|^2/(2s^2)}\mid h,c,z]\\
 &\quad\le\frac{U_{s'}^\star}{L_s^\star}(1-\vartheta)^{-d/2}
 \exp\left(\frac{\vartheta\beta^2}{2s^2(1-\vartheta)}\right).
\end{align*}
Markov's inequality then yields $\Pr[\|Z-z\|>B\mid h,c,z]\le D_B^\star$, where
\[
 D_B^\star=\frac{U_{s'}^\star}{L_s^\star}(1-\vartheta)^{-d/2}
 \exp\left(\frac{\vartheta}{2s^2}\left[\frac{\beta^2}{1-\vartheta}-B^2\right]\right).
\]
Since the unnormalized mass of any individual vector is at most one, the same fibre lower bound gives
\[
 \Pr[Z=z\mid h,c,z]\le J_s^\star=\frac{q^n}{(\sqrt{2\pi}s)^d L_s^\star}.
\]
These two estimates hold for every valid solver output.

\emph{Success transfer.} On a valid response, $F_h(Z-z)=0$. By the union bound the conditional probability of producing a nonzero vector of norm at most $B$ is at least $1-D_B^\star-J_s^\star$. Combining with the target-distribution bound gives
\begin{align*}
 \epsilon_{\mathrm{RSIS},\mathrm{qual}}(\mathcal B';B)
 &\ge\kappa_{\mathrm{bridge}}\epsilon_{\mathrm{RISIS},\mathrm{qual}}(\mathcal B;\beta),\\
 \kappa_{\mathrm{bridge}}&=\alpha_s^\star(1-D_B^\star-J_s^\star),
\end{align*}
whenever the factor on the right is nonnegative. For $s=167/2$ and $\vartheta=7/125$, with $n=512$, $q=12289$, $\beta=3000$, and $B=4200$, the 640-bit Arb certificate in \texttt{check\_concrete\_security.py} verifies $e_s(G_\star)<1$ and the outward bounds
\[
 \alpha_s^\star>0.75052,\qquad D_B^\star<0.075481,
 \qquad J_s^\star<2^{-938}.
\]
Substitution gives $\kappa_{\mathrm{bridge}}>0.75052(1-0.075481-2^{-938})>0.69$. This Gaussian width is used only in the reduction.
\end{proof}

The bounded realization uses two elementary statistical-distance estimates, which also apply to the finite samplers of Appendix~\ref{app:encoding}.
\Needspace{5\baselineskip}
\begin{lemma}[Finite weight and cumulative-cut errors]\label{lem:finite-weight-cdf}
Let $w,\widehat w$ be nonnegative weight vectors on a finite ordered alphabet, with positive sums $W_0,\widehat W_0$. Their normalized distributions satisfy
\[
 \Delta(w/W_0,\widehat w/\widehat W_0)\le\frac{\|w-\widehat w\|_1}{W_0},
\]
where $\Delta$ is statistical distance (half the $\ell_1$ distance). If cumulative probabilities on an alphabet of size $N$ are rounded down to multiples of $2^{-b_0}$, the resulting distribution differs by at most $(N-1)2^{-b_0}$.
\end{lemma}
\begin{proof}
The triangle inequality gives
\begin{align*}
 2\Delta&\le\frac{\|w-\widehat w\|_1}{W_0}
 +\widehat W_0\left|\frac1{W_0}-\frac1{\widehat W_0}\right|\\
 &\le\frac{2\|w-\widehat w\|_1}{W_0}.
\end{align*}
For the cumulative cuts, let $d_j$ be the difference of the rounded and exact cumulative probability at boundary $j$. The endpoints have $d_0=d_N=0$, and $|d_j|\le 2^{-b_0}$ at the internal boundaries. Each probability difference equals $d_j-d_{j-1}$. Thus half their sum of absolute values is at most $\sum_{j=1}^{N-1}|d_j|$, proving the second bound.
\end{proof}

\Needspace{5\baselineskip}
\begin{corollary}[Bounded homogeneous bridge]\label{cor:finite-bridge}
For the parameters of Proposition~\ref{prop:qualified-bridge}, there is a bounded public realization of its solver with sampling deviation $\Delta_{\mathrm{bridge}}<2^{-486}$ and
\begin{equation}\label{eq:qualified-bridge}
 0.69\,\epsilon_{\mathrm{RISIS},\mathrm{qual}}(\mathcal B;3000)
 \le\epsilon_{\mathrm{RSIS},\mathrm{qual}}(\mathcal B';4200)
 +\Delta_{\mathrm{bridge}}.
\end{equation}
The right-hand advantage uses the same conditioned key distribution and the enlarged solver resources.
\end{corollary}
\begin{proof}
For each scalar coordinate, take support $[-M_0,M_0]\cap\mathbb Z$, where $M_0=8192$ and $N=2M_0+1=16385$. The ideal weight at $j$ is $w_j=e^{-j^2/(2s^2)}$. At scale $2^{512}$ choose a nonnegative integer approximation within two scale units, retaining the exact integer $2^{512}$ at zero. The public table can be constructed by taking the floor of a certified lower endpoint (clipped at zero); the 640-bit Arb certificate checks the error for each positive index, and symmetry supplies the negative indices. Dividing by the scale gives a vector of weights with total absolute error at most $2N2^{-512}$. The original normalizer on this support is at least $w_0=1$, so Lemma~\ref{lem:finite-weight-cdf} bounds the normalized-weight change by $2N2^{-512}$. Normalize the integer weights by their exact sum, and round cumulative cuts down at scale $2^{512}$. The rounded cuts yield a sampler using exactly 512 independent random bits per coordinate. By the same lemma, the additional error is at most $(N-1)2^{-512}$.

The statistical distance from truncation is the omitted mass. Since the full scalar normalizer is at least one, bounding the successive omitted terms by a geometric series yields
\[
 \tau_s\le\frac{2e^{-(M_0+1)^2/(2s^2)}}{1-e^{-(M_0+1)/s^2}}.
\]
For $j\ge M_0+1$, the ratio of successive positive-tail weights is
\[ e^{-(2j+1)/(2s^2)}\le e^{-(M_0+1)/s^2}. \]
The interval certificate bounds the displayed tail at $s=167/2$ and verifies
\[
 \Delta_{\mathrm{bridge}}\le1024(3N2^{-512}+\tau_s)<2^{-486}.
\]
Here the product-distribution distance is at most the sum of scalar distances, by coupling each coordinate independently and bounding the probability of any mismatch. The same key and solver are used in both experiments; whenever the Gaussian draws agree, the subsequent classical inputs and output laws agree. Thus the finite solver's success differs from ideal success by at most $\Delta_{\mathrm{bridge}}$, also for a quantum solver with classical input and output. Proposition~\ref{prop:qualified-bridge} gives~\eqref{eq:qualified-bridge}. The bounded reduction uses public tables, finite integer arithmetic, modular convolution and one solver invocation for these fixed parameters.
\end{proof}
This finite single-target reduction incurs the single-target conversion factor of Section~\ref{subsec:assumptions} when used in the ROM list-target bound. For an asymptotic family, the corresponding public sampler and checks must be efficient, with the appropriate sampling error.

\Needspace{6\baselineskip}
\begin{proposition}[Transfer from the base key law]\label{prop:key-conditioning}
Draw $(f,g)$ from the independent finite coefficient law of Appendix~\ref{app:key-law}; let $I$ be invertibility of $f$. Define the base public key as $h=g/f\bmod q$ conditioned on $I$. If $A\subseteq I$ denotes acceptance by the selected qualification policy, with $p_I=\Pr[A\mid I]>0$, then for any classical or quantum homogeneous solver $\mathcal B'$ with classical inputs and outputs,
\[
 \epsilon_{\mathrm{RSIS},\mathrm{qual}}(\mathcal B';4200)
 \le \epsilon_{\mathrm{RSIS},\mathrm{base}}(\mathcal B';4200)/p_I.
\]
Here the qualified law is the candidate law conditioned on $A$ and pushed forward to $h$.
\end{proposition}
\begin{proof}
Write $v(h)\in[0,1]$ for the success probability of $\mathcal B'$ on input $h$. In either computational model this is a function of $h$ alone. The law of total expectation gives
\[
 \mathbb E[v(h)\mid I]\ge p_I\mathbb E[v(h)\mid A].
\]
The two expectations are the base and qualified advantages. The argument does not require $A$ to be decidable from $h$; the same reasoning includes independent solver randomness and, for randomized completion, independent completion coins in the candidate space.
\end{proof}
Combining Proposition~\ref{prop:key-conditioning} with~\eqref{eq:qualified-bridge} yields
\begin{equation}\label{eq:key-conditioning}
 \epsilon_{\mathrm{RISIS},\mathrm{qual}}(\mathcal B;3000)
 \le \frac{\epsilon_{\mathrm{RSIS},\mathrm{base}}(\mathcal B';4200)/p_I
 +\Delta_{\mathrm{bridge}}}{0.69}.
\end{equation}
This holds for the exact reference law by Lemma~\ref{lem:key-cap}, and for an implementation law when its complete attempts use the stated base candidates and its successful law is the corresponding conditioned law. The base distribution is a Gaussian NTRU quotient, not uniform ring-SIS. An asymptotic implication additionally requires an inverse-polynomial $p_I$ and efficient realization of the bridge; the concrete empirical rates do not imply this.

\begin{namedparagraph}{Ideal Gaussian candidates}
For a single infinite discrete Gaussian of width $\sigma_k$, the probability outside $[-64,64]$ is bounded by
\[
 \tau_k\le
 \frac{2\exp(-65^2/(2\sigma_k^2))}
 {1-\exp(-131/(2\sigma_k^2))}.
\]
This follows from the decreasing positive-tail ratios and a normalizer at least one. Integer-weight rounding adds at most $129\cdot2^{-256}$ in statistical distance by Lemma~\ref{lem:finite-weight-cdf}. Coupling the $2n$ coefficients independently bounds the raw-candidate distance by $\delta_k\le1024(\tau_k+129\cdot2^{-256})<2^{-174}$, certified by the integer enclosure above. For the ideal raw law write $i_G=\Pr_G[I]$ and let $\epsilon_{\mathrm{RSIS},G}$ be the solver's success on its quotient conditioned on $I$. Extend the reference acceptance event by rejection outside the finite support. Since $\mathbf 1_Av(h)$ takes values in $[0,1]$ (zero off $I$),
\[
 p_k\epsilon_{\mathrm{RSIS},\mathrm{qual}}
 \le i_G\epsilon_{\mathrm{RSIS},G}+\delta_k.
\]
This is a loss bound on success, not a bound of $\delta_k$ on the conditioned key distance.
\end{namedparagraph}

\subsection{Estimator methodology}\label{app:estimator-method}
The estimates were obtained in SageMath 10.8 using Lattice Estimator~\cite{MISC:LatticeEstimator}. The SIS inputs have $n=512$, $m=1024$, $q=12289$, Euclidean norm and length bounds $5833.928864838857$ (Falcon-512 calibration), $3000$ and $4200$. The nominal NTRU input is circulant with $n=m=512$, $q=12289$ and coefficient width $4.053163803303075$. The rough SIS and NTRU results use ADPS16, the full results use MATZOV. The source revision is \texttt{67e4e7d7f658}; the full hash and exact input/output records accompany the reproducibility package. The native rough NTRU run returns uSVP; the full run returns uSVP (165.0), BDD and BDD hybrid (160.6), BDD MITM hybrid (347.8), and no finite dense-sublattice estimate. We report the minimum finite estimate in each returned portfolio.

The corresponding rough block sizes are $415$, $539$, $470$ and $481$ for the rows of Table~\ref{tab:attack-costs}. Applying the illustrative quantum Core-SVP rule $0.265$ times the block size gives approximate exponents $110.0$, $142.8$, $124.6$ and $127.5$ respectively. These exponents are conversions under the Core-SVP cost convention. The generic SIS models omit ring structure, and the nominal NTRU model uses the unconditioned coefficient width; structured attacks, qualification and multi-target search can affect the estimates. The norm-$4200$ input is motivated by~\eqref{eq:qualified-bridge}, and the Falcon row calibrates the estimator. The structured recovery implication in Section~\ref{subsec:concrete-security} is not captured by these estimator inputs. The estimates guide parameter selection: they are heuristic work factors, not success bounds at specified solver resources or a concrete 128-bit classical or quantum forgery guarantee, and they do not establish matched security across schemes.

\subsection{Concrete reduction bounds}\label{app:concrete-ledger}
Let $b_Q$ denote the oracle-budget exponent. Take $S=2^{32}$, $W=3000S$, $Q_1=Q_2=2^{b_Q}$, $Q=Q_1+Q_2+4$, $R=Q+2W+8$ and $q'_1=Q_1$ in the separate-domain interface of Appendix~\ref{app:qrom-realization}. The four extra reads conservatively cover terminal reconstruction and verification. Let $K_1=(2q'_1+1)^2$. Write $E_{\mathrm{ROM}}$ and $E_{\mathrm{QROM}}$ for the oracle-dependent error bounds. Equations~\eqref{eq:rom-security-bound} and~\eqref{eq:qrom-security-bound} imply the following separated lattice bounds:
\begin{align*}
 B_L^{\mathrm{ROM}}&\le\epsilon_{\tau\text{-}\mathrm{RISIS},\mathrm{qual}}
 + E_{\mathrm{ROM}}+\delta_{\mathrm{num}}+\Delta_L,\\
 B_L^{\mathrm{QROM}}&\le\frac{2K_1}{\alpha_{\mathrm{MR}}}
 \epsilon_{\mathrm{RISIS},\mathrm{qual}}
 + E_{\mathrm{QROM}}+\delta_{\mathrm{num}}+\Delta_L,
\end{align*}
where $E_{\mathrm{ROM}}=D_{\mathrm{ROM}}$ and
\[
 E_{\mathrm{QROM}}=D_{\mathrm{ref}}^{\mathrm{cap}}+
 D_{\mathrm{hid}}^{\mathrm{cap}}+4K_1R\eta_t.
\]
The separated QROM bound follows from $(a+b)^2\le2a^2+2b^2$ applied to the conservative bound; the query-only amplitude bound~\eqref{eq:qrom-query-sharp} can be stronger. Here $2q'_1$ is a power of two, so $\alpha_{\mathrm{MR}}=1$. For the ROM single-target variant multiply only the computational term by $\tau/\alpha_{\mathrm{list}}$, where $\tau=\max(1,Q_1)$ and Lemma~\ref{lem:bounded-target-list} gives $\alpha_{\mathrm{list}}\ge1-2^{-192}$ for $J=256$ at the largest budget below. The solver resources and success probability of bounded uniform selection are those of the corresponding theorems. By~\eqref{eq:simulation-numerical}, the numerical contribution is below
\[
 W(2^{-222}+2^{-230})+S2^{-256}<2^{-178}.
\]
At $b_Q=64$, the numerical upper bound exceeds the oracle-dependent ROM error bound for the extended profile; their sum is below $2^{-178}$. The auxiliary initialization and other local errors $\Delta_L$ remain separate. The table gives approximate values of $-\log_2 E_{\mathcal M}$ for $\mathcal M\in\{\mathrm{ROM},\mathrm{QROM}\}$. The interval certificate verifies the outward-rounded bounds in Table~\ref{tab:oracle-errors} directly.
\begin{table}[!htbp]
\centering
\caption{Sensitivity to the oracle budget $Q_1=Q_2=2^{b_Q}$. Values approximate $-\log_2 E_{\mathcal M}$, excluding computational and realization terms.}\label{tab:ledger-sensitivity}
\small\renewcommand{\arraystretch}{1.12}
\begin{tabular}{@{}l@{\hspace{1cm}}r@{\hspace{1cm}}r@{\hspace{1cm}}r@{\hspace{1cm}}r@{}}
\toprule
&\multicolumn{2}{c@{\hspace{1cm}}}{QTR-512-C}&\multicolumn{2}{c@{}}{QTR-512-E}\\
$b_Q$ & ROM & QROM & ROM & QROM \\
\midrule
32 & 159.90 & 57.67 & 358.90 & 156.67\\
40 & 159.78 & 57.40 & 358.78 & 156.46\\
48 & 155.38 & 52.07 & 350.87 & 151.52\\
56 & 147.45 & 44.22 & 335.00 & 143.71\\
64 & 139.33 & 36.22 & 319.00 & 135.72\\
\bottomrule
\end{tabular}
\end{table}
At $b_Q=64$, $D_{\mathrm{hid}}^{\mathrm{cap}}$ accounts for more than $99.9\%$ of $E_{\mathrm{QROM}}$ in either profile. Its ratio between the compact and extended profiles is exactly
\[
 \sqrt{\frac{2^{-248}+2^{-272}}{2\cdot2^{-448}}}
 =2^{99.5}\sqrt{1+2^{-24}},
\]
since $Q$ and $W$ coincide. The ratio of the complete separated oracle-error bounds is close to this value (its base-two logarithm lies between $99.49$ and $99.51$). Both profiles retain the same computational assumption.

\subsection{Auxiliary instantiation and security qualifications}\label{app:aux-instantiation}
\begin{namedparagraph}{Component specification}
The SQIsign v3.0 round-3 NIST-I parameter set $p_{324.3}=3\cdot2^{324}-1$ uses 41-byte base-field encodings. Its specified raw public key, secret key and signature occupy 83, 270 and 200 bytes, respectively (Table~11 of~\cite{SPEC:SQIsign3}). The public key comprises a format byte and two field encodings; the signature length is $2+2\cdot41+4\cdot25+16=200$ bytes. Algorithm~3.3 accepts arbitrary-length byte-array messages, so injectively framed inputs need no new prehashing transformation. The ideal suite assigns the SQIsign hash interfaces to the auxiliary domain(s) $H_A$, independent of $H_1,H_2$. A SHAKE256 realization requires unambiguously disjoint input namespaces for the lattice and auxiliary hashes, including adversarial queries, while preserving the specified auxiliary hashing. The security reductions are stated in the corresponding ideal-oracle models and do not supply a concrete SHAKE256 instantiation bound. Section~\ref{sec:evaluation} reports measurements with the official SQIsign backend; the conditioned joint key/oracle distribution, bounded execution and local realization errors remain those of Sections~\ref{subsec:games} and~\ref{sec:security}.
\end{namedparagraph}

\begin{namedparagraph}{Security qualifications}
The SQIsign specification motivates its auxiliary unforgeability hypothesis via the simulated-hint non-scalar endomorphism problem (Problem~8.1.4); Theorem~8.1.7 additionally invokes indistinguishability of the simulated and uniform-hint distributions. The report SQIsign-6~\cite{MISC:SQIsignHintReport} questions the printed degree weighting in Figure~4, distinguishing counts of arbitrary and cyclic subgroups; it establishes neither the exact distinguishing distance at the submitted primes nor a forgery. Our reductions use auxiliary EUF-CMA directly. Remark~8.1.8 of the specification restricts the proposed quantum extension to the Algebraic Isogeny Model, and the specification notes uncertainty in concrete isogeny hardness following improved endomorphism algorithms. The model-specific guarantees are stated in Section~\ref{subsec:isogeny}. The auxiliary parameter designation and lattice estimates concern their respective parameter sets.
\end{namedparagraph}

\subsection{Additional auxiliary components}\label{app:additional-aux}
\begin{namedparagraph}{Ed25519 instantiation}
RFC~8032, Section~5.1, specifies a raw 32-byte public key and 64-byte signature. The suite uses dedicated keys, fixes the auxiliary interface and signs $M$ with ordinary Ed25519. For $P=200$, the split produces $u=\sigma_A\Vert 0^{1088}$ and $v=\varepsilon$; $\mathsf{Join}$ rejects nonzero padding. The raw key pair has length $896+32=928$ bytes. The matched independent signature lengths are $599$ and $621$ bytes. The extended-profile and matched independent test records report exact recovery, framed-message verification, and rejection of the bare message, with lengths 557 and 621 bytes. The compact length follows from the format; the manuscript artifact contains the reported test records rather than the original executable fixtures. The independent key and oracle law, auxiliary correctness and bounded-realization conditions remain those of Sections~\ref{subsec:games} and~\ref{sec:security}. These fixed-suite signatures are not compatible with unchanged legacy verifiers.
\end{namedparagraph}

\begin{namedparagraph}{Partial recovery}
SLH-DSA-SHA2-128s~\cite[Table~2]{NIST:FIPS205} has a 7856-byte signature. The first 200 bytes are recovered and the 7656-byte suffix is transmitted and bound in the oracle contexts as in~\eqref{eq:contexts}. The specified QTR lengths are 8191 and 8213 bytes, a saving of 200 bytes (about $2.4\%$ of the matched extended-profile composition). The bounded-reference test records report exact recovery and successful verification for both profiles. They illustrate partial recovery; API mode and context options are not fully recorded, and the tests supply no new conformance or timing measurements. The lattice acceptance and correctness bounds remain applicable, with auxiliary and context-processing costs accounted for separately.
\end{namedparagraph}

\section{Encoding and Finite Sampling}\label{app:encoding}
\subsection{Canonical response encoding}\label{app:codec}
For the concrete profiles, use the alphabet $\{-2047,\ldots,2047\}$ and positive integer weights
\[
 \omega_x=\left\lceil 2^{48}\exp(-x^2/(2\sigma_2^2))\right\rceil,
 \qquad \sigma_2=53.
\]
\Needspace{6\baselineskip}
\begin{lemma}[Canonical response codec]\label{lem:canonical-response-codec}
For the stated positive integer weight table and fixed response length, the encoder and decoder below are partial inverses on their respective domains. The encoder succeeds exactly when the response is in range and its interval contains a complete cell; accepted encodings are canonical. Both maps use polynomial-size integer arithmetic.
\end{lemma}
\begin{proof}
Let $C_x$ denote the sum of weights strictly below $x$ and $U=\sum_x\omega_x$. The symbol $x$ occupies the half-open interval $[C_x/U,(C_x+\omega_x)/U)$. Recursively partitioning each interval in the same proportions gives a disjoint partition of $[0,1)$ for sequences of $n$ symbols. For a sequence $s_2$, its interval has the form $[l_{\mathrm{int}}/d_{\mathrm{int}},(l_{\mathrm{int}}+w_{\mathrm{int}})/d_{\mathrm{int}})$, where the state $(l_{\mathrm{int}},w_{\mathrm{int}},d_{\mathrm{int}})$ consists of the lower numerator, width numerator and denominator. It starts at $(0,1,1)$ and is updated for each coefficient $x$ by
\[
 (l_{\mathrm{int}},w_{\mathrm{int}},d_{\mathrm{int}})\gets\bigl(l_{\mathrm{int}}U+w_{\mathrm{int}} C_x,\ w_{\mathrm{int}}\omega_x,\ d_{\mathrm{int}}U\bigr).
\]
For $B_{\mathrm{enc}}=500$, let $b_{\mathrm{enc}}=8B_{\mathrm{enc}}$. The encoder computes $k=\lceil 2^{b_{\mathrm{enc}}}l_{\mathrm{int}}/d_{\mathrm{int}}\rceil$ and returns the fixed-length big-endian representation of $k$ only if $(k+1)d_{\mathrm{int}}\le 2^{b_{\mathrm{enc}}}(l_{\mathrm{int}}+w_{\mathrm{int}})$. This is the first dyadic cell of the prescribed width wholly contained in the sequence interval; if none fits, the encoder fails. It also fails on a coefficient outside the alphabet.

At each step the child intervals partition their parent because the consecutive cumulative weights partition $[0,U)$. Induction from the initial interval proves the partition assertion and gives width $\prod_i\omega_{s_{2,i}}/U$. The least possible cell index is the stated ceiling; if its right endpoint fails the test, every later cell fails as well. At depth $j$, the denominator is $U^j$ and both numerators are bounded by it, so their bit lengths are $O(n\log U)$. The midpoint search and re-encoding use integer comparisons and polynomially many operations on these integers and the cell index.

The decoder locates the sequence interval containing the cell midpoint $(2k+1)/2^{b_{\mathrm{enc}}+1}$, using the half-open partition at each step. It then re-encodes the resulting sequence and accepts it only if the result equals the input bit string. Since intervals for distinct sequences are disjoint, an encoded cell's midpoint lies in exactly its own sequence interval. The decoding and re-encoding rules consequently establish both partial inverse identities used in Section~\ref{subsec:algorithms}. No two different sequences can share an encoded cell.
\end{proof}
The codec uses exact integer arithmetic once the suite's weight table is fixed. The weights above specify that table mathematically; an implementation must establish the integer ceilings without ambiguous rounding. The reference checks them by interval arithmetic. The probability of codec rejection under the ambient Gaussian is part of $1-D(\mathcal S_{\mathrm{acc}})$, not a numerical sampling deviation.

\subsection{Bounded scalar sampling}\label{app:finite-sampling}
The ideal laws of Section~\ref{subsec:normalization} involve exact scalar Gaussian draws and correction decisions. For the concrete reference, the squared leaf widths $s^2$ are qualified to lie in $[0.16,4]$, and the recursive centers are rational. We describe the finite approximation separately from the ideal law. All bounds below use exact rational geometry, a fixed correct codec table, uniform random bits, and the indicated integer enclosure conditions. Non-numerical resource failures are not included.

\begin{lemma}[Certified exponential enclosure]\label{lem:finite-exp-enclosure}
For every nonnegative rational $x$, the bounded fallback below yields nonnegative integer endpoints enclosing $2^{384}e^{-x}$ with width at most $2^{24}$. Its running time is polynomial in the bit length of $x$.
\end{lemma}
\begin{proof}
Put $A_0=2^{384}$. A certified interval fast path may be used if it meets the lemma's conditions. For $x\ge2048$, $[0,1]$ is valid since $e>2$. Otherwise let $y=x/2048$, $Y_-=\lfloor A_0y\rfloor$ and $Y_+=\lceil A_0y\rceil$. Starting at $L_0=U_0=A_0$, set
\[
 L_k=\left\lfloor\frac{L_{k-1}Y_-}{A_0 k}\right\rfloor,\qquad
 U_k=\left\lceil\frac{U_{k-1}Y_+}{A_0 k}\right\rceil.
\]
By induction these enclose $A_0 y^k/k!$. Since $Y_+\le A_0$, $Y_+-Y_-\le1$ and $L_{k-1}\le A_0$, the widths satisfy $d_k\le(d_{k-1}+1)/k+2$. Starting at zero, $d_1\le3$ and $d_k\le8$ for all subsequent terms. The alternating partial sums of orders 129 and 128 bound $e^{-y}$ below and above. Combining endpoints according to the signs gives width at most $130\cdot8+1$: the exact partial sums differ by at most $A_0/129!<1$, and the outward term errors contribute at most eight units per term. Clip the endpoints to $[0,A_0]$ and square outwards eleven times, dividing by $A_0$ at each step. Each squaring has width at most $2d+2$, hence the final width is at most $2^{11}(1041+2)-2<2^{24}$. All loops have fixed caps and integer operands of bounded size after the initial rational comparison and reduction. The unscaled enclosure width is at most $2^{-360}$.
\end{proof}

\Needspace{6\baselineskip}
\begin{lemma}[Finite corrected sampling]\label{lem:finite-corrected-sampling}
Under the concrete qualification and exact-arithmetic conditions above, the finite corrected trial, including rejection, is within statistical distance $2^{-222}$ of the ideal corrected trial, uniformly in the target and reached history.
\end{lemma}
\begin{proof}
\begin{namedparagraph}{Secret scalar draws}
At center $\mu$, retain the integer offsets $[-24,24]$ about $\lfloor\mu\rfloor$ if $s^2\le1.21$ and $[-48,48]$ otherwise. Let $a=23$ or $47$, respectively. Relative to the mass of a nearest integer, the omitted tails are bounded by
\[
 \frac{2\exp(-(a^2-1/4)/(2s^2))}{1-\exp(-a/s^2)}<2^{-310},
\]
at the maximal width for each case. This follows by bounding successive omitted weights by a geometric progression and the nearest-integer mass below by $e^{-1/(8s^2)}$. The retained normalizer is larger than $0.45$. For each of at most 96 internal cumulative-probability boundaries among $N\le97$ retained weights, divide the cumulative lower weight by the upper normalizer and round down to a multiple of $2^{-240}$. Writing $L_i,U_i$ for the scaled endpoints, the internal cuts are $2^{-240}\lfloor 2^{240}\sum_{i\le j}L_i/\sum_i U_i\rfloor$, with endpoints zero and one. They are monotone and determine a distribution by successive differences; a uniform 240-bit integer selects its half-open interval. Their error relative to the truncated Gaussian is below $2^{-239}$: the total enclosure error is at most $97\cdot2^{-360}$, the denominator is bounded away from zero, and the final rounding error is less than $2^{-240}$. Indeed, with exact retained sum $Z$ and upper sum $Z_U$, the numerator deficit and denominator surplus each contribute at most $N2^{-360}/Z$. Thus even the conservative bound $2N2^{-360}/Z+2^{-240}$ is below $2^{-239}$. By the boundary-difference argument of Lemma~\ref{lem:finite-weight-cdf}, the total variation distance for one scalar draw is at most $96\cdot2^{-239}+2^{-310}$, by summing the boundary errors and charging truncation. Coupling each of the 1024 recursive draws conditional on the common sampled prefix bounds the deviation of the full proposal by $1024(96\cdot2^{-239}+2^{-310})$.
\end{namedparagraph}

\begin{namedparagraph}{Correction decision}
The correction uses the product of the integer lower normalizers from these draws and an upper enclosure of the ambient normalizer. For widths $(105,53)$ and degree 512, the latter is bounded above by
\[
 (2\pi_+\sigma_1\sigma_2)^n(1+2^{-399}),
\]
where $\pi_+$ is a certified dyadic upper endpoint at scale $A_0$, of interval width at most two scale units. The multiplicative allowance follows from the zero-centered Poisson bound in Appendix~\ref{app:sampling}. If $L_j$ is the scaled lower normalizer for the $j$-th draw and $Z^+$ is the upper ambient bound, the correction cut is the lower 240-bit rounding of $K\prod_j(L_j/A_0)/(C_0Z^+)$. The relative truncation error per scalar normalizer is at most $2^{-310}$, and the relative enclosure error is at most $97\cdot2^{-360}/0.45$. Put $\varepsilon_Z=2^{-310}+97\cdot2^{-360}/0.45$. Each lower-to-ideal scalar normalizer ratio lies in $[1-\varepsilon_Z,1]$, so their product is at least $1-1024\varepsilon_Z$. A dyadic enclosure of $\pi$ can be obtained from Machin's identity $\pi=16\arctan(1/5)-4\arctan(1/239)$ by taking the adjacent partial sums with 128 and 129 terms in each alternating series, combining their rational endpoints before outward rounding at scale $A_0$. The combined interval before rounding has width below $1/A_0$, so the rounded width is at most two scale units. The Poisson correction at each ambient width is at most $2/(e^{2\pi^2\sigma_i^2}-1)$, which is below $2^{-49999}$ since $\sigma_i\ge53$ and $\pi>3$. Thus the stated upper ambient bound is valid, and its relative excess is below $2^{-368}$ by the dyadic width and the product over $n=512$ factors. The ideal correction probability lies in $[0,1]$ by Lemma~\ref{lem:corrected-sampling}; the lower cut is therefore also in this interval. Its absolute deviation is bounded by $1024\varepsilon_Z+2^{-368}+2^{-240}<2^{-239}$. On a common proposal the correction coins can be coupled with mismatch probability at most this deviation. The proposal and correction couplings therefore give the uniform per-trial bound
\begin{equation}\label{eq:finite-secret}
 \delta_{\mathrm{sign}}\le 1024(96\cdot2^{-239}+2^{-310})+2^{-239}<2^{-222}.
\end{equation}
The response reconstruction and public predicate are exact deterministic maps, which cannot increase statistical distance. This establishes the numerical term used in Theorem~\ref{thm:correctness}, under the stated finite-arithmetic hypotheses.
\end{namedparagraph}

\end{proof}

\begin{namedparagraph}{Factorized realization of the corrected trial}
The reference procedure above draws each normalized scalar Gaussian and performs a final correction. Alternatively, fix upper bounds $U_j$ on the scalar normalizers, independent of the centers, with $K\prod_j U_j\le C_0 Z_{\boldsymbol\sigma}$. Such bounds exist by the determinant and envelope argument of Lemma~\ref{lem:corrected-sampling}. First draw a Bernoulli coin of probability $K\prod_j U_j/(C_0 Z_{\boldsymbol\sigma})$. Conditional on success, use at leaf $j$ the subprobability mass $\exp(-(k-\mu_j)^2/(2\nu_j^2))/U_j$ at $k\in\mathbb Z$, returning $\bot$ for the remaining mass. Stop on any rejection. The probability of a particular preimage is the product of the initial coin probability and the leaf masses, namely $K D(z)/C_0$. Thus the two ideal trials have the same law, including rejection, for every fixed target. The public predicate and raw-word lift are unchanged.

For the factorized finite procedure, assume certified dyadic envelopes $U_j$ at scale $2^{384}$ satisfying the same inequalities, a certified ambient upper bound $Z^+$ of relative excess below $2^{-397}$, and the scalar weight enclosures and retained ranges specified above. Round the initial coin down at scale $2^{240}$ with denominator $Z^+$; at each leaf use lower retained weights divided by $U_j$, with cumulative cuts rounded down at the same scale. The remaining interval represents rejection. The omitted weight divided by $U_j$ is below $2^{-310}$, and each retained weight deficit is at most $2^{-360}$. As $U_j>0.45$, assigning the omitted and missing retained mass to rejection costs at most $2^{-310}+97\cdot2^{-360}/0.45$ in statistical distance. Rounding each of at most 97 cumulative boundaries, including the boundary with rejection, contributes at most $97\cdot2^{-240}$ by Lemma~\ref{lem:finite-weight-cdf}. Including the initial coin, the deviation is at most
\[
 2^{-397}+2^{-240}+
 1024\bigl(2^{-310}+97\cdot2^{-360}/0.45+97\cdot2^{-240}\bigr)<2^{-222}.
\]
The first two terms bound the initial coin error due to $Z^+$ and rounding; the remaining terms follow by coupling the conditional leaf outputs along the common sampled prefix, including rejection. Hence either finite procedure meets the same per-trial hypothesis; this does not assert equality of their finite laws.

An implementation may skip the salt and oracle reads on initial-coin rejection, or defer a uniform coin's suffix until a comparison requires it. For fixed oracle functions, couple with an eager trial by assigning the full independent random tape in advance; both trials return the same output, including rejection, provided comparisons and exact fallback preserve the specified cuts. This also preserves the signature interface in the QROM with classical signing calls; internal timing and oracle-access traces are not exposed. The bounded proof may still count every conceptual trial. The optimized implementation uses these ideas; the bound is conditional on the arithmetic and exact-decision contracts, not on a machine-code verification.
\end{namedparagraph}

\subsection{Public sampling error}\label{app:finite-public}
\begin{samepage}
\begin{lemma}[Finite public sampling and lift]\label{lem:finite-public-sampling}
Under the same exact-arithmetic conditions, for the concrete profiles the finite public trial is within statistical distance $2^{-230}$ of its ideal counterpart. Conditional on an accepted response, the bounded compatible lift, including its failure outcome, differs from the ideal uniform lift by at most $2^{-256}$.
\end{lemma}
\end{samepage}
\begin{proof}
The public generation rule~\eqref{eq:public-raw-lift} can be implemented by trials that first draw a Bernoulli coin of probability $\gamma/C_0$, then draw an ambient product Gaussian and test $\mathcal P_{\mathrm{acc}}$. Once accepted, the compatible raw word is sampled separately. For the concrete reference, the ambient scalar support is $[-8192,8192]$ and both scalar cumulative cuts and the Bernoulli coin use 256 random bits. The omitted mass is at most $2e^{-8193^2/(2\sigma^2)}/(1-e^{-8193/\sigma^2})$, since the scalar normalizer is at least one. At the larger width 105, the exponent in the numerator exceeds 3000 and the denominator exceeds $1/4$ by $e^x\ge1+x$; the resulting bound $8\cdot2^{-3000}$ is below $2^{-800}$. The scalar normalizer is at least one, so the enclosure error over 16385 weights and the 256-bit rounding imply an error below $2^{-255}$ per internal boundary. Use the same lower-over-upper cuts with endpoints zero and one; even twice the total enclosure error plus the rounding unit is below $2^{-255}$. Lemma~\ref{lem:finite-weight-cdf}'s boundary argument and product coupling bound the 1024 draws. The public coin uses the exact rational $\gamma/C_0$, rounded down at scale $2^{256}$, so its deviation is below $2^{-256}$. The exact acceptance map cannot increase distance. The per-trial deviation is bounded by
\begin{equation}\label{eq:finite-public}
 \delta_{\mathrm{pub}}\le 1024(16384\cdot 2^{-255}+2^{-800})+2^{-256}<2^{-230}.
\end{equation}
The uniform compatible lift index in~\eqref{eq:public-raw-lift} is generated by uniform bit draws with rejection. Each attempt succeeds with probability greater than $1/2$ (or succeeds identically for a power-of-two range); capping at 256 attempts costs at most $2^{-256}$ per accepted call. For a lift range of size $m=T/K$, every valid index has unconditional mass $(1-f)/m$, where $f$ is the cap-failure probability; the remaining mass $f$ is on failure. Its distance from the ideal uniform index is exactly $f$, proving the second claim.
\end{proof}
For $S$ signing queries and at most $W=SR_\star$ reached trials, the secret and public approximation terms together with bounded lift failure thus admit the bound
\[
 W(2^{-222}+2^{-230})+S2^{-256}.
\]
These bounds quantify finite-sampling and bounded-lift errors for the specified arithmetic procedure. Section~\ref{sec:security} accounts separately for oracle-game losses and other realization terms, including auxiliary and key-generation simulation. Concrete hash instantiation and side-channel behavior lie outside these bounds; reference execution provides implementation evidence rather than formal verification.

\subsection{Concrete acceptance bounds}\label{app:acceptance-mass}
\begin{proposition}[Concrete acceptance and correctness]\label{prop:concrete-acceptance}
Under the qualification and arithmetic hypotheses above, the acceptance masses for QTR-512-C and QTR-512-E are at least $0.68541637$ and $0.60212527$, respectively. Their ideal trial probabilities are at least $0.13572601$ and $0.11923272$. In the honest single-invocation experiment of Theorem~\ref{thm:correctness}, conditional on successful qualified key generation and a valid auxiliary signature, lattice-side failure is below $2^{-210}$ for either profile.
\end{proposition}
\begin{proof}
We lower-bound $D(\mathcal S_{\mathrm{acc}})$ for the two profiles of Table~\ref{tab:qtr-parameters} using only public quantities. The radius and codec predicates act on different polynomials, which are independent under $D$; the total norm restriction is charged separately.

\begin{namedparagraph}{Sufficient codec energy}
Let $U=\sum_{x=-2047}^{2047}\omega_x$ as in Appendix~\ref{app:codec}. The interval for an in-range sequence $s_2$ has length at least
\[
 (2^{48}/U)^n\exp(-\|s_2\|^2/(2\sigma_2^2)).
\] An interval of length at least $2^{1-8B_{\mathrm{enc}}}$ contains a complete cell: for $M=2^{8B_{\mathrm{enc}}}$ and left endpoint $l$, $(\lceil Ml\rceil+1)/M\le l+2/M$. Lemma~\ref{lem:canonical-response-codec} then applies. Thus encoding succeeds whenever $s_2$ is in range and $\|s_2\|^2\le R_B$, where
\[
 R_B=2\sigma_2^2\big[(8B_{\mathrm{enc}}-1)\ln 2-n\ln(U/2^{48})\big].
\]
Certified integer ceilings give $U=37394316166877366$ and $R_B>1509048.6559$.
\end{namedparagraph}

\begin{namedparagraph}{Bounding the codec tail}
Let $f_\sigma$ be the continuous centered normal density of width $\sigma$, and let $P_\sigma(j)=\int_{-1/2}^{1/2}f_\sigma(j+t)\,dt$ be the rounded normal mass. Jensen's inequality, applied to the exponential on this interval, gives
\[
 P_\sigma(j)\ge f_\sigma(j)\exp(-1/(24\sigma^2)).
\]
Indeed, the average of $-jt/\sigma^2-t^2/(2\sigma^2)$ is $-1/(24\sigma^2)$. Poisson summation gives $\sum_{j\in\mathbb Z}f_\sigma(j)\ge1$, so the normalized discrete Gaussian mass at $j$ is no greater than $e^{1/(24\sigma^2)}P_\sigma(j)$. Multiplying over the $n$ coordinates gives a one-sided probability comparison with the rounded normal product law. Rounding a continuous vector changes its length by at most $\sqrt n/2$. Write $\chi_n^2$ for a chi-squared random variable with $n$ degrees of freedom. Consequently, for $R_B>n/4$, the discrete Gaussian energy tail at $R_B$ is bounded by
\[
 e^{n/(24\sigma_2^2)}\Pr\!\left[\chi_n^2>\frac{(\sqrt{R_B}-\sqrt n/2)^2}{\sigma_2^2}\right].
\]
For even $n$, the tail at $2y$ equals $e^{-y}\sum_{j=0}^{n/2-1}y^j/j!$. Evaluating the resulting upper bound gives less than $0.312185310$.
\end{namedparagraph}

\begin{namedparagraph}{Radius, range and total energy}
For the discrete scalar Gaussian of width $\sigma$, put
\[
 v_\sigma(r)=\frac{2}{\sqrt{2\pi}\sigma}\left(\sum_{j=r+1}^{2047}e^{-j^2/(2\sigma^2)}+\frac{e^{-2048^2/(2\sigma^2)}}{1-e^{-2048/\sigma^2}}\right),
 \qquad 0\le r\le2047.
\]
Poisson summation bounds the scalar normalizer below by $\sqrt{2\pi}\sigma$; the remaining tail is bounded by a geometric series. The radius failure is at most $1-(1-v_{\sigma_1}(r))^n$ by coordinate independence, and the range failure of $s_2$ is at most $nv_{\sigma_2}(2047)$. The range condition for $s_1$ follows from the radius condition. For the total norm, the Gaussian square moment is bounded by $(1-2t\sigma^2)^{-1/2}$ when $0<t<1/(2\sigma^2)$: the ratio of scalar normalizers after exponential tilting is bounded by the ratio of widths since $Z_s(0)/s$ decreases with $s$ by Poisson summation. Hence
\[
 \Pr_D[\|z\|>\beta]\le e^{-t\beta^2}\prod_{i=1}^{2}(1-2t\sigma_i^2)^{-n/2}.
\]
Taking $t=110648/10^{10}$ gives an upper bound below $9.598\cdot10^{-6}$. The radius failure bounds are $0.003472907$ and $0.124568175$, respectively, while the range term for $s_2$ is below $10^{-323}$. If $e_{\mathrm{codec}}$ denotes the energy-tail upper bound just derived and $e_{\mathrm{norm}}$ the norm-tail bound, independence yields
\[
 D(\mathcal S_{\mathrm{acc}})\ge (1-v_{\sigma_1}(r))^n(1-e_{\mathrm{codec}}-nv_{\sigma_2}(2047))-e_{\mathrm{norm}}.
\]
Certified interval evaluation (the accompanying independent integer/rational certificate uses higher precision for the chi-squared expression and scaled exponentials for very small tails), with exact integer arithmetic for the codec weights and raw-word validity, gives the following more precise bounds, in the order QTR-512-C and QTR-512-E: masses at least $0.68541637$ and $0.60212527$, trial probabilities at least $0.13572601$ and $0.11923272$, uncapped means at most $7.368$ and $8.387$, and ideal abort exponents at least $631.31$ and $549.50$. Table~\ref{tab:qtr-parameters} rounds these bounds outwards. Inserting the lower bound on $p$ in~\eqref{eq:correctness-bound} with the concrete cap and sampling deviation proves the stated finite correctness bound. This evaluation assumes the key-qualification and arithmetic hypotheses of the preceding subsections.
\end{namedparagraph}

\end{proof}

\section{Supplementary Experimental Evaluation}\label{app:evaluation}
\subsection{Construction of the Experimental Baselines}\label{app:eval-controls}
Independent and Partial-MR are our controls for Section~\ref{subsec:evaluation-method}, using the common qualified lattice geometry of Section~\ref{subsec:params}.

\begin{namedparagraph}{Independent composition}
The independent control hashes a framed message and explicit uniformly sampled salt to a ring element, samples a corrected short preimage, and transmits the salt, the second response polynomial and the auxiliary signature. The verifier reconstructs the target from the message and salt, derives the first response from the target and $hs_2$, and checks the lattice response and auxiliary signature.
\end{namedparagraph}

\begin{namedparagraph}{Partial message recovery}
Our adaptation of lattice message recovery~\cite{EPRINT:GunLyuSch26,PKC:CheHanLiu26} divides the ring target into a prefix of $k_p$ coefficients and a suffix. The prefix is a hash of the framed message, salt and auxiliary signature; the suffix is the sum of an independent mask derived from the prefix and an encoding of the salt and auxiliary signature. The remaining coordinates of the payload encoding are zero before masking. The first 118 base-$q$ digits suffice to encode the 1600-bit auxiliary signature, since $q^{118}>2^{1600}$. Verification reconstructs the target prefix and encoded material from the transmitted first-polynomial coefficients and $hs_2$, checks the prefix hash, then reconstructs the remaining first-polynomial coefficients and checks the full response and auxiliary signature.
\end{namedparagraph}

\begin{namedparagraph}{Control parameters}
Table~\ref{tab:eval-controls} specifies the compact and extended configurations. For Partial-MR, $k_s$ denotes the number of base-$q$ salt digits. The controls use domain-separated suite contexts, canonical coefficient encodings and raw hash-to-ring rejection. The precise algorithms are in the experimental artifact (\texttt{e04\_ref.py} and the native control implementation).
\end{namedparagraph}

\begin{table}[!htbp]
\centering
\caption{Control parameters. The 500-byte second-polynomial representation and 1-byte header are common. The two Partial-MR rows have $k_s$ base-$q$ salt digits and $k_p$ prefix digits.}\label{tab:eval-controls}
\begin{tabular}{@{}l@{\hspace{0.65cm}}r@{\hspace{0.65cm}}r@{\hspace{0.65cm}}r@{}}
\toprule
Control & Salt & Prefix digits & First codec (B)\\
\midrule
Independent-C & 248 bits & -- & --\\
Independent-E & 448 bits & -- & --\\
Partial-MR-C & 18 digits & 20 & 174\\
Partial-MR-E & 33 digits & 33 & 203\\
\bottomrule
\end{tabular}
\end{table}

The 20- and 33-digit prefixes contain approximately 271.7 and 448.3 bits of entropy; the 18-digit salt contains approximately 244.5 bits. The two Partial-MR formats encode $k_p+k_s+118$ first-polynomial coefficients (156 and 184, respectively). The prefix is recovered, not an additional transmitted field.

The controls compare representation and implementation costs under shared lattice parameters. The independent control uses a salted hash-and-sign target, whereas Partial-MR's acceptance law can correlate the recovered prefix with rejection. The respective target constructions require their own security analyses; the controlled comparison fixes parameters rather than security bounds.

\subsection{Key reuse and representation provenance}\label{app:eval-amortization}
The one-public-key model of Section~\ref{subsec:comparison} uses the measured median for variable-length representations. The Falcon++ projection adds 200 auxiliary bytes to the published 419-byte entropy estimate. The strict Falcon++ crossover is $73N>320$ for the measured median and $62N>320$ for the projection.
Representation sizes in Table~\ref{tab:eval-sizes} use the representation-size experiment. The native timing fixtures retain the fixed QTR and control formats; their compressed Falcon median is 855.5 bytes, and they store 896 raw Falcon lattice public-key bytes rather than the 897-byte serialized format counted in the size campaign. The measured Falcon compressed signatures in the size campaign range from 848 to 862 bytes including SQIsign; Falcon++ ranges from 623 to 638 bytes (240 observations). For Falcon$^{\mathrm{ws}}$ and Falcon++, the projected lattice sizes and raw public-key sizes are taken from the respective reports~\cite{EPRINT:ZJRYYW25,EPRINT:YanZha26}. The projection adds the common 83-byte and 200-byte SQIsign fields and excludes external protocol framing, as do the measurements. Published Falcon$^{\mathrm{ws}}$ and Falcon++ heuristic attack-cost estimates, respectively 142/129 and 136/124 in their classical/quantum cost conventions, concern their own lattice parameter sets. Ellipsoidal Falcon~\cite{C:ETWY22}, Table 2, reports 896-byte public keys and projected 410/390-byte signatures for $\gamma_{\mathrm{ellip}}=8/10$. The respective key-recovery cost exponents are 128/113 and 125/110, and forgery cost exponents are 116/102 and 113/99 (classical/quantum Core-SVP conventions of that work). Adding SQIsign gives 979-byte keys and 610/590-byte signature projections. The reported cost conventions and parameter sets differ from QTR's qualified-hardness proxies and reduction bounds; the comparisons concern representation sizes rather than matched concrete security.

\subsection{Timing distributions and validation}\label{app:eval-timing}
\begin{namedparagraph}{Experimental campaigns}
The representation-size experiment comprises 24 fresh shared qualified lattice keys, 50 common 32-byte messages per key and each of eight native modes, with two excluded warmup operations per group and mode. It includes 240 signatures over 12 Falcon++ key groups. The archive retains 9840 signing and 153840 verification records; independent replay and 47280 negative checks are reported in its logs. The host for the representation-size experiment was an Intel Core i7-1355U (Linux). Native verification used five repetitions and a separate cold measurement.

The native timing experiment uses four fresh qualified key groups, eight common messages per mode (six of 25 bytes and two of 1049 bytes), and a shuffled schedule on one pinned logical CPU. The processor model is not recorded. The modes share the auxiliary key within each group; Falcon lattice keys are independently generated. There are 256 signing records for the eight principal configurations and 128 for two earlier QTR implementations at both profiles. Three repetitions each of full, public and auxiliary verification give 3456 standard verification records; the selected implementation adds 384 workspace measurements, for 3840 in total. The experimental records report successful functional verification and 1792 negative checks. Cold verification and reference Falcon++ timings were measured only in the representation-size experiment. The retained build script compiles the final selected and control libraries with the same optimization flags and shared sampler source. The historical dispatch driver is not retained in the recovered source release, so the exact entry-point mapping of the recorded calls has not been independently reconstructed from the archive.
\end{namedparagraph}

\begin{namedparagraph}{Timing distributions}
Table~\ref{tab:eval-tails} reports nearest-rank 95th percentiles and maxima, together with the observed signing trial counts. The latter depend on the sampling randomness.
\end{namedparagraph}
\begin{table}[!htbp]
\centering
\caption{Optimized campaign signing statistics (ms), 32 signatures per configuration. Trials are mean reached lattice trials; external Falcon does not report this counter.}\label{tab:eval-tails}
\begin{tabular}{@{}l@{\hspace{0.55cm}}r@{\hspace{0.55cm}}r@{\hspace{0.55cm}}r@{\hspace{0.55cm}}r@{}}
\toprule
Mode & p95 & Max. & Fallbacks & Trials\\
\midrule
\QTRTailRows
\bottomrule
\end{tabular}
\end{table}

The representation-size experiment recorded 12 exact fallback calls across the six controlled modes, including three of 1200 QTR-E calls (7.48 seconds of fallback time, 13.4\% of its total signing time) and one QTR-C call (2.73 seconds). In the native timing experiment an earlier extended implementation incurred one fallback of 4.10 seconds; none occurred in the principal configurations. These measurements include all recorded fallback costs. Reference Falcon++ median full and lattice signing times in the Python reference implementation were 261.9 and 224.5 ms; they are not native timing comparisons.

\begin{namedparagraph}{Paired comparisons}
For each key group we form the ratio of QTR-E's median latency to the comparator's median latency, using signature-level medians for verification. Table~\ref{tab:eval-paired} reports the median of the four ratios and equal-tailed 95\% descriptive bootstrap intervals over all $4^4$ ordered group resamples. Ratios below one favor QTR. The four independent groups limit the precision of the intervals; the full signing comparisons with the controls include one, whereas lattice verification favors QTR in every measured group.
\end{namedparagraph}
\begin{table}[!htbp]
\centering
\caption{Paired median ratios for QTR-E relative to the indicated comparator. The predecessor is an earlier optimized QTR implementation.}\label{tab:eval-paired}
\begin{tabular}{@{}l@{\hspace{0.45cm}}l@{\hspace{0.45cm}}r@{\hspace{0.45cm}}r@{}}
\toprule
Comparator & Operation & Ratio & 95\% interval\\
\midrule
\QTRPairedRows
\bottomrule
\end{tabular}
\end{table}

\begin{namedparagraph}{Implementation and preparation}
Within the native timing experiment, the earlier optimized implementation has median lattice signing times of 1.77 and 2.02 ms for C and E, compared with 0.77 and 0.82 ms for QTR. The corresponding lattice verification times are 0.240 and 0.249 ms versus 0.166 ms for both profiles. The standard verification API is used in the main comparison. A reusable caller-owned workspace initialized outside timed calls gives median lattice verification times of 0.155 and 0.150 ms for C and E, respectively; complete verification takes 2.960 and 2.959 ms. These measurements use the same signature-level aggregation.

The native timing experiment records median qualified-key generation of 2.74 seconds and certified-reload signing preparation of 226 ms, including the unsuccessful 448-bit attempt and successful 640-bit attempt for each key. These setup figures concern the lattice component. Peak memory and side-channel behavior were not measured.
\end{namedparagraph}

\begin{namedparagraph}{Reproduction}
The manuscript artifact retains both campaigns separately. The representation-size experiment supplies representation sizes and supplementary timing evidence; the native timing experiment supplies Table~\ref{tab:eval-timing} and the timing distributions. Its raw records, public fixtures, build manifest, plan and recomputation script accompany the manuscript. Matching shared dependencies and predecessor binaries were reused; the QTR codec was built from the supplied implementation archive. The companion implementation is identified in Section~\ref{subsec:evaluation-method}. The numerical realization conditions and canonical codec specification remain those of Appendix~\ref{app:encoding}.
\end{namedparagraph}

\fi
\end{document}